\pdfoutput=1
\documentclass{article}

\usepackage{arxiv}
\usepackage{amsmath,amssymb,amsfonts,amsthm,mathtools}
\usepackage[utf8]{inputenc}
\usepackage[T1]{fontenc}
\usepackage[round]{natbib}
\usepackage{url}
\usepackage{booktabs}
\usepackage{array}
\usepackage{microtype}
\usepackage{xcolor}
\usepackage{graphicx}
\usepackage{caption}
\usepackage{subcaption}
\usepackage{algorithm}
\usepackage{algorithmic}
\usepackage{enumitem}
\usepackage{hyperref}
\hypersetup{colorlinks=true,
  linkcolor={black!45!blue}, citecolor={black!45!blue}, urlcolor={black!45!blue},
  pdftitle={Minimax Estimation of Semantic Entropy Under Additive Answer-Level Judge Propensities},
  pdfauthor={Jiamiao Liu; Dewen Qiao; Yu Zhang; Xuetao Chen},
  pdfkeywords={semantic entropy, minimax rates, uncertainty quantification, pairwise judgments}}
\usepackage[capitalize,noabbrev]{cleveref}

\theoremstyle{plain}
\newtheorem{theorem}{Theorem}
\newtheorem{proposition}[theorem]{Proposition}
\newtheorem{lemma}[theorem]{Lemma}
\newtheorem{corollary}[theorem]{Corollary}
\theoremstyle{definition}

\theoremstyle{remark}
\newtheorem{remark}[theorem]{Remark}
\crefname{algorithm}{Algorithm}{Algorithms}

\newcommand{\E}{\mathbb{E}}
\newcommand{\Prob}{\mathbb{P}}
\newcommand{\Var}{\operatorname{Var}}
\newcommand{\Cov}{\operatorname{Cov}}
\newcommand{\Bern}{\operatorname{Bern}}
\newcommand{\TV}{\operatorname{TV}}

\newcommand{\ind}{\mathbf{1}}

\newcommand{\Simplex}{\Theta_3}

\newcommand{\cPB}{\mathcal{P}_B}
\newcommand{\cPperp}{\mathcal{P}_B^{\perp}}
\newcommand{\cC}{\mathcal{C}}
\newcommand{\cE}{\mathcal{E}}
\newcommand{\cI}{\mathcal{I}}
\newcommand{\cV}{\mathcal{V}}
\newcommand{\Rstar}{R^{*}_{n}}

\newcommand{\hH}{\widehat{H}}
\newcommand{\hell}{\widehat{\ell}}
\newcommand{\hF}{\widehat{F}}
\newcommand{\hI}{\widehat{I}}
\newcommand{\hD}{\widehat{D}}
\newcommand{\hp}{\hat{p}}
\newcommand{\he}{\hat{e}}
\newcommand{\htheta}{\hat{\theta}}
\newcommand{\bg}{\bar{g}}
\newcommand{\bmu}{\bar{\mu}_3}
\newcommand{\eps}{\varepsilon}
\newcommand{\dd}{\mathrm{d}}
\newcommand{\RR}{\textup{(R)}}
\newcommand{\Fstar}{F_{\star}}
\newcommand{\hFstar}{\widehat{F}_{\star}}
\newcommand{\Ccur}{C_{\mathrm{cur}}}
\newcommand{\Cvert}{C_{\mathrm{vert}}}
\newcommand{\etree}{\varepsilon_{\mathrm{tree}}}
\newcommand{\euni}{\varepsilon_{\mathrm{uni}}}
\newcommand{\Mhi}{M_{\mathrm{hi}}}
\newcommand{\PA}[1]{P^{A}_{#1}}
\newcommand{\homd}{\operatorname{hom}}

\renewcommand{\shorttitle}{Semantic Entropy Under Additive Answer-Level Judge Propensities}

\title{Minimax Estimation of Semantic Entropy\\Under Additive Answer-Level Judge Propensities}

\author{Jiamiao Liu \quad Dewen Qiao \quad Yu Zhang \quad Xuetao Chen\thanks{Corresponding author.} \\
  Department of Information, Xinqiao Hospital \\
  Army Medical University (Third Military Medical University) \\
  Chongqing 400037, China \\
  \texttt{xuetao@tmmu.edu.cn}
}

\date{}

\begin{document}

\maketitle

\begin{abstract}
An additive answer-level tendency to be judged equivalent, which leaves the verdict probability of a pair given
its two meanings unchanged, changes how accurately semantic entropy can be estimated from pairwise verdicts.
Semantic entropy is the Shannon entropy of the distribution of meanings among the answers of a language model,
estimated from the verdicts of a judge on pairs of $n$ sampled answers. Existing minimax theory assumes that the verdicts are independent given the meanings, although each answer
takes part in $n-1$ comparisons. We study at most three meanings and a judge whose verdict probability is a known
baseline $q$ plus a known signal $\Delta$ times the sum of the indicator of equal meanings and the propensities of
both answers. The propensity law is unknown, bounded by $B$ and of conditional mean zero, and
estimators observe the verdict matrix alone. For every fixed $B>0$ and $q$ bounded away from
zero and one, we prove two results. On polynomially weak signals $n\Delta^2\le n^{-\kappa}$ with fixed
$0<\kappa<1$, the minimax squared risk is of order $\min\{1,N_4^{-1/2}\}+\min\{1,N_5^{-1}\log^2(e+N_5)\}$ with
$N_v=n^v\Delta^{2v-2}$. Without any window, whenever all verdict probabilities of the class are valid, consistent
estimation is possible exactly when $N_5\to\infty$, so that for $\Delta=n^{-\beta}$ the threshold moves from
$\beta<3/4$ for the homogeneous judge to $\beta<5/8$. An explicit estimator built from path statistics
on at most five answers attains the rate without knowing the propensity law or its bound, and two families of laws
that hide the entropy from low-order tree statistics give the matching lower bound.

\end{abstract}

\keywords{semantic entropy \and minimax rates \and uncertainty quantification \and pairwise judgments}
\noindent{\bfseries\emph{Code}}\enspace\url{https://github.com/yahiko-l/answer-propensity-semantic-entropy}

\section{Introduction}
\label{sec:intro}

A judge that compares the answers of a language model in pairs may favor some answers: a vague answer is judged
equivalent to many others whatever they mean, and a carefully hedged one to few. We show that an additive
effect of this kind, which leaves the verdict probability of a pair given its two meanings unchanged, changes how
accurately semantic entropy can be estimated from the verdicts and moves the signal strength at which consistent estimation becomes possible.

Semantic entropy measures how uncertain a model is about a prompt: sample $n$ answers, group them by meaning, and
take the Shannon entropy of the distribution of meanings \citep{kuhn2023semantic,farquhar2024detecting}. Meanings
are not observed. In the setting we study, the data are the verdicts $A_{ij}\in\{0,1\}$ of a judge, one for each
pair of answers, and nothing else: the estimator does not read the answers. Throughout, $\theta=(\theta_1,\theta_2,\theta_3)$
is the distribution of meanings and $P_k:=\sum_c\theta_c^k$, so that $P_2$ is the probability that two answers
share a meaning.

The minimax theory of this problem models the judge as a known channel and conditions on the meanings to obtain
independent verdicts. For a homogeneous judge, which declares two answers equivalent with probability $q+\Delta$
when their meanings agree and $q$ otherwise, the minimax squared risk for three meanings is of order
$\min\{1,N_3^{-1/2}\}$ on polynomially weak signals, where $N_v:=n^v\Delta^{2(v-1)}$ \citep{yu2026rarity}. Known
channels whose error depends on the pair of meanings are treated by \citet{liu2026pairdependent}. Conditional
independence is a strong assumption, because one answer takes part in $n-1$ comparisons, and an answer-level
effect makes verdicts that share an answer dependent, even given the meanings.

\begin{figure}[t]
  \centering
  \includegraphics[width=\textwidth]{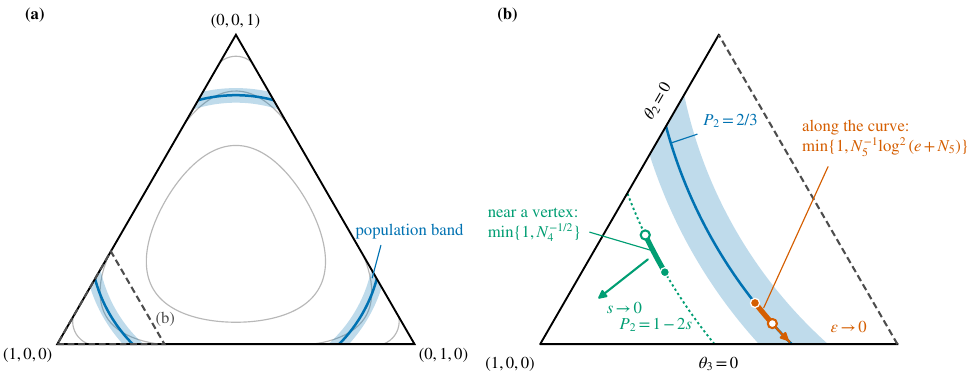}
  \caption{The simplex of three meanings. (a) The curve $P_2=\tfrac23$, three arcs around the vertices, with the population band $|P_2-\tfrac23|<\rho_0$ shaded for $\rho_0=\tfrac1{30}$; from the vertices toward the center, the gray lines are level sets of the entropy at $0.3$, $0.6$ and $0.9$ nat. On the curve the slope in $e_3$ of the four-answer invariant $I_3$ vanishes, while that of the five-answer invariant $I_4$ is $\tfrac16+18e_3>0$. The estimator uses $\hI_4$ when the calibrated, clipped estimate $\hp$ of $P_2$ satisfies $|\hp-\tfrac23|<\rho_0^*$, with $\rho_0^*=\min\{\tfrac1{30},\sqrt{n\Delta^2}\}$, and $\hI_3$ otherwise. (b) The corner $\theta_1\ge0.7$, dashed in (a), with the meaning marginals $\theta(u)$ of the two lower-bound constructions, from $u=1$ (open circle) to $u=2$ (filled circle). The family near a vertex, drawn for $b_0=\tfrac12$ and $s=\tfrac18$, keeps $P_2=1-2s$ and gives the term $\min\{1,N_4^{-1/2}\}$ of the minimax rate. The family along the curve gives $\min\{1,N_5^{-1}\log^2(e+N_5)\}$ and is drawn for $\eps=0.02$, larger than its admissible scales, for visibility. The arrows show where the families move as $s$ and $\eps$ decrease.}
  \label{fig:simplex}
\end{figure}

We study the simplest model of this effect, an additive propensity. Answer $i$ has a meaning $Z_i$ and a
propensity $b_i$, the pairs
$(Z_i,b_i)$ are i.i.d., and given all pairs the verdicts are independent with
\[
  A_{ij}\sim\Bern\big(q+\Delta(\ind\{Z_i=Z_j\}+b_i+b_j)\big),
\]
where $|b_i|\le B$, $\E[b_i\mid Z_i]=0$ and the propensity law is otherwise unknown. The calibration $(q,\Delta)$
is known. The zero conditional mean has a sharp consequence: a single pair is declared equivalent with
probability $q+\Delta$ when the meanings agree and $q$ otherwise, exactly as under the homogeneous judge, so a
calibration of single pairs by their meanings cannot reveal the propensity. Given the meanings, two verdicts that share answer $i$
have covariance $\Delta^2\Var(b_i\mid Z_i)$. The meanings are not observed, however, and the verdict graph mixes
this covariance with the meaning structure. For the calibrated verdicts $X_{ij}:=(A_{ij}-q)/\Delta$, the wedge
moment $\E[X_{ij}X_{ik}]$, which the homogeneous theory uses to identify $P_3$, becomes $P_3+\E b^2$ and no longer
separates the probability that three answers share a meaning from the variance of the propensity.

\paragraph{Result.}
For at most three meanings, every fixed $B>0$, $q$ bounded away from zero and one, and polynomially weak signals,
the minimax squared risk for the entropy is of order
\[
  \min\{1,N_4^{-1/2}\}+\min\big\{1,N_5^{-1}\log^2(e+N_5)\big\}.
\]
For $\Delta=n^{-\beta}$ the risk tends to zero exactly when $\beta<\tfrac58$, against
$\beta<\tfrac34$ for the homogeneous judge. Consistency needs no window: for $q$ bounded away from zero and one, whenever
the whole class is feasible, the risk tends to zero if and only if $N_5\to\infty$ (\cref{cor:consistency}). The upper bound is attained by an explicit estimator that does not use
$B$ and does not estimate the propensity law.

\paragraph{Mechanism.}
Path statistics on $k$ edges have moments in which the propensity enters only through $\E b^2$, and two
polynomial combinations of them, $I_3$ on four answers and $I_4$ on five, do not contain it at all. For three
meanings, $P_2$ and $I_3$ together determine the entropy, except on the curve $P_2=\tfrac23$, where the dependence
of $I_3$ on the missing coordinate $e_3=\theta_1\theta_2\theta_3$ vanishes; there $I_4$ takes over
(\cref{fig:simplex}). The switching estimator chooses between the two according to the empirical edge density, whose
expectation the propensity does not affect. Here ``five answers'' is the size of the largest path in a statistic; the statistics average over
the whole verdict graph. For the lower bound we build two families of laws along which low-order tree moments stay
fixed while the entropy moves: one near a vertex of the simplex, and one on the curve, where an unknown propensity
law hides a continuous range of entropies from every tree on at most four answers.

\paragraph{Identification and rate.}
The curve is not a failure of identification. The moment of the triangle, combined with those of the edge and the
wedge, returns $P_3$ and hence the entropy from three answers at the population level. The
obstacle is statistical. In our bound on the Fisher information of the verdict graph along a path of laws whose
graph moments move at rate $\eps$, the small subgraphs with one cycle account for a term of
order $(n\Delta^2)^3\eps^2$ and the trees on $v$ answers for a term of order $N_v\eps^2$. On polynomial windows
the first is negligible at the scales that matter, so the rate is decided by trees: four answers at a fixed positive
distance from the curve, five near it. The logarithm has a simple origin. When $N_5$ is large the hardest laws on the curve have a
rare meaning of mass $\eps$ of order $N_5^{-1/2}$, and a change of order $\eps$ in a rare mass moves the entropy
by $\eps\log(1/\eps)$.

\paragraph{Relation to known channels.}
In the propensity model the ambiguity is a continuum created by a nuisance law, and the five-answer term is
$N_5^{-1}$ up to a squared logarithm. Both terms of the rate differ from those of the known pairwise channels.
For known channels the same threshold $\tfrac58$ arises in two other ways:
for a sensitivity that depends on the meaning, with rate $\min\{1,N_5^{-1/5}\}$ for almost
every sensitivity profile \citep{yu2026meaning}, and for pairwise channels in the class $\mathcal U$ of
\citet{liu2026pairdependent} with an admissible double pair. Such a pair consists of two isolated meaning distributions with different
entropies that four-vertex trees cannot tell apart, and separating them costs $e^{-\Theta(N_5)}$. In every row of
\cref{tab:comparison} the threshold is $v/(2(v-1))$, below which $N_v\to\infty$, where $v$ is the number of answers
in the trees that decide the threshold: $\tfrac34$, $\tfrac23$ and $\tfrac58$ for $v=3$, $4$ and $5$.

\paragraph{Scope.}
The results are for additive propensities, in which the effect of a pair is the sum of two answer-level terms,
and for estimators that observe the verdict matrix alone. The lower bounds do not cover estimators that also read
the answers, since wording may carry information about the propensity. Additivity cannot be relaxed to pairwise
effects of the same order: such wording effects can leave every single pair calibrated while the verdicts do not
identify the entropy. With prompts treated as independent draws, the nine primary rows give evidence against the zero expected contrast
of an independent meaning-only channel and the equal expected contrasts of the string-conditional additive model.
The four TriviaQA rows use literal strings and meanings from the reference partition (\cref{sec:numerics}).

\paragraph{Contributions.}
\begin{itemize}[leftmargin=*,nosep]
  \item The minimax rate above, with matching bounds on every polynomial window and the phases in $\beta$,
        and, whenever the whole class is feasible, consistency exactly when $N_5\to\infty$,
        without a window.
  \item Path invariants that do not depend on the propensity law for any finite number of meanings and are the negatives
        of Boolean cumulants of the path moments, and an explicit estimator built from them
        that uses neither $B$ nor the propensity law, with an upper bound that needs no weak-signal window.
  \item Lower bounds from two families of laws with matched tree moments, and two
        comparisons: at a fixed positive distance from the curve the minimax rate is $\min\{1,N_4^{-1/2}\}$,
        and when the propensity is independent of the meaning with a known third moment,
        an estimator that uses only trees on four answers suffices.
  \item A proof that additivity cannot be relaxed to calibrated pairwise effects of the same order,
        and a testable consequence of additivity, evaluated on nine archived judge
        configurations.
\end{itemize}

\section{Setup}
\label{sec:model}

\paragraph{Model.}
Fix a prompt and a bound $B\ge0$. The pairs $(Z_i,b_i)$, $i=1,\dots,n$, are i.i.d.\ from a law $Q$ on
$[3]\times[-B,B]$ with $\E[b_1\mid Z_1]=0$; $Z_i$ is the meaning of answer $i$ and $b_i$ its propensity. Let
$\theta_c:=Q(Z_1=c)$; the vector $\theta=(\theta_1,\theta_2,\theta_3)$ is a point of the simplex $\Simplex$.
Given all pairs, the verdicts $A_{ij}$, $i<j$, are independent with
\[
  A_{ij}\sim\Bern(q+\Delta g_{ij}),\qquad g_{ij}:=\ind\{Z_i=Z_j\}+b_i+b_j .
\]
We set $A_{ji}:=A_{ij}$. The baseline $q$ and the signal strength $\Delta>0$ are known, and only $A=(A_{ij})$ is
observed. Let $\cPB$ be
the set of all such laws $Q$. A law is \emph{feasible} if $q+\Delta g_{12}\in[0,1]$ almost surely. Under
\[
  \RR\qquad q\ge2B\Delta\quad\text{and}\quad q+(1+2B)\Delta\le1
\]
every law in $\cPB$ is feasible.

\paragraph{Risk.}
The target is $H(\theta):=-\sum_c\theta_c\log\theta_c$ in nats, with $0\log0:=0$. For a class $\cC\subseteq\cPB$,
\[
  \Rstar(\cC):=\inf_{\hH}\ \sup_{Q\in\cC,\ Q\text{ feasible}}\E_Q\big(\hH-H(\theta)\big)^2,
\]
where the infimum is over all estimators, that is, functions of $A$ that may depend on $n$, $q$, $\Delta$ and the class. We write $\Rstar:=\Rstar(\cPB)$ and,
for $\Theta\subseteq\Simplex$, $\Rstar(\Theta):=\Rstar(\{Q\in\cPB:\theta(Q)\in\Theta\})$.

\paragraph{Scales.}
Let $\delta:=n\Delta^2$, $N_v:=n^v\Delta^{2(v-1)}=n\delta^{v-1}$, $m_v:=\min\{n,N_v\}$ and
$\psi(x):=\min\{1,x^{-1}\log^2(e+x)\}$. Further $P_k:=\sum_c\theta_c^k$,
$e_2:=\theta_1\theta_2+\theta_1\theta_3+\theta_2\theta_3$, $e_3:=\theta_1\theta_2\theta_3$ and $\mu_k:=\E b_1^k$.
Under \RR{} and for $n\ge2v$, a tree statistic on $v$ answers has variance $O_{v,B}(1/m_v)$ (\cref{lem:var}).

\section{Main results}
\label{sec:results}

\begin{table*}[t]
  \centering
  \caption{Three meanings: how the judge model sets the minimax squared risk of semantic entropy and the
  consistency threshold for $\Delta=n^{-\beta}$, with $N_v=n^v\Delta^{2(v-1)}$ and $q\in[q_0,1-q_0]$. Every rate
  holds on fixed polynomial windows $n\Delta^2\le n^{-\kappa}$, and the three propensity rows hold for every fixed
  $B>0$. In the class $\mathcal U$ of \citet{liu2026pairdependent} the tree
  moments on at most five vertices identify the distribution of meanings, and $\mathcal U_4$ is the subclass in
  which four suffice. The equitable point is the
  distribution at which all meanings have the same expected offset, and $e^{-\Theta(N_5)}$ is the cost of
  separating the double pair.}
  \label{tab:comparison}
  \small
  \setlength{\tabcolsep}{3.5pt}
  \begin{tabular}{@{}>{\raggedright\arraybackslash}p{4.9cm}>{\raggedright\arraybackslash}p{5.9cm}p{1.5cm}>{\raggedright\arraybackslash}p{3.4cm}@{}}
    \toprule
    Judge model and class & Minimax squared risk & Consistent iff & Families witnessing the bounds\\
    \midrule
    homogeneous judge \citep{yu2026rarity} & $\min\{1,N_3^{-1/2}\}$ & $\beta<3/4$ & near a vertex\\
    known pairwise channel $M\in\mathcal U_4$ \citep{liu2026pairdependent} & $\min\{1,N_4^{-1/3}\}$ & $\beta<2/3$ &
      near the equitable point\\
    known pairwise channel $M\in\mathcal U$ with an admissible double pair \citep{liu2026pairdependent} &
      $\min\{1,N_4^{-1/3}\}+e^{-\Theta(N_5)}$ & $\beta<5/8$ & near the equitable point; the double pair\\
    \addlinespace
    unknown propensity, full class $\cPB$ &
      $\min\{1,N_4^{-1/2}\}+\min\{1,N_5^{-1}\log^2(e+N_5)\}$ & $\beta<5/8$ &
      near a vertex; along $P_2=\tfrac23$ toward a face\\
    unknown propensity, $|P_2-\tfrac23|\ge\rho$ with fixed $0<\rho<\tfrac13$ & $\min\{1,N_4^{-1/2}\}$ & $\beta<2/3$ &
      near a vertex\\
    independent propensity, third moment known to be zero & $\min\{1,N_4^{-1/2}\}$ &
      $\beta<2/3$ & near a vertex\\
    \bottomrule
  \end{tabular}
\end{table*}

\begin{theorem}[Minimax rate]
\label{thm:main}
Let $q_0\in(0,\tfrac12]$, $\kappa\in(0,1)$ and $B>0$, and put $a:=\min\{1,\tfrac{5B}3\}$ and
$b_0:=\min\{B,\tfrac12\}$. There are $c^\circ,c_V>0$ depending only on $(q_0,\kappa)$, constants $\Ccur,\Cvert$
depending only on $B$, and $n_0$ depending only on $(q_0,\kappa,B)$ such that for all $n\ge n_0$,
$q\in[q_0,1-q_0]$ and $\Delta>0$ with $n\Delta^2\le n^{-\kappa}$, condition \RR{} holds and
\begin{align*}
  \Rstar&\ge\tfrac12\Big[c^\circ\min\{a^6,\psi(N_5)\}+c_V\min\Big\{\frac{b_0^2}{16},N_4^{-1/2}\Big\}\Big],\\
  \Rstar&\le\Ccur\,\psi(N_5)+\Cvert\min\{1,N_4^{-1/2}\}.
\end{align*}
The upper bound is attained by the estimator $\hH$ of \cref{alg:estimator}. Consequently:
\begin{enumerate}[label=(\roman*),leftmargin=*,nosep]
  \item along any sequence in such a window, $\Rstar\to0$ if and only if $N_5\to\infty$;
  \item if also $n\Delta^2\le n^{-1/5}$, then
        $c^\circ\min\{a^6,\psi(N_5)\}\le\Rstar\le(\Ccur+\Cvert)\psi(N_5)$;
  \item for $\Delta=n^{-\beta}$ with fixed $\beta>\tfrac12$, $\Rstar$ is of order $n^{-(2-3\beta)}$ for
        $\beta<\tfrac35$, $n^{-1/5}\log^2n$ for $\beta=\tfrac35$, $n^{-(5-8\beta)}\log^2n$ for
        $\tfrac35<\beta<\tfrac58$, and $1$ for $\beta\ge\tfrac58$.
\end{enumerate}
\end{theorem}

\begin{figure}[t]
  \centering
  \includegraphics[width=\textwidth]{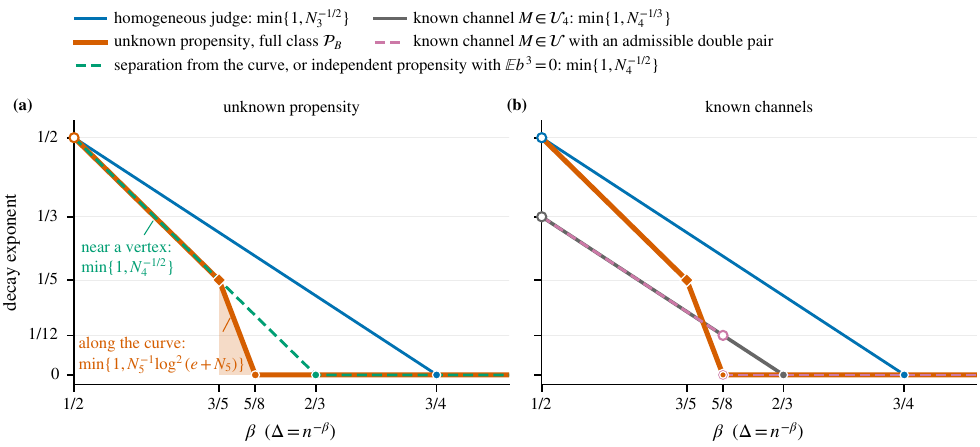}
  \caption{Limiting decay exponent $\lim_{n\to\infty}(-\log R_n/\log n)$ of the minimax squared risk $R_n$ of semantic entropy for each judge model in the legend, with three meanings, $\Delta=n^{-\beta}$ and $q\in[q_0,1-q_0]$; the propensity classes are taken for a fixed $B>0$. (a) Unknown propensity. On the full class $\cPB$ the exponent is $2-3\beta$ up to the diamond at $\beta=\tfrac35$, where the term $\min\{1,N_5^{-1}\log^2(e+N_5)\}$ of the curve takes over from the term $\min\{1,N_4^{-1/2}\}$ of the vertex, and $5-8\beta$ up to the threshold $\tfrac58$. For $\tfrac35\le\beta<\tfrac58$, shaded, the risk carries a factor $\log^2n$. An independent propensity with unknown third moment has the same exponent. Fixed separation from the curve and an independent propensity with third moment known to be zero leave only the vertex term, with threshold $\tfrac23$; the homogeneous judge \citep{yu2026rarity} has threshold $\tfrac34$. (b) Known pairwise channels \citep{liu2026pairdependent}. For a channel in $\mathcal U_4$ the threshold is $\tfrac23$; with an admissible double pair the exponent jumps at $\beta=\tfrac58$ from the left limit $\tfrac1{12}$, open circle, to $0$, so the threshold is that of the full propensity class. A dot on the axis marks the threshold of each model, beyond which its exponent is $0$; open circles at $\beta=\tfrac12$ mark the excluded endpoint $n\Delta^2=1$. The rates hold on fixed polynomial windows, which cover every fixed $\beta>\tfrac12$.}
  \label{fig:exponents}
\end{figure}

The term in $N_4$ comes from distributions near a vertex and the term in $N_5$
from the curve $P_2=\tfrac23$. The lower bound with the factor $\log^2$ is attained by a family that approaches a
face of the simplex along this curve. \Cref{fig:exponents} compares the exponents of part (iii) with those of the other classes in \cref{tab:comparison}. The bound $B$ enters the lower bound only through the caps $a^6$ and
$b_0^2/16$. Consistency needs no window: for fixed $B>0$ and any sequence of calibrations with
$q\in[q_0,1-q_0]$ that satisfy \RR, $\Rstar\to0$ if and only if $N_5\to\infty$ (\cref{cor:consistency}).
The proof is in the appendix, with the threshold $n_0$.

\section{The upper bound}
\label{sec:estimator}

The edge moment gives $P_2$ and hence $e_2=(1-P_2)/2$. Once a second statistic gives $e_3$, the roots of
$x^3-x^2+e_2x-e_3$ are the three masses in some order, and these determine the entropy. The difficulty is to obtain
$e_3$ from moments that do not involve the unknown propensity law.

\subsection{Path moments and invariants}

\begin{figure}[t]
  \centering
  \includegraphics[width=\textwidth]{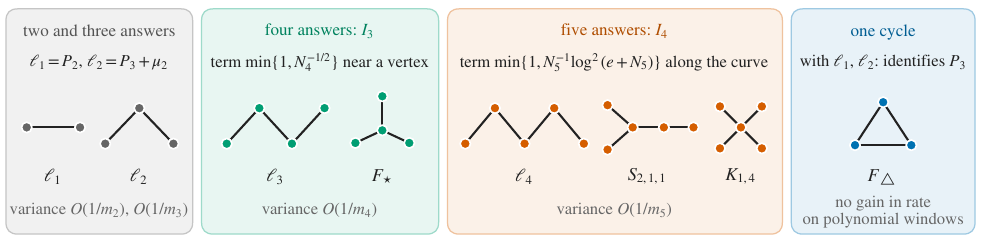}
  \caption{The trees on two to five answers and the triangle, grouped by their role. Paths, the star with three leaves and the triangle are labeled by their moments $\ell_k$, $F_\star$ and $F_\triangle$; the two other trees on five answers are labeled by name: $S_{2,1,1}$ has a vertex of degree three and $K_{1,4}$ is the star with four leaves. Under \RR{} and for $n\ge2v$ the statistic of a tree on $v$ answers has variance $O(1/m_v)$ with $m_v=\min\{n,N_v\}$; on the weak-signal windows, $m_{v+1}=n\Delta^2\,m_v<m_v$, so this bound grows with the number of answers. The propensity enters the path moments only through $\mu_2$; $I_3$ combines the paths with at most three edges and $I_4$ those with at most four. Along the curve family the moments of the edge, the wedge, the path with three edges and the star with three leaves are constant, and the trees on five answers decide the term $\min\{1,N_5^{-1}\log^2(e+N_5)\}$. Near a vertex the edge and the wedge are constant, and the trees on four answers decide the term $\min\{1,N_4^{-1/2}\}$. Together with the edge and the wedge, the triangle identifies $P_3$ at the population level through $F_\triangle-3\ell_1\ell_2=(1-3\ell_1)P_3$ when $P_2>\tfrac13$, and for three meanings, $P_2=\tfrac13$ forces the uniform distribution; on polynomial windows the triangle does not improve the rate.}
  \label{fig:trees}
\end{figure}

Let $X_{ij}:=(A_{ij}-q)/\Delta$, so that $\E[X_{ij}\mid Z,b]=g_{ij}$, and let $\ell_k:=\E\prod_{a=1}^kg_{a-1,a}$ be
the moment of the path with $k$ edges (\cref{fig:trees}).

\begin{proposition}[Path moments and invariants]
\label{prop:paths}
For any finite number of meanings and any law with $\E[b\mid Z]=0$ and $|b|\le B$,
\begin{align*}
  \ell_1&=P_2,\qquad \ell_2=P_3+\mu_2,\qquad \ell_3=P_4+2P_2\mu_2,\\
  \ell_4&=P_5+\mu_2(2P_3+P_2^2)+\mu_2^2,
\end{align*}
and the combinations
\begin{align*}
  I_3&:=-\ell_3+2\ell_1\ell_2-\ell_1^3,\\
  I_4&:=-\ell_4+2\ell_1\ell_3+\ell_2^2-3\ell_1^2\ell_2+\ell_1^4
\end{align*}
do not depend on the propensity law. For three meanings,
\begin{align*}
  I_3&=c_0(P_2)+(6P_2-4)\,e_3,\\
  c_0(p)&:=\tfrac12(5p^2-4p+1)-p^3,\\
  I_4&=J(e_2,e_3),\\
  J(e_2,e_3)&:=16e_2^4-4e_2^3+(7e_2-36e_2^2)e_3+9e_3^2,
\end{align*}
and $\partial_{e_3}J\ge\tfrac{11}{150}$ whenever $e_2\in[\tfrac3{20},\tfrac{11}{60}]$.
\end{proposition}

The proof expands the product over the edges of a path: each vertex lies on at most two edges, a propensity that
occurs once has conditional mean zero, and one that occurs twice contributes $\mu_2$ and cuts the path
(\cref{lem:path,lem:inv4,lem:inv5}). In generating-function form, with $\ell_0:=1$, $L(t):=\sum_{k\ge0}\ell_kt^k$ and
$g(t):=\sum_c\theta_c/(1-t\theta_c)$,
\[
  \frac1{L(t)}=\frac1{g(t)}-\mu_2t^2 .
\]
This is the additivity of Boolean cumulants \citep{speicher1997boolean}: the zero conditional mean makes the
integral operators of the meaning kernel and of the propensity kernel Boolean independent, the propensity changes
the second cumulant only, and $I_3$ and $I_4$ are the negatives of the third and fourth cumulants of the sequence
$(\ell_k)$ (\cref{rem:boolean}).

\begin{figure}[t]
  \centering
  \includegraphics[width=\textwidth]{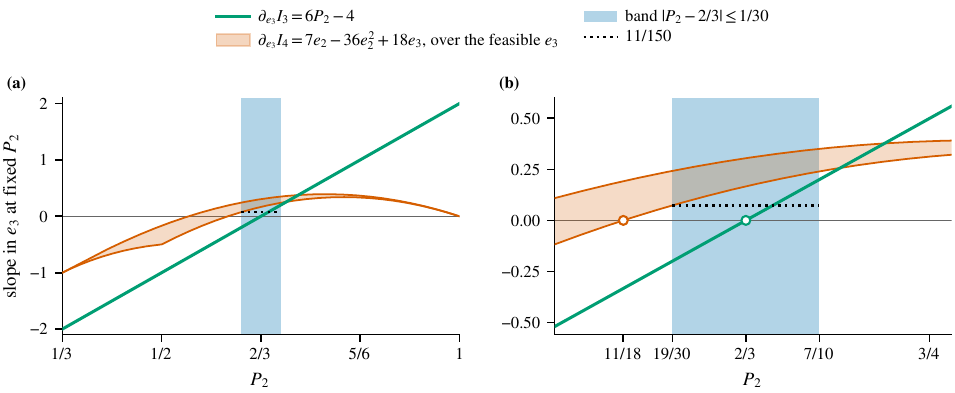}
  \caption{Slopes in $e_3$ of the two invariants at fixed $P_2$, for three meanings. The line is $\partial_{e_3}I_3=6P_2-4$, which vanishes on the curve $P_2=\tfrac23$. The shaded range is that of $\partial_{e_3}I_4=7e_2-36e_2^2+18e_3$ over the values of $e_3$ compatible with $e_2=(1-P_2)/2$. On the closed band $|P_2-\tfrac23|\le\tfrac1{30}$ the slope of $I_4$ is at least $\tfrac{11}{150}$, dotted; it vanishes at $P_2=\tfrac{11}{18}$ on a face of the simplex and tends to zero at a vertex. The switching estimator uses the estimate $\hI_4$, built from paths on up to five answers, only when $|\hp-\tfrac23|<\rho_0^*$, with $\rho_0^*\le\tfrac1{30}$, and $\hI_3$ otherwise. Panel (b) enlarges (a) around the band.}
  \label{fig:slopes}
\end{figure}

The slope $6P_2-4$ of $I_3$ in $e_3$ vanishes on the curve $P_2=\tfrac23$, so the four-answer path invariant
gives $e_3$ only away from it. On the curve, $e_2=\tfrac16$ and the slope of $I_4$ is $\tfrac16+18e_3>0$. \Cref{fig:slopes} shows the slope of $I_3$ and the range of the slope of $I_4$ at each $P_2$. The
entropy stays identified on three answers through the triangle moment $F_\triangle$, which satisfies
$F_\triangle-3\ell_1\ell_2=(1-3\ell_1)P_3$ (\cref{rem:triangle}), but on polynomial windows, subgraphs with a cycle do not help the rate.

\subsection{The estimator}
\begin{algorithm}[t]
\caption{The switching estimator $\hH$ ($n\ge10$)}
\label{alg:estimator}
\begin{algorithmic}[1]
  \STATE $X_{ij}\gets(A_{ij}-q)/\Delta$; for $k=1,\dots,4$ let $\hell_k$ be the average of
         $\prod_{a=1}^kX_{i_{a-1}i_a}$ over all tuples $(i_0,\dots,i_k)$ of distinct answers
  \STATE $\hp\gets\min\{1,\max\{\tfrac13,\hell_1\}\}$; $\he_2\gets\tfrac12(1-\hp)$
  \STATE $\rho_0^*\gets\min\{\tfrac1{30},\sqrt{n\Delta^2}\}$
  \IF{$|\hp-\tfrac23|\ge\rho_0^*$}
    \STATE $\hI_3\gets-\hell_3+2\hp\,\hell_2-\hp^{\,3}$
    \STATE $\he_3\gets\min\big\{\tfrac1{27},\max\big\{0,\frac{\hI_3-c_0(\hp)}{6\hp-4}\big\}\big\}$
  \ELSE
    \STATE $\hI_4\gets-\hell_4+2\hp\,\hell_3+\hell_2^{\,2}-3\hp^{\,2}\hell_2+\hp^{\,4}$
    \STATE $\hat f\gets7\he_2-36\he_2^{\,2}$; $\hat y\gets\max\{0,\hI_4-16\he_2^{\,4}+4\he_2^{\,3}\}$
    \STATE $\he_3\gets\min\big\{\tfrac1{27},\tfrac1{18}\big(\sqrt{\hat f^{2}+36\hat y}-\hat f\big)\big\}$
  \ENDIF
  \STATE choose $\htheta\in\Simplex$ whose $(e_2,e_3)$ is an $\ell_1$-nearest point to $(\he_2,\he_3)$ in
         $\{(e_2,e_3)(\vartheta):\vartheta\in\Simplex\}$, with a fixed rule for ties
  \STATE \textbf{return} $\hH:=H(\htheta)$
\end{algorithmic}
\end{algorithm}

The switching estimator of \cref{alg:estimator} uses only $A$, $n$, $q$ and $\Delta$. Both invariant estimates are evaluated at the clipped
$\hp$.
Let $d:=|P_2(\theta)-\tfrac23|$, $m_\theta:=\max\{m_5,d^2m_4\}$ and
$\hD:=|e_2(\htheta)-e_2(\theta)|+|e_3(\htheta)-e_3(\theta)|$.

\begin{theorem}[Upper bound for every signal strength]
\label{thm:upper}
Let $B\ge0$ and $n\ge10$. There are explicit constants $K_B$, $\Ccur$ and $\Cvert$ depending only on $B$ such that,
for every $\theta\in\Simplex$, every law in $\cPB$ with meaning distribution $\theta$ and every $(q,\Delta)$
satisfying \RR{}:
\begin{enumerate}[label=(\roman*),leftmargin=*,nosep]
  \item $\E\hD^2\le K_B/m_\theta$;
  \item $\E(\hH-H(\theta))^2\le\min\big\{(\log3)^2,\,C_E^2\sqrt{K_B/m_\theta}\big\}$ with $C_E:=\log2+\pi\sqrt3$;
  \item $\E(\hH-H(\theta))^2\le\Ccur\,\psi(m_5)+\Cvert\min\{1,m_4^{-1/2}\}$.
\end{enumerate}
\end{theorem}

No window is required: for $\delta>1$, $m_v=n$. The constants are given in
the appendix, with two pointwise refinements: the risk is $O_{B,\tau}(\psi(m_\theta))$ when two masses are at
least $\tau$ and $O_{B,\tau}(\min\{1,m_\theta^{-1}\})$ when all three are (\cref{thm:upper-full}). In particular, at
a fixed point of the curve with three positive masses the upper bound is $O(1/m_5)$, without a logarithm; the
logarithm belongs to the uniform rate.

\paragraph{Proof sketch.}
The statistic $\hell_k$ is a U-statistic of a tree on $k+1$ vertices with variance at most
$C_{k+1}\bg^{2k}/m_{k+1}$, $\bg:=1+2B$ (\cref{lem:var}). On the four-answer branch the inversion divides by
$6\hp-4$, which gives accuracy $(d\sqrt{m_4})^{-1}$ for $e_3$; on the five-answer branch the slope of $J$ is
bounded below and the accuracy is $m_5^{-1/2}$. The error of $\hp$ may select the branch that does not match the
true side. Both cases are covered: the four-answer bound holds for every $\theta$ with $1/\rho_0^*$ in place of $1/d$,
and a five-answer choice far from the curve forces an error of $\hp$ of order $d$. For
$\delta\le\tfrac1{900}$ the threshold is $\rho_0^*=\sqrt\delta$, which equalizes the two accuracies at the
boundary; for larger $\delta$ it is $\tfrac1{30}$ and $m_4\le900\,m_5$. Both cases give (i). An error $\hD$ in
$(e_2,e_3)$ moves the entropy by at most $C_E\sqrt{\hD}$ in general, and by a multiple of $\hD\log(e/\hD)$ when two
masses are bounded below, which is the case near the curve (\cref{lem:modulus,lem:onesided}). Jensen's inequality
then gives (ii) and (iii).

\section{Lower bounds}
\label{sec:lower}

Both lower bounds use two-point arguments along a path of laws with independent, finitely supported propensities.
Merging the meaning and the propensity atom of an answer into one of $K$ types turns the model on such a path into
a model with a fixed symmetric kernel $M$ on the types, in which only the type law $\pi_u$ moves.

\paragraph{The curve.}
Let $a:=\min\{1,\tfrac{5B}3\}$. On the curve $P_2=\tfrac23$ let the third mass be $u\eps$, $u\in[1,2]$, and let the
propensity take the four values $a\cdot(-\tfrac12,-\tfrac15,\tfrac15,\tfrac35)$ with weights that move so that
\[
  \dd\mu_2=-3\,\dd e_3,\qquad \dd\mu_3=2\,\dd e_3 ;
\]
call these laws $Q^{\mathrm{cur},a}_{\eps,u}$, $0<\eps\le a^3/400$ (\cref{app:curve}). The moments of all trees on
at most four vertices, the edge, the wedge, the path with three edges and the star with three leaves, are then
constant in $u$, while the entropies of the two endpoints differ by at least $\tfrac12\eps\log(1/\eps)$.

\begin{theorem}[Lower bound on the curve]
\label{thm:curve}
Let $B>0$, $q_0\in(0,\tfrac12]$ and $\kappa\in(0,1)$. There are $c^\circ>0$ and $n_C'$ depending only on
$(q_0,\kappa)$ such that for every class $\cC$ containing $Q^{\mathrm{cur},a}_{\eps,1}$ and
$Q^{\mathrm{cur},a}_{\eps,2}$ for all $\eps\in(0,a^3/400]$, all $n\ge n_C'$, $q\in[q_0,1-q_0]$ and
$n\Delta^2\le n^{-\kappa}$,
\[
  \Rstar(\cC)\ \ge\ c^\circ\min\{a^6,\psi(N_5)\}.
\]
\end{theorem}

\begin{figure}[t]
  \centering
  \includegraphics[width=\textwidth]{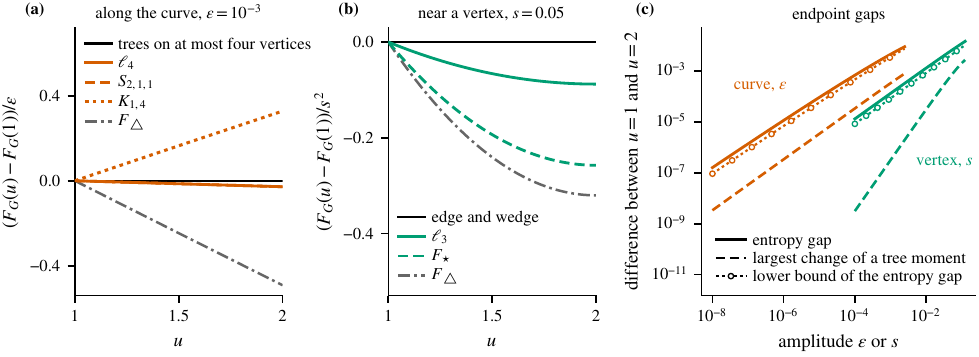}
  \caption{The two families of the lower bounds along $u\in[1,2]$. (a) The curve family $Q^{\mathrm{cur},a}_{\eps,u}$ with $a=1$ and $\eps=10^{-3}$: changes $F_G(u)-F_G(1)$ of the graph moments, divided by $\eps$, for the graphs of \cref{fig:trees}. The moments of the edge, the wedge, the path with three edges and the star with three leaves do not change, while those of the three trees on five answers and of the triangle move at rate $\eps$. The curves of $\ell_4$ and $S_{2,1,1}$ coincide. (b) The vertex family $Q_{s,u}$ with $b_0=\tfrac12$ and $s=0.05$: changes divided by $s^2$. The edge and the wedge do not change, and the trees on four answers and the triangle move at rate $s^2$. (c) Absolute differences between the endpoints $u=1$ and $u=2$ against the amplitude: the entropy (solid), the largest change of a tree moment on five answers along the curve and on four answers near the vertex (dashed), and the lower bounds $\tfrac12\eps\log(1/\eps)$ and $s/12$ (dotted, with open circles). With the testing scales $\eps=\min\{a^3/400,c_1N_5^{-1/2}\}$ and $s=\min\{\bar s,c_2N_4^{-1/4}\}$, the tree terms of the information stay bounded, and the squared entropy gaps give the two terms of the lower bound.}
  \label{fig:families}
\end{figure}

\paragraph{The vertex.}
Let $b_0:=\min\{B,\tfrac12\}$. Near a vertex, give the two rare meanings total mass of order $s$, split it in
the proportion $u:(4-u)$ and let $u$ move over $[1,2]$, adjusting the total so that $P_2=1-2s$ stays fixed. The
propensity takes the values $(-b_0,0,b_0)$ with a variance that moves by $-3\,\dd e_3$, which compensates the wedge.
Call these laws $Q_{s,u}$, $u\in[1,2]$, $0<s\le b_0/4$ (\cref{app:vertex}). The split changes a graph moment only
through two adjacent rare vertices, and the total rare mass and the propensity variance each move at rate $s^2$,
so the derivative of every graph moment is $O_G(s^2)$. The edge and wedge moments are constant, and the entropies
of the endpoints differ by at least $s/12$. \Cref{fig:families} shows the changes of the graph moments along both paths and the entropy gaps between their endpoints.

\begin{theorem}[Lower bound near a vertex]
\label{thm:vertex}
Let $B>0$, $0<\bar s\le b_0/4$, $q_0\in(0,\tfrac12]$ and $\kappa\in(0,1)$. There are $c_V>0$ and $n_V$ depending
only on $(q_0,\kappa)$ such that for every class $\cC$ containing $Q_{s,1}$ and $Q_{s,2}$ for all
$s\in(0,\bar s]$, all $n\ge n_V$, $q\in[q_0,1-q_0]$ and $n\Delta^2\le n^{-\kappa}$,
\[
  \Rstar(\cC)\ \ge\ c_V\min\{\bar s^{\,2},N_4^{-1/2}\}.
\]
\end{theorem}

\paragraph{Information along the paths.}
The Fisher information $\cI(u)$ of the verdict graph is bounded through an inequality for $K$ types and a fixed
kernel (\cref{prop:info}). It extends the inequality of \citet{liu2026pairdependent} from three meanings to $K$
types with a fixed kernel, by the same proof. Let the kernel be
symmetric and bounded by $\Mhi$, let $q\in[q_0,1-q_0]$, and let $u\mapsto\pi_u$ be a positive real-analytic path
with $\|\dot\pi_u\|_1\le L$ and $|\dot\pi_{u,a}|\le L\pi_{u,a}$ for every type $a$. Let $v_*\ge2$, $r\ge1$ and
$D_0\ge r+2$ be integers and $0\le\eps'\le1$. Suppose that the moments of all trees on fewer than $v_*$ vertices
are constant along the path, and that the moments of the trees on $v_*$ to $r$ vertices and of the connected
unicyclic graphs on at most $r$ vertices have derivatives at most $L\eps'$ in absolute value. Then there are $C$,
$n_I$ and $\varsigma_0$ depending only on $(K,\Mhi,L,q_0,r,D_0)$ such that for $n\ge n_I$, $\delta\le1$ and
$\sqrt\delta\log n\le\varsigma_0$,
\begin{align*}
  \cI(u)\le C\Big[&N_{v_*}\eps'^2+\delta^3\eps'^2+\frac{\delta^5}{n}+n\delta^r\\
  &+n^{r+3}\delta^{D_0+1}(\log n)^{2(D_0-r)}\\
  &+n^{4D_0+1}e^{-q_0^2\log^2n/36}\Big].
\end{align*}
We apply it twice: on the curve with $(K,v_*)=(12,5)$, $r\ge5$ and $\eps'=\eps$
(\cref{prop:curve-info}), and near the vertex with $(K,v_*)=(9,4)$, $r\ge4$ and $\eps'=s^2$
(\cref{prop:vertex-info}). The first term is the contribution of trees, $N_5\eps^2$ or $N_4s^4$. The second and
third come from subgraphs with cycles, $\delta^3\eps^2+\delta^5/n$ on the curve and $\delta^3s^4+\delta^5/n$ near
the vertex, and the last three from larger subgraphs and a Taylor remainder. Trees alone do not bound the
information: along the curve path the triangle moment equals $P_3+2\mu_2$ and has derivative $-3\dot e_3$.

\paragraph{Testing scales.}
Take $\eps=\min\{a^3/400,c_1N_5^{-1/2}\}$ on the curve and $s=\min\{\bar s,c_2N_4^{-1/4}\}$ near the vertex, with
$c_1,c_2$ depending only on $(q_0,\kappa)$. The tree term is then at most $\tfrac18$, and on the window
$\delta\le n^{-\kappa}$ a choice of $r>1/\kappa$ and $D_0\ge(r+4)/\kappa$ makes each of the five other terms tend
to zero. The two endpoints are then within total variation $\tfrac14$ (\cref{lem:hellinger}), and the two-point
bound (\cref{lem:twopoint}; \citealp{tsybakov2009introduction}) gives a lower bound proportional to
$\eps^2\log^2(1/\eps)$ on the curve and to $s^2$ near the vertex. When the caps $a^3/400$ and $\bar s$ are active
these are at least constant multiples of $a^6$ and $\bar s^{\,2}$. Since every law of both families lies in $\cPB$,
\cref{thm:curve,thm:vertex} with $\bar s=b_0/4$ and \cref{thm:upper} give \cref{thm:main}.

\section{Two comparisons}
\label{sec:comparisons}

Two subclasses show where the five-answer term comes from.

\begin{corollary}[Fixed separation from the curve]
\label{cor:separated}
Let $B>0$, $q_0\in(0,\tfrac12]$, $\kappa\in(0,1)$ and $0<\rho<\tfrac13$, and let
\[
  \Simplex(\rho):=\big\{\theta\in\Simplex:\ |P_2(\theta)-\tfrac23|\ge\rho\big\}.
\]
For $n\ge\max\{n_V,10,\lceil((1+2B)/q_0)^2\rceil\}$, $q\in[q_0,1-q_0]$ and $n\Delta^2\le n^{-\kappa}$,
\[
  c\,\min\{1,N_4^{-1/2}\}\le\Rstar(\Simplex(\rho))\le C\,\min\{1,N_4^{-1/2}\},
\]
with $c,C>0$ depending only on $(q_0,\kappa,B,\rho)$; the upper bound is attained by $\hH$. Along sequences in
such a window, $\Rstar(\Simplex(\rho))\to0$ if and only if $N_4\to\infty$, which for $\Delta=n^{-\beta}$ means
$\beta<\tfrac23$.
\end{corollary}

The proof is in \cref{app:vertex}.
Separation restricts only the meaning marginal of $Q\in\cPB$. Removing the curve alone does not lower the
minimax risk: at a given $n$ the law of the verdicts and the entropy are continuous in the law of $(Z_1,b_1)$, so
the two endpoints of the curve family can be moved slightly off the curve and the lower bound of
\cref{thm:curve} persists.

\begin{corollary}[Independent propensity]
\label{cor:independent}
Let $\cPperp\subseteq\cPB$ be the laws under which the propensity is independent of the meaning, and
$\cPperp(\bmu)$ those with $\E b_1^3=\bmu$.
\begin{enumerate}[label=(\alph*),leftmargin=*,nosep]
  \item For $B\ge0$, every real $\bmu$, $n\ge8$ and \RR{}, an estimator $\hH^\star$ that uses only tree
        statistics on at most four answers satisfies
        $\E(\hH^\star-H(\theta))^2\le C_T\min\{1,m_4^{-1/2}\}$ for every law in $\cPperp(\bmu)$, with $C_T$
        depending only on $B$.
  \item For $B>0$, $\bmu=0$, $q_0\in(0,\tfrac12]$, $\kappa\in(0,1)$,
        $n\ge\max\{n_V,8,\lceil((1+2B)/q_0)^2\rceil\}$, $q\in[q_0,1-q_0]$ and $n\Delta^2\le n^{-\kappa}$,
        $c_V\min\{b_0^2/16,N_4^{-1/2}\}\le\Rstar(\cPperp(0))\le C_T\min\{1,N_4^{-1/2}\}$.
  \item For $B>0$, under the hypotheses of \cref{thm:main}, both bounds of \cref{thm:main} hold with
        $\Rstar(\cPperp)$ in place of $\Rstar$.
\end{enumerate}
\end{corollary}

At $\beta=\tfrac58$ the comparison is sharpest: the risk is of constant order on $\cPB$ and on $\cPperp$, and of
order $n^{-1/8}$ on $\Simplex(\rho)$ and on $\cPperp(0)$. Under independence the star with three leaves has moment $\Fstar=P_4+3P_2\mu_2+\mu_3$, so
\[
  \Fstar-\ell_3=P_2\mu_2+\mu_3 ,
\]
and a known third moment yields $\mu_2$, then $P_3=\ell_2-\mu_2$, from trees on four answers (\cref{app:independent}).
Both lower-bound families have independent propensities, which gives (c): within the independent subclass the
five-answer term is the price of an unknown third moment. The matching rate in (b) is proved for the known value
zero only. Independence enters the proof of (a) only through $\Cov(\theta_{Z_1},b_1^2)=0$: in the full class the
star moment is $P_4+3\,\E[\theta_Zb^2]+\mu_3$, so that
$\Fstar-\ell_3=P_2\mu_2+\mu_3+3\Cov(\theta_{Z_1},b_1^2)$. Part (a) therefore holds for every law with
vanishing covariance, and (b) for the minimax risk over that class, for instance when the conditional variance
of the propensity is the same for all meanings (\cref{rem:general-star}). Attributing the five-answer term to an unknown third moment is thus a statement about laws with vanishing covariance.

\section{Numerical illustration and archived judges}
\label{sec:numerics}

\begin{figure*}[t]
  \centering
  \includegraphics[width=\textwidth]{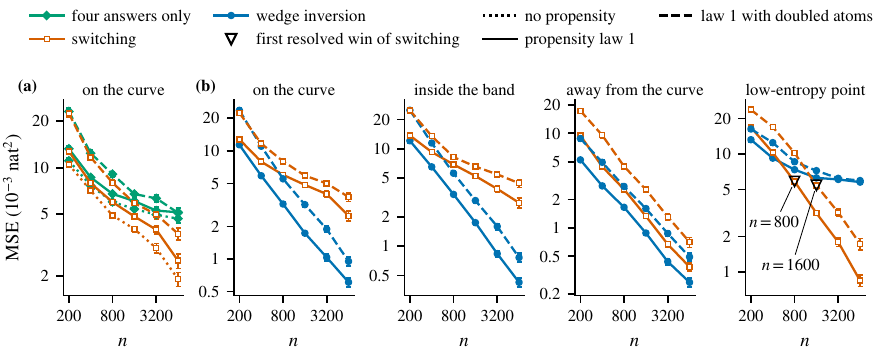}
  \caption{Simulation with $q=0.3$ and $\Delta=n^{-1/2}$, an illustration of the mechanism at a fixed
  signal-to-noise ratio. Here $n\Delta^2=1$, so $N_4=N_5=n$: the simulation compares the inversions at equal
  effective sample sizes and does not test the minimax rates. Points are mean squared errors of entropy estimates with one Monte Carlo
  standard error, from $1000$ replicates for $n\le1600$, $400$ for $n=3200$ and $200$ for $n=6400$.
  (a) At the point of the curve $P_2=\tfrac23$ with smallest mass $\tfrac1{20}$, the estimator restricted to the
  four-answer invariant against switching, without propensity and under two propensity laws; switching has the
  smaller error in every cell.
  (b) Wedge inversion, which ignores the propensity, against switching under the two laws: at the same point of
  the curve, at $(\tfrac{41}{50},\tfrac3{25},\tfrac3{50})$ inside the band, at $(\tfrac12,\tfrac3{10},\tfrac15)$
  away from the curve, and at $(\tfrac12,\tfrac9{20},\tfrac1{20})$, whose entropy is low for its $P_2$. Under
  propensity, wedge inversion keeps a limiting bias, which is largest at this last point;
  there a triangle marks the smallest tested $n$ at which switching has the smaller error by more than two
  standard errors of the paired difference. Vertical scales differ between panels.}
  \label{fig:simulation}
\end{figure*}

\paragraph{Simulation.}
The simulation illustrates three consequences of \cref{prop:paths} at $n\Delta^2=1$: the wedge moment moves by
$\mu_2$, the five-answer invariant keeps a positive slope in $e_3$ on the curve where the four-answer invariant
loses it, and an inversion that ignores the propensity keeps a bias whose size depends on where the entropy lies
in the range that $P_2$ leaves open. We simulate the model with $q=0.3$, $\Delta=n^{-1/2}$ and $n$ from $200$ to $6400$, at four meaning distributions
and under three propensity laws: none, a law whose conditional variance depends on the meaning, and the same law
with doubled atoms. This gives $72$ cells and $55200$ replicates. Three estimators share
the final projection: wedge inversion, which solves $\hell_2=P_3$ for $e_3$ as under a homogeneous judge, the
estimator that always uses the four-answer invariant, and the switching estimator. A comparison of two estimators in
a cell is \emph{resolved} when the paired difference of their mean squared errors exceeds two of its own standard
errors in absolute value.

On the curve, switching has a smaller error than the estimator that always uses $I_3$ in all $18$ cells, with
and without propensity (\cref{fig:simulation}a): this is what the fifth answer buys over the four-answer path
invariant, whose estimating equation does not identify $e_3$ on the curve (\cref{tab:sim-limits}). At this curve
point, the triangle inversion of \cref{rem:triangle}, which recovers $P_3$ on three answers from
$F_\triangle-3\ell_1\ell_2=(1-3\ell_1)P_3$ with denominator $-1$, still identifies $e_3$ under propensity. With
the same calibration, projection and draws, the paired difference favors switching in all $18$ cells and exceeds
two standard errors in all but one, $n=3200$ under the doubled law.

The wedge moment moves by $\mu_2$: on the curve at $n=6400$ under the first law the mean
of $\hell_2-P_3$ is $0.0796\pm0.0013$ against $\mu_2=0.0780$. What this costs wedge inversion depends on where the
entropy lies in the range that $P_2$ leaves open. With population moments as input, switching returns $H(\theta)$
at all four distributions, while under either law, wedge inversion returns the largest entropy compatible with
$P_2$. That exceeds $H(\theta)$ by $0.0184$, $0.0075$ and $0.0031$ nat at the three planned distributions, whose
entropy is close to this maximum, and by $0.0740$ nat at the low-entropy point, whose entropy is close to the
minimum (\cref{tab:sim-limits}).

\begin{table}[t]
  \centering
  \caption{Entropy in nats obtained from the population path moments by the three inversions. The rows are the
  same under the two laws with propensity. The entry $0/0$ refers to the four-answer estimating equation, which
  does not identify $e_3$ on the curve; the convention $\he_3=0$ of the estimator for a vanishing denominator is a
  sampling rule and not a limit. Without propensity every inversion that is identified returns $H(\theta)$.}
  \label{tab:sim-limits}
  \small\setlength{\tabcolsep}{5pt}
  \begin{tabular}{lrrrrrr}
\toprule
distribution & $P_2$ & $H(\theta)$ & wedge & four only & switching & wedge $-$ $H(\theta)$\\
\midrule
on the curve & 0.6667 & 0.6107 & 0.6291 & $0/0$ & 0.6107 & +0.0184\\
in the band & 0.6904 & 0.5860 & 0.5934 & 0.5860 & 0.5860 & +0.0075\\
off the curve & 0.3800 & 1.0297 & 1.0328 & 1.0297 & 1.0297 & +0.0031\\
low-entropy point & 0.4550 & 0.8557 & 0.9297 & 0.8557 & 0.8557 & +0.0740\\
\bottomrule
\end{tabular}

\end{table}

The finite-sample comparison follows this geometry (\cref{fig:simulation}b). At the low-entropy point, where the
limiting bias of wedge inversion is largest, switching first wins at $n=800$ under the first law and at $n=1600$
under the doubled law, and all twelve comparisons there are resolved. The errors of wedge inversion
and switching at $n=6400$ are $5.77$ against $0.84$ and $5.95$ against $1.73$, in units of $10^{-3}\,\mathrm{nat}^2$. In all
seven cells that switching wins there, every replicate takes the four-answer branch. Among the $36$ cells with propensity
at the three planned distributions, wedge inversion has the smaller error in $33$, switching in $1$, and $2$ are
unresolved. At $n=6400$ all six estimated comparisons favor wedge inversion, whose bias there is smaller than
the finite-sample error of the correction. By \cref{thm:upper} the risk of switching tends to zero on the line $n\Delta^2=1$
while wedge inversion keeps its limiting bias. Switching therefore eventually has the smaller expected mean
squared error at each of the three distributions; the crossover sample size is unknown. Without propensity, wedge inversion is consistent and has the smaller error near the curve at each tested $n\ge800$, the price of a guarantee for switching that
holds whatever the propensity law: at $n=6400$ the errors of wedge inversion and switching are $0.59$ against
$1.90$ on the curve, in the same units (\cref{app:numerics}).

\paragraph{Archived judges.}
The model has a testable consequence. Take two answers $i,i'$ with the same meaning $c$, the centers, and let
$D_j:=A_{ij}-A_{i'j}$ for a partner $j$. For four distinct answers, in the archives four distinct strings, the
model gives
\[
  \E\big[\tfrac12D_jD_k\mid\text{meanings}\big]=\Delta^2\Var(b\mid Z=c),
\]
whatever the meanings of the partners $j$ and $k$. The archives select answers by their strings, so the null
hypothesis is conditional: given the archived strings and all meanings and propensities, the four
verdicts are independent with the probabilities of \cref{sec:model}. The conditional mean of $\tfrac12D_jD_k$ is
then $\tfrac12\Delta^2(b_i-b_{i'})^2$ for every partner pair. We average $\tfrac12D_jD_k$ over three strata, both
partners with the meaning of the centers, exactly one, or neither, with the same center pairs and equal weight
for every prompt, and write $T_{\mathrm{ss}}$, $T_{\mathrm{sd}}$, $T_{\mathrm{dd}}$. Under the null the three
have equal expectations. We evaluate them on two archives of stored verdicts (\cref{app:numerics}). The first has templated answers
to SciQ items \citep{welbl2017crowdsourcing} and five judges under a strict bidirectional-entailment rule: four
natural language inference models and Qwen2.5-14B-Instruct \citep{yang2024qwen25}. The second has $30$ answers generated by
Llama-3.1-8B-Instruct \citep{grattafiori2024llama3} for each TriviaQA prompt \citep{joshi2017triviaqa}, four judges, literal strings, and
meanings given by a reference partition from Qwen3.8-27B \citep{qwen2026qwen38}. These are the nine primary rows.

Under a judge whose verdicts are independent given the archived strings and the meanings, with probabilities that
depend on the two meanings only, as for the known channels of earlier work, all three contrasts have expectation
zero, because the two centers share a meaning. Neither this prediction nor that of the additive null depends on
the number of meanings. In all nine rows the interval of $T_{\mathrm{ss}}$ lies above zero, and
$T_{\mathrm{ss}}$ exceeds both $T_{\mathrm{sd}}$ and $T_{\mathrm{dd}}$ with both paired $95\%$
prompt-bootstrap intervals above zero, on $80$ shared templated SciQ prompts and $55$ eligible TriviaQA
prompts (\cref{tab:judges-primary}). After string normalization under the same reference, $28$ prompts remain, two
of the four rows keep an interval of $T_{\mathrm{ss}}$ above zero, and none is ordered
(\cref{tab:judges-sensitivity}). On those $28$ prompts with literal strings, three rows remain ordered and one
becomes unresolved (\cref{tab:judges-common}). The same-meaning-partner contrast is positive and largest in each of the nine primary rows. With prompts treated
as independent draws and with literal strings and reference meanings on TriviaQA, the rows give evidence against
the known channel's zero expected contrast and the string-conditional additive model's equality across strata. The diagnostic does not identify the size of a partner-independent
component.

\begin{table}[t]
  \centering
  \caption{The nine primary rows of the archived judges. Top: calibration and the three contrasts with $95\%$
  prompt-bootstrap intervals; a row is \emph{ordered} when the intervals of $T_{\mathrm{ss}}$ and of
  $T_{\mathrm{ss}}-T_{\mathrm{sd}}$ or $T_{\mathrm{ss}}-T_{\mathrm{dd}}$ lie above zero. Bottom: the two paired
  differences with their intervals, the contrasts divided by $\hat\Delta^2$, and the plug-in bound $B_{\max}$ of
  \cref{app:judges}. The calibration uses pairs of distinct strings. The DeBERTa-v3-large model is the one
  fine-tuned on five inference corpora; on TriviaQA, DeBERTa-large-MNLI is used with bidirectional entailment and
  Llama-3.1-8B-Instruct is also the generator of the answers.}
  \label{tab:judges-primary}
  \footnotesize\setlength{\tabcolsep}{5pt}
  \begin{tabular}{lrrrrrl}
\toprule
judge & $\hat q$ & $\hat\Delta$ & $10^3T_{\mathrm{ss}}$ & $10^3T_{\mathrm{sd}}$ & $10^3T_{\mathrm{dd}}$ & reading\\
\midrule
\multicolumn{7}{l}{\emph{SciQ, strict rule (80 prompts)}}\\
DeBERTa-large-MNLI & 0.0025 & 0.7659 & +29.19 & +0.44 & +0.51 & ordered\\
 &  &  & [+27.47, +30.87] & [+0.14, +0.81] & [+0.16, +0.93] & \\
DeBERTa-v2-xlarge-MNLI & 0.0034 & 0.8208 & +14.41 & +0.17 & +0.35 & ordered\\
 &  &  & [+13.69, +15.28] & [+0.03, +0.35] & [+0.08, +0.69] & \\
DeBERTa-v3-large NLI & 0.0061 & 0.6484 & +21.52 & +0.02 & +0.06 & ordered\\
 &  &  & [+20.58, +22.42] & [$-$0.14, +0.19] & [+0.00, +0.18] & \\
RoBERTa-large-MNLI & 0.0026 & 0.9463 & +5.30 & +0.18 & +1.00 & ordered\\
 &  &  & [+4.24, +6.56] & [+0.05, +0.32] & [+0.46, +1.63] & \\
Qwen2.5-14B-Instruct & 0.0000 & 0.3455 & +4.53 & +0.00 & +0.00 & ordered\\
 &  &  & [+2.66, +6.40] & [+0.00, +0.00] & [+0.00, +0.00] & \\
\addlinespace
\multicolumn{7}{l}{\emph{TriviaQA, Qwen3.8-27B reference, literal strings (55 prompts)}}\\
Qwen2.5-0.5B-Instruct & 0.1427 & 0.4715 & +25.98 & +10.98 & +10.92 & ordered\\
 &  &  & [+10.18, +47.08] & [+3.70, +21.16] & [+5.04, +17.96] & \\
Qwen2.5-3B-Instruct & 0.0626 & 0.6972 & +15.65 & +2.17 & +3.13 & ordered\\
 &  &  & [+6.62, +26.21] & [+0.42, +4.98] & [+0.24, +7.70] & \\
Llama-3.1-8B-Instruct & 0.2099 & 0.7451 & +17.45 & +2.24 & +5.53 & ordered\\
 &  &  & [+8.39, +28.27] & [$-$1.79, +7.50] & [+1.56, +10.38] & \\
DeBERTa-large-MNLI & 0.0346 & 0.7269 & +32.13 & +0.45 & +0.27 & ordered\\
 &  &  & [+7.09, +58.77] & [+0.00, +1.27] & [+0.00, +0.79] & \\
\bottomrule
\end{tabular}

  \medskip
  \begin{tabular}{lrrrrrr}
\toprule
judge & $10^3(T_{\mathrm{ss}}-T_{\mathrm{sd}})$ & $10^3(T_{\mathrm{ss}}-T_{\mathrm{dd}})$ & $T_{\mathrm{ss}}/\hat\Delta^2$ & $T_{\mathrm{sd}}/\hat\Delta^2$ & $T_{\mathrm{dd}}/\hat\Delta^2$ & $B_{\max}$\\
\midrule
\multicolumn{7}{l}{\emph{SciQ, strict rule (80 prompts)}}\\
DeBERTa-large-MNLI & +28.75 & +28.68 & 0.0498 & 0.0007 & 0.0009 & 0.0017\\
 & [+26.95, +30.49] & [+26.76, +30.46] &  &  &  & \\
DeBERTa-v2-xlarge-MNLI & +14.24 & +14.06 & 0.0214 & 0.0003 & 0.0005 & 0.0020\\
 & [+13.48, +15.13] & [+13.22, +15.00] &  &  &  & \\
DeBERTa-v3-large NLI & +21.50 & +21.45 & 0.0512 & 0.0000 & 0.0001 & 0.0047\\
 & [+20.58, +22.37] & [+20.53, +22.35] &  &  &  & \\
RoBERTa-large-MNLI & +5.12 & +4.31 & 0.0059 & 0.0002 & 0.0011 & 0.0014\\
 & [+4.05, +6.39] & [+2.99, +5.77] &  &  &  & \\
Qwen2.5-14B-Instruct & +4.53 & +4.53 & 0.0379 & 0.0000 & 0.0000 & 0.0000\\
 & [+2.66, +6.40] & [+2.66, +6.40] &  &  &  & \\
\addlinespace
\multicolumn{7}{l}{\emph{TriviaQA, Qwen3.8-27B reference, literal strings (55 prompts)}}\\
Qwen2.5-0.5B-Instruct & +15.00 & +15.06 & 0.1168 & 0.0494 & 0.0491 & 0.1513\\
 & [+3.24, +28.65] & [+1.30, +32.48] &  &  &  & \\
Qwen2.5-3B-Instruct & +13.48 & +12.52 & 0.0322 & 0.0045 & 0.0064 & 0.0449\\
 & [+4.45, +24.67] & [+2.85, +24.30] &  &  &  & \\
Llama-3.1-8B-Instruct & +15.21 & +11.92 & 0.0314 & 0.0040 & 0.0100 & 0.0302\\
 & [+6.62, +25.66] & [+3.24, +22.40] &  &  &  & \\
DeBERTa-large-MNLI & +31.67 & +31.86 & 0.0608 & 0.0009 & 0.0005 & 0.0238\\
 & [+6.56, +58.37] & [+6.78, +58.51] &  &  &  & \\
\bottomrule
\end{tabular}

\end{table}

\paragraph{The role of additivity.}
For four fixed answers, equal contrasts are a consequence of additivity, not a characterization, and effects of
pairs of answers that are not sums of two answer-level terms can remove identification.

\begin{proposition}[Calibrated pairwise effects outside the model]
\label{prop:wording}
Let $\theta,\vartheta\in\Simplex$ with $P_2(\theta)=P_2(\vartheta)=:p$ and $v:=P_3(\vartheta)-p^2$. Let the pairs
$(Z_i,W_i)$ be i.i.d., with the meaning $Z_i\sim\theta$ independent of the wording $W_i\sim\vartheta$, and write
$x_{ij}:=\ind\{Z_i=Z_j\}$ and $y_{ij}:=\ind\{W_i=W_j\}$. Let the verdicts be independent given all pairs with
$A_{ij}\sim\Bern(q+\Delta\,k(x_{ij},y_{ij}))$, where $k$ is $k_\times(x,y):=xy/p$ or $k_+(x,y):=x+y-p$ and
$(q,\Delta)$ is such that these are probabilities.
\begin{enumerate}[label=(\roman*),leftmargin=*,nosep]
  \item Almost surely $\E[A_{ij}\mid Z_i,Z_j]=q+\Delta\,x_{ij}$, as under the homogeneous judge.
  \item For four distinct answers with $Z_i=Z_{i'}=c$, the conditional mean of $\tfrac12D_jD_k$ given the
        meanings is, under $k_\times$, $(\Delta/p)^2v$ if $Z_j=Z_k=c$ and $0$ otherwise, and under $k_+$,
        $\Delta^2v$ whatever the meanings of $j$ and $k$.
  \item The law of the verdict graph does not change when $\theta$ and $\vartheta$ are exchanged. Hence, for
        every $n$ and every estimator $\hH$ of the entropy of the meanings, the larger of the two risks is at
        least $\tfrac14\big(H(\theta)-H(\vartheta)\big)^2$.
\end{enumerate}
\end{proposition}

The proof is in \cref{app:judges}. When $\vartheta$ is not uniform on its support, $k_\times$ can produce the
pattern $T_{\mathrm{ss}}>0=T_{\mathrm{sd}}=T_{\mathrm{dd}}$ that the row of Qwen2.5-14B-Instruct on SciQ shows at
the reported precision. The kernel $k_+$ is the additive model with $b_i=\vartheta_{W_i}-p$ plus a pairwise
interaction of mean zero given either answer; its contrasts in (ii) are equal, so the diagnostic cannot detect it
when strings are distinct by design. For the two endpoints of the vertex family at a fixed $s$, where $p=1-2s$
and the entropies are at least $s/12$ apart, the wording term of $k_+$ has root mean square
$\Delta\sqrt{2s(1-2s)}$ and the larger of the two squared risks of every estimator is at least $s^2/576$ for
every feasible $n$, in particular for all large $n$ at $q=\tfrac12$, $\Delta=n^{-3/5}$, where $N_5\to\infty$. Hence the additive class cannot be enlarged to pairwise effects of the same order.

On the TriviaQA archive the judges operate far outside the weak-signal window: under the all-pair calibration,
$30\hat\Delta^2$ is between $14.5$ and $24.8$. In this regime a separate comparison with reference entropies on
$138$ held-out TriviaQA prompts (\cref{app:judges}) has deduplicated clustering and a fitted constant ahead of
switching for the two Qwen2.5 judges, with paired intervals below zero, and intervals that include zero for the
other two judges. With $120$ independent calibration prompts on the same answers (\cref{tab:entropy-window}), three
configurations have pooled calibration point estimates in $0.10\le30\hat\Delta^2\le0.50$: Llama-3.2-1B-Instruct \citep{grattafiori2024llama3}
sampled at temperature $1$ ($0.432$, where only the calibration point estimate is in the registered window) and
controlled readouts of the Yes/No log-odds at temperature $4$ for Qwen2.5-0.5B-Instruct ($0.352$; \citealp{yang2024qwen25}) and
OLMo-2-0425-1B-Instruct ($0.237$; \citealp{olmo2024olmo2}). The readout and the calibration set change, and some configurations also change
the weights. On the $138$ prompts, in each configuration the paired intervals for wedge and four-answer inversion
against switching contain zero, while both baselines have smaller mean squared errors with intervals below zero
($0.218$ nat for the constant against $0.390$ to $0.533$ nat in root mean squared error).

\section{Related work}
\label{sec:related}
\label{app:related}

\paragraph{Minimax rates for semantic entropy.}
Semantic entropy was introduced by \citet{kuhn2023semantic} and developed by \citet{farquhar2024detecting}, and
\citet{liu2026statistically} studies a random graph model of pairwise verdicts without answer-level effects.
Minimax rates for the same target are known in three settings of a known channel, all with verdicts that are
independent given the meanings: the homogeneous judge \citep{yu2026rarity}, a sensitivity that depends on the
meaning \citep{yu2026meaning}, and general pairwise channels \citep{liu2026pairdependent}, the closest setting.
Our nuisance is an unknown law, the ambiguity it creates is a continuum, and the five-answer term is
polynomial with a change of regime at $\beta=\tfrac35$. The information inequality we use comes from that paper,
which extends the inequality for diagonal channels of \citet{yu2026meaning}.

\paragraph{Moments and cumulants of subgraphs.}
The generating-function identity $1/L=1/g-\mu_2t^2$ for the path moments is an instance of the
additivity of Boolean cumulants \citep{speicher1997boolean}, and the rooted-graph identity of
\citet{arizmendi2023cyclic} is the closest algebraic statement. The exceptional curve that
results for three meanings is specific to our setting. Moments and cumulants of chain motifs and of general
subgraphs appear in \citet{hu2018feedback} and \citet{bravohermsdorff2023quantifying}.

\paragraph{Risk near nonidentification.}
\citet{yang2026exact} derive the exact asymptotic minimax risk of an edge contrast near a point of
nonidentification from independent copies of a network of fixed size. \citet{dharmawan2026bounded} characterize,
within a family of latent structure block models, the configurations that agree on all motifs below a given
order, and evaluate estimates of a minority community weight on graphs of increasing size. Our results are
minimax rates for the Shannon entropy of the class proportions from one growing verdict graph, with lower bounds
that hold for all estimators although the triangle moment differs along the hard family.

\paragraph{Node heterogeneity.}
Statistics that cancel node heterogeneity are used for network testing \citep{jin2021optimal}, for fitting
networks \citep{jin2025fitting}, for node parameters and reciprocal effects
\citep{feng2026subgraph,feng2026optimal} and for covariate coefficients
\citep{graham2017econometric,chen2026moment}. None of these targets a functional of the proportions of latent
classes.

\paragraph{Weak-signal latent variable models.}
The effective sample sizes $N_v=n^v\Delta^{2(v-1)}$ reflect a pattern known from latent variable models at low
signal-to-noise ratio, where the sample complexity is governed by the lowest moment that separates two parameters
\citep{bandeira2019optimal,balanov2026sample}, and from moment-based estimation of mixtures
\citep{wu2020optimal}. In our model the order of the decisive moment is raised from three to four and five answers
by a nuisance law, and the moments are subgraph statistics of one dependent verdict graph and not averages of
independent samples.

\paragraph{Lower bounds in block models.}
\citet{castillo2022uniform} show that connection parameters of a stochastic block model cannot be estimated at a
fast rate uniformly when the proportions are known, and \citet{rush2026easier} give low-degree computational
lower bounds for testing between block models with matched low-order statistics. Our lower bounds are statistical,
hold for all estimators, and concern a functional of the proportions in a model whose block structure, with $12$
or $9$ types, arises from merging the meaning and the propensity atom of an answer.

\paragraph{Entropy estimation.}
With observed meanings the problem is entropy estimation on a small alphabet, where the plug-in estimator attains
the parametric rate; the minimax theory of entropy estimation concerns large alphabets
\citep{jiao2015minimax,wu2016minimax}. Here the alphabet has three symbols and the difficulty lies in
the observation channel.

\paragraph{Tools.}
The lower bounds use the two-point method \citep{tsybakov2009introduction} with a bound on the Fisher information
of the verdict graph along a path of laws, and the upper bound uses variance bounds for U-statistics of tree
subgraphs.

\section{Conclusion}
\label{sec:conclusion}

For estimation from the verdict matrix alone, an additive answer-level propensity moves the consistency
threshold for semantic entropy from $\beta<\tfrac34$ to $\beta<\tfrac58$ and changes the minimax rate. The threshold
is set on the curve $P_2=\tfrac23$, where the four-answer path invariant loses its slope in $e_3$ and the five-answer
invariant keeps it. The switching estimator built from the two attains the rate without using $B$ or estimating
the propensity law. Two families of laws with matched tree moments give the matching lower bound on polynomial
windows, and the two subclasses locate the five-answer term near the curve and, for an independent propensity, in an
unknown third moment. We show that additivity cannot be relaxed to calibrated pairwise effects
of the same order.

\paragraph{Limitations.}
The results are for at most three meanings, a bound that the estimator knows; the exceptional curve and the
inversions are specific to three. The calibration $(q,\Delta)$ is known, the pairs of meaning and propensity are
i.i.d., the propensity is additive and bounded with conditional mean zero, the verdicts are independent given all pairs,
and only the verdict matrix is observed. The lower bound matches only on fixed polynomial windows, and its constants
are not explicit; outside these windows \cref{thm:upper} still bounds the risk, and consistency is characterized
without a window. The constant $K_B$ in the bound on the squared error in $(e_2,e_3)$ is explicit, with
$K_B\approx4.10\times10^9$ at $B=0$, and the sharp dependence of the lower bound on $B$, which enters through the caps $a^6$ and $b_0^2/16$, is open. The pointwise bounds
have no matching lower bounds, and in the independent class the four-answer rate is matched only
for a known third moment equal to zero.

In finite samples the correction is a tradeoff: at $n=6400$ wedge
inversion has the smaller estimated error at the three planned distributions under both laws with propensity,
where its bias is smaller than the finite-sample error of the correction. At the low-entropy point, by contrast, switching
has the smaller error from $n=800$ on under the first law and from $n=1600$ on under the doubled law. Since the
risk of switching tends to zero (\cref{thm:upper}) while wedge inversion keeps its limiting bias, switching
eventually has the smaller expected mean squared error at the three planned distributions too, at a sample size
that is unknown. Without propensity, wedge inversion is consistent, and at $n=6400$ the errors of wedge inversion
and switching on the curve are $0.59$ against $1.90$, in units of $10^{-3}\,\mathrm{nat}^2$: the price of a
guarantee that holds whatever the propensity law.

The archive intervals treat prompts as independent draws. The nine primary rows give evidence against the
zero-contrast prediction of the independent meaning-only channel and the equal-strata prediction of the
string-conditional additive model. The TriviaQA reading uses literal strings and meanings from a joint reference
partition. With normalized strings and the same reference, $28$ prompts remain, two of the four rows keep an
interval of $T_{\mathrm{ss}}$ above zero, and none is ordered (\cref{tab:judges-sensitivity}). By the all-pair calibration the four TriviaQA judges are far outside the weak-signal window ($30\hat\Delta^2$ from
$14.5$ to $24.8$). With $120$ independent calibration prompts, Llama-3.2-1B-Instruct sampled at temperature $1$ has
only its pooled calibration point estimate in the registered window, while controlled readouts of the Yes/No
log-odds at temperature $4$ for Qwen2.5-0.5B-Instruct and OLMo-2-0425-1B-Instruct have intervals inside it. At
$n=30$ none of the three separates the moment estimators, both baselines (deduplicated clustering and a fitted constant) have smaller errors, and these conditional
comparisons test neither the additive model nor the minimax rate.

\paragraph{Outlook.}
Open directions are more than three meanings, pairwise effects that still permit estimation, and estimators that also
read the answers.

\section*{Acknowledgment}
This work was supported by the Young Doctoral Talent Incubation Program of the Second Affiliated Hospital, Army Medical
University, under Grant 2025YQB034.

\section*{AI Use Statement}
During the preparation of this work, the authors used a large language model in order to improve the language and
readability of the manuscript. After using this tool, the authors reviewed and edited the content as needed and take
full responsibility for the content of the published article.

\bibliographystyle{plainnat}
\bibliography{references}

\clearpage
\appendix
\counterwithin{theorem}{section}
\phantomsection\addcontentsline{toc}{section}{Appendix}%
\noindent{\Large\bfseries Appendix}\par
\section{Notation and preliminaries}
\label{app:notation}

Logarithms are natural and entropies are in nats. We write $[k]:=\{1,\dots,k\}$, and $\Simplex$ for the set of
probability vectors $\theta=(\theta_1,\theta_2,\theta_3)$, so that distributions on fewer than three meanings are
included. A constant is \emph{absolute} if it is a fixed number, and otherwise its arguments are listed.
\Cref{tab:notation} collects the notation of the main text.

\begin{table}[h]
  \centering
  \caption{Notation.}
  \label{tab:notation}
  \small
  \begin{tabular}{@{}ll@{}}
    \toprule
    Symbol & Meaning\\
    \midrule
    $n$; $q$, $\Delta$ & number of answers; known baseline and signal strength of the judge\\
    $Z_i$, $b_i$; $B$ & meaning and propensity of answer $i$; bound on $|b_i|$\\
    $Q$; $\cPB$ & law of $(Z_1,b_1)$; laws on $[3]\times[-B,B]$ with $\E[b_1\mid Z_1]=0$\\
    $\theta$; $H(\theta)$ & distribution of $Z_1$; its Shannon entropy\\
    $g_{ij}$; $A_{ij}$; $X_{ij}$ & $\ind\{Z_i=Z_j\}+b_i+b_j$; verdict, $\Bern(q+\Delta g_{ij})$ given all pairs;
      $(A_{ij}-q)/\Delta$\\
    $\bg$ & $1+2B$, a bound on $|g_{ij}|$\\
    $\delta$; $N_v$; $m_v$ & $n\Delta^2$; $n^v\Delta^{2(v-1)}=n\delta^{v-1}$; $\min\{n,N_v\}$\\
    $\psi(x)$ & $\min\{1,x^{-1}\log^2(e+x)\}$\\
    $P_k$; $e_2$, $e_3$ & $\sum_c\theta_c^k$; elementary symmetric polynomials of $\theta$\\
    $\mu_k$ & $\E b_1^k$\\
    $\ell_k$, $\hell_k$ & moment of the path with $k$ edges and its U-statistic\\
    $F_T$, $\hF_T$ & moment of a tree or graph $T$ and its U-statistic\\
    $I_3$, $I_4$; $J$, $c_0$ & four-answer and five-answer invariants; the polynomials in \cref{prop:paths}\\
    $\hp$, $\he_2$, $\he_3$, $\htheta$, $\hH$ & quantities of \cref{alg:estimator}\\
    $\rho_0^*$ & $\min\{\tfrac1{30},\sqrt{\delta}\}$, the switching threshold\\
    $d$; $m_\theta$ & $|P_2(\theta)-\tfrac23|$; $\max\{m_5,d^2m_4\}$\\
    $a$; $b_0$ & $\min\{1,\tfrac{5B}3\}$; $\min\{B,\tfrac12\}$\\
    $\Rstar(\cC)$ & minimax squared risk over the feasible laws of a class $\cC$\\
    $\cI(u)$ & Fisher information of the verdict graph along a path of laws\\
    \RR & $q\ge2B\Delta$ and $q+(1+2B)\Delta\le1$\\
    \bottomrule
  \end{tabular}
\end{table}

\paragraph{Feasibility under \RR.}
For every law in $\cPB$, $g_{12}\in[-2B,1+2B]$ almost surely, hence
$q+\Delta g_{12}\in[q-2B\Delta,\,q+(1+2B)\Delta]\subseteq[0,1]$ under \RR. Every law in $\cPB$ is therefore
feasible.

\paragraph{The entropy as a function of $(e_2,e_3)$.}
For $\theta\in\Simplex$, $\prod_c(x-\theta_c)=x^3-x^2+e_2x-e_3$, so $(e_2,e_3)$ determines the masses up to order
and hence $H(\theta)$.

\paragraph{Proof of \cref{prop:paths}.}
The four path moments are given by \cref{lem:path}, which holds for any finite number of meanings. Substituting
them,
\[
  I_3=-P_4-2P_2\mu_2+2P_2(P_3+\mu_2)-P_2^3=-P_4+2P_2P_3-P_2^3,
\]
which does not involve the propensity law, and \cref{lem:inv5} shows the same for $I_4$. For three meanings the
expression of $I_3$ is \cref{lem:inv4} and that of $I_4$ is \cref{lem:inv5}. Finally
$\partial_{e_3}J(e_2,e_3)=7e_2-36e_2^2+18e_3\ge\tfrac{11}{150}$ for $e_2\in[\tfrac3{20},\tfrac{11}{60}]$ and
$e_3\ge0$, by parts (1) and (2) of \cref{lem:inv5}. \qed

\section{Proof of the upper bound}
\label{app:upper}

Throughout this appendix condition \RR{} holds and the law of $(Z_1,b_1)$ belongs to $\cPB$.

\paragraph{Notation.}
Write $(n)_v:=n!/(n-v)!$. For a tree $T$ on $v$ vertices let
\[
  \hF_T:=\frac1{(n)_v}\sum_{\phi}Y_\phi,\qquad Y_\phi:=\prod_{xy\in E(T)}X_{\phi(x)\phi(y)},
\]
where $\phi$ ranges over the injections $V(T)\to[n]$, and let $F_T:=\E\prod_{xy\in E(T)}g_{\phi(x)\phi(y)}$, which
does not depend on $\phi$ by exchangeability. The path with $k$ edges gives $\hell_k$ and $\ell_k:=F_T$.
The estimation errors are
\[
  \epsilon_k:=|\hell_k-\ell_k|\ (k=1,\dots,4),\qquad \epsilon_p:=|\hp-p|,\qquad \hat d:=|\hp-\tfrac23| ,
\]
where $p:=P_2(\theta)=\ell_1$.
The two invariants are $I_3:=-\ell_3+2\ell_1\ell_2-\ell_1^3$ and
$I_4:=-\ell_4+2\ell_1\ell_3+\ell_2^2-3\ell_1^2\ell_2+\ell_1^4$. Their estimates $\hI_3$ and $\hI_4$ are defined by
the formulas of \cref{alg:estimator} for every observation, not only on their own branch, and
$\epsilon_I:=|\hI_3-I_3|$, $\epsilon_J:=|\hI_4-I_4|$. Further,
\[
  f(x):=7x-36x^2,\qquad J(x,\zeta):=16x^4-4x^3+f(x)\zeta+9\zeta^2,\qquad f_0:=\tfrac{11}{150}.
\]
For $\theta,\theta'\in\Simplex$,
\[
  D(\theta,\theta'):=|e_2(\theta)-e_2(\theta')|+|e_3(\theta)-e_3(\theta')|,\qquad
  \bar p_\theta(t):=\prod_c(t+\theta_c)=t^3+t^2+e_2(\theta)t+e_3(\theta).
\]
Finally $\phi_1(x):=x\log(e/x)$ for $0<x\le1$ and $\phi_1(0):=0$.

\subsection{Path moments}

\begin{lemma}[Path moments]
\label{lem:path}
For $k\ge1$ the moment $\ell_k=\E\prod_{a=1}^kg_{a-1,a}$ of the path on the vertices $0,\dots,k$ satisfies
\[
  \ell_k=\sum_{h\ge0}\mu_2^{\,h}\sum_{\substack{r_0,\dots,r_h\ge0\\ r_0+\dots+r_h=k-2h}}\ \prod_{i=0}^{h}P_{r_i+1},
  \qquad P_1=1 .
\]
In particular $\ell_1=P_2$, $\ell_2=P_3+\mu_2$, $\ell_3=P_4+2P_2\mu_2$ and
$\ell_4=P_5+\mu_2(2P_3+P_2^2)+\mu_2^2$, and
\[
  -\ell_3+2\ell_1\ell_2-\ell_1^3=-P_4+2P_2P_3-P_2^3 .
\]
The lemma holds for any finite number of meanings.
\end{lemma}

\begin{proof}
Expand $\prod_{a=1}^k\big(\ind\{Z_{a-1}=Z_a\}+b_{a-1}+b_a\big)$ into $3^k$ terms; each term selects, for every edge,
the indicator, the propensity of the left endpoint or the propensity of the right endpoint. For a given selection
let $k_v$ be the number of edges that select $b_v$. The term equals
$\prod_{a\text{ selecting the indicator}}\ind\{Z_{a-1}=Z_a\}\cdot\prod_vb_v^{k_v}$, and $k_v\le2$ because every vertex
lies on at most two edges.

(a) If $k_v=1$ for some $v$, the term is $b_v\Psi$ with $\Psi$ a bounded function of $Z_v$ and
$(Z_u,b_u)_{u\ne v}$. The pairs $(Z_u,b_u)$ are independent across answers, so
$\E[b_v\mid Z_v,(Z_u,b_u)_{u\ne v}]=\E[b_v\mid Z_v]=0$ and the term has expectation zero.

(b) Otherwise every $k_v\in\{0,2\}$. Let $\mathsf D:=\{v:k_v=2\}$. If $v\in\mathsf D$, both edges at $v$ select $b_v$,
so $v$ is an interior vertex and $\mathsf D$ contains no two adjacent vertices, since the edge between them cannot
select both endpoints. Every edge not incident to $\mathsf D$ selects the indicator: an edge that selects a propensity
$b_u$ makes $k_u\ge1$, hence $u\in\mathsf D$. Conversely, every subset $\mathsf D$ of $\{1,\dots,k-1\}$ without
adjacent elements gives exactly one such selection. Let $|\mathsf D|=h$. Removing the vertices of $\mathsf D$ splits
$\{0,\dots,k\}$ into $h+1$ nonempty integer intervals containing $r_0,\dots,r_h\ge0$ edges, with
$r_0+\dots+r_h=k-2h$. The term equals
$\prod_{v\in\mathsf D}b_v^2\cdot\prod_{i=0}^h\ind\{Z\text{ is constant on the $i$th interval}\}$, a product of functions
of disjoint groups of vertices. By independence its expectation is $\mu_2^h\prod_iP_{r_i+1}$, because $r+1$ answers
share a meaning with probability $P_{r+1}$. The sets $\mathsf D$ without adjacent elements correspond bijectively
to the tuples $(r_0,\dots,r_h)$ of nonnegative integers with $r_0+\dots+r_h=k-2h$, and summing gives the formula.

For $k=1$ only $h=0$ occurs, giving $P_2$. For $k=2$, $h=0$ gives $P_3$ and $h=1$ with $r_0=r_1=0$ gives $\mu_2$.
For $k=3$, $h=0$ gives $P_4$ and $h=1$ with $(r_0,r_1)\in\{(1,0),(0,1)\}$ gives $2P_2\mu_2$. For $k=4$, $h=0$ gives
$P_5$, $h=1$ with $(r_0,r_1)\in\{(2,0),(1,1),(0,2)\}$ gives $\mu_2(2P_3+P_2^2)$, and $h=2$ gives $\mu_2^2$. Finally
$-\ell_3+2\ell_1\ell_2-\ell_1^3=-P_4-2P_2\mu_2+2P_2(P_3+\mu_2)-P_2^3$, in which $\mu_2$ cancels.
\end{proof}

\subsection{Variance of tree statistics}

\begin{lemma}[Variance of tree statistics]
\label{lem:var}
Let $T$ be a tree on $v\ge2$ vertices and $n\ge2v$. Then $\E\hF_T=F_T$, $|F_T|\le\bg^{v-1}$ and
\[
  \Var(\hF_T)\le2^{v+1}\big(\tfrac54\big)^{v-1}\bg^{2(v-1)}\sum_{j=1}^v\binom vj\frac{v!}{(v-j)!}\,
  \frac1{n^j\Delta^{2(j-1)}}\ \le\ \frac{C_v\,\bg^{2(v-1)}}{\min\{n,N_v\}},
\]
where $C_v:=2^{v+1}(\tfrac54)^{v-1}\sum_{j=1}^v\binom vj\tfrac{v!}{(v-j)!}$, so that $C_2=60$, $C_3=825$,
$C_4=13000$ and $C_5=\tfrac{965625}4$.
\end{lemma}

\begin{proof}
Write $r_e:=q+\Delta g_e\in[0,1]$. Given $(Z,b)$ the variables $X_e$ on distinct pairs are independent,
$\E[X_e\mid Z,b]=g_e$ and
\[
  \E[X_e^2\mid Z,b]=\frac{r_e(1-r_e)}{\Delta^2}+g_e^2\le\frac1{4\Delta^2}+\bg^2\le\frac5{4\Delta^2},
\]
where $|g_e|\le\bg$, and $\Delta\bg\le1$ follows from $q+(1+2B)\Delta\le1$ in \RR{} and $q\ge0$.

\emph{Unbiasedness.} An injection $\phi$ sends the $v-1$ edges of $T$ to $v-1$ distinct pairs, so
$\E[Y_\phi\mid Z,b]=\prod_{xy\in E(T)}g_{\phi(x)\phi(y)}$, $\E Y_\phi=F_T$ and $|F_T|\le\bg^{v-1}$.

\emph{Covariances.} $\Var(\hF_T)=(n)_v^{-2}\sum_{\phi,\phi'}\Cov(Y_\phi,Y_{\phi'})$. Suppose the two images share
exactly $j$ vertices. If $j=0$, $Y_\phi$ is a function of the latent variables on the image $V_\phi$ and of the
verdicts on pairs inside $V_\phi$, and likewise $Y_{\phi'}$ for $V_{\phi'}$. The latent variables are independent
across answers, and given all of them the verdicts are independent and each depends only on the latent variables
of its two endpoints; hence the two groups of variables are independent and the covariance is zero. If $j\ge1$, let
$E_\phi$ be the set of pairs used by $\phi$ and $f:=|E_\phi\cap E_{\phi'}|$. The common pairs are edges of the tree
$\phi(T)$ with both endpoints among the $j$ common vertices, so they form a forest on these $j$ vertices and
$f\le j-1$. By conditional independence,
\[
  \E[Y_\phi Y_{\phi'}\mid Z,b]=\prod_{e\in E_\phi\triangle E_{\phi'}}g_e\prod_{e\in E_\phi\cap E_{\phi'}}\E[X_e^2\mid Z,b],
\]
whose absolute value is at most
$\bg^{2(v-1)-2f}\big(\tfrac5{4\Delta^2}\big)^f\le\big(\tfrac54\big)^{v-1}\bg^{2(v-1)}\Delta^{-2(j-1)}$, using $\bg\ge1$,
$f\le j-1\le v-1$ and $\Delta\le1$. Also $F_T^2\le\bg^{2(v-1)}\le\bg^{2(v-1)}\Delta^{-2(j-1)}$. Therefore
\[
  |\Cov(Y_\phi,Y_{\phi'})|\le2\big(\tfrac54\big)^{v-1}\bg^{2(v-1)}\Delta^{-2(j-1)} .
\]

\emph{Counting.} There are at most $(n)_v\binom vj\frac{v!}{(v-j)!}n^{v-j}$ ordered pairs $(\phi,\phi')$ with exactly
$j$ common vertices: choose $\phi$; choose a $j$-subset of $V(T)$ that $\phi'$ maps into the image of $\phi$, in
$\binom vj$ ways, and an injection of it into that image, in $\frac{v!}{(v-j)!}$ ways; the remaining $v-j$ vertices
have at most $n^{v-j}$ images. For $n\ge2v$, $(n)_v\ge(n-v+1)^v\ge(n/2)^v$, so these pairs carry weight at most
$\binom vj\frac{v!}{(v-j)!}2^vn^{-j}$ in $(n)_v^{-2}\sum$. Summing over $j=1,\dots,v$ gives the first inequality.

\emph{Simplification.} $\frac1{n^j\Delta^{2(j-1)}}=\frac1{n\delta^{j-1}}$. For $\delta\le1$ this is at most
$\frac1{n\delta^{v-1}}=\frac1{N_v}$ and for $\delta\ge1$ it is at most $\frac1n$; in both cases it is at most
$1/\min\{n,N_v\}$.
\end{proof}

\subsection{The two invariants for three meanings}

\begin{lemma}[Four-answer invariant]
\label{lem:inv4}
For $\theta\in\Simplex$: $P_2=1-2e_2\in[\tfrac13,1]$, $e_2\in[0,\tfrac13]$, $e_3\in[0,\tfrac1{27}]$ and
\[
  -P_4+2P_2P_3-P_2^3=c_0(P_2)+(6P_2-4)\,e_3,\qquad c_0(p)=\tfrac12(5p^2-4p+1)-p^3 .
\]
On $[\tfrac13,1]$, $|c_0'|\le\tfrac23$.
\end{lemma}

\begin{proof}
Since $e_1=1$, $P_2=e_1^2-2e_2=1-2e_2$. By the Cauchy--Schwarz inequality $P_2\ge\tfrac13$, and $P_2\le1$, so
$e_2\in[0,\tfrac13]$; by the inequality of arithmetic and geometric means $e_3\le\tfrac1{27}$. Newton's identities
in three variables give $P_3=e_1P_2-e_2P_1+3e_3$ and $P_4=e_1P_3-e_2P_2+e_3P_1$. Substituting
$e_2=\tfrac12(1-P_2)$,
\[
  P_3=\tfrac12(3P_2-1)+3e_3,\qquad P_4=P_3-\tfrac12(1-P_2)P_2+e_3 .
\]
Hence
\begin{align*}
  -P_4+2P_2P_3-P_2^3&=(2P_2-1)P_3+\tfrac12(P_2-P_2^2)-e_3-P_2^3\\
  &=\tfrac12(2P_2-1)(3P_2-1)+\tfrac12(P_2-P_2^2)-P_2^3+\big(3(2P_2-1)-1\big)e_3,
\end{align*}
and $\tfrac12(2P_2-1)(3P_2-1)+\tfrac12(P_2-P_2^2)=\tfrac12(5P_2^2-4P_2+1)$. Finally $c_0'(p)=5p-2-3p^2$ and
$c_0''(p)=5-6p$, so $c_0'$ increases on $[\tfrac13,\tfrac56]$ and decreases on $[\tfrac56,1]$, with
$c_0'(\tfrac13)=-\tfrac23$, $c_0'(\tfrac56)=\tfrac1{12}$ and $c_0'(1)=0$; thus $-\tfrac23\le c_0'\le\tfrac1{12}$.
\end{proof}

\begin{lemma}[Five-answer invariant]
\label{lem:inv5}
For any finite number of meanings,
\[
  I_4=-P_5+2P_2P_4+P_3^2-3P_2^2P_3+P_2^4 .
\]
For $\theta\in\Simplex$, $I_4=J(e_2,e_3)$. Moreover:
\begin{enumerate}
  \item[(1)] $f(x)\ge f_0=\tfrac{11}{150}$ for $x\in[\tfrac3{20},\tfrac{11}{60}]$;
  \item[(2)] $\partial_\zeta J(x,\zeta)=f(x)+18\zeta$;
  \item[(3)] $|\partial_xJ(x,\zeta)|\le\tfrac53$ on $[0,\tfrac13]\times[0,\tfrac1{27}]$.
\end{enumerate}
\end{lemma}

\begin{proof}
\emph{Cancellation of $\mu_2$.} By \cref{lem:path},
\begin{gather*}
  -\ell_4=-P_5-(2P_3+P_2^2)\mu_2-\mu_2^2,\qquad 2\ell_1\ell_3=2P_2P_4+4P_2^2\mu_2,\\
  \ell_2^2=P_3^2+2P_3\mu_2+\mu_2^2,\qquad -3\ell_1^2\ell_2=-3P_2^2P_3-3P_2^2\mu_2,\qquad \ell_1^4=P_2^4 .
\end{gather*}
The coefficient of $\mu_2$ is $-2P_3-P_2^2+4P_2^2+2P_3-3P_2^2=0$ and the coefficient of $\mu_2^2$ is $-1+1=0$.

\emph{Three meanings.} In this step write $x:=e_2$ and $z:=e_3$. Newton's identities in three variables with
$e_1=1$ give $P_2=1-2x$, $P_3=P_2-e_2+3z$, $P_4=P_3-e_2P_2+z$ and $P_5=P_4-e_2P_3+zP_2$, that is,
\[
  P_3=1-3x+3z,\qquad P_4=1-4x+2x^2+4z,\qquad P_5=1-5x+5x^2+5z-5xz .
\]
With $2P_2P_4=2(1-2x)(1-4x+2x^2+4z)$, $P_3^2=(1-3x+3z)^2$, $3P_2^2P_3=3(1-4x+4x^2)(1-3x+3z)$ and
$P_2^4=(1-4x+4x^2)^2$, the coefficients of the monomials are as follows.
\begin{center}
\begin{tabular}{lrrrrrrrrr}
\toprule
term & $1$ & $x$ & $x^2$ & $x^3$ & $x^4$ & $z$ & $xz$ & $x^2z$ & $z^2$\\
\midrule
$-P_5$ & $-1$ & $5$ & $-5$ & $0$ & $0$ & $-5$ & $5$ & $0$ & $0$\\
$2P_2P_4$ & $2$ & $-12$ & $20$ & $-8$ & $0$ & $8$ & $-16$ & $0$ & $0$\\
$P_3^2$ & $1$ & $-6$ & $9$ & $0$ & $0$ & $6$ & $-18$ & $0$ & $9$\\
$-3P_2^2P_3$ & $-3$ & $21$ & $-48$ & $36$ & $0$ & $-9$ & $36$ & $-36$ & $0$\\
$P_2^4$ & $1$ & $-8$ & $24$ & $-32$ & $16$ & $0$ & $0$ & $0$ & $0$\\
\midrule
sum & $0$ & $0$ & $0$ & $-4$ & $16$ & $0$ & $7$ & $-36$ & $9$\\
\bottomrule
\end{tabular}
\end{center}
Hence $I_4=16x^4-4x^3+(7x-36x^2)z+9z^2=J(e_2,e_3)$.

\emph{The three properties.} (1) $f$ is a concave quadratic, so its minimum over the interval is attained at an
endpoint; $f(\tfrac3{20})=\tfrac{21}{20}-\tfrac{81}{100}=\tfrac6{25}$ and
$f(\tfrac{11}{60})=\tfrac{77}{60}-\tfrac{121}{100}=\tfrac{11}{150}$. (2) Differentiate. (3)
$\partial_xJ=64x^3-12x^2+(7-72x)\zeta$. Here $|64x^3-12x^2|=4x^2|16x-3|$: on $[0,\tfrac3{16}]$ the function
$4x^2(3-16x)$ has derivative $24x(1-8x)$ and maximum $\tfrac1{16}$ at $x=\tfrac18$; on $[\tfrac3{16},\tfrac13]$ the
function $4x^2(16x-3)$ is increasing and at most $\tfrac49\cdot\tfrac73=\tfrac{28}{27}$. For $x\in[0,\tfrac13]$,
$7-72x\in[-17,7]$ and $\zeta\le\tfrac1{27}$, so $|(7-72x)\zeta|\le\tfrac{17}{27}$. The total is at most
$\tfrac{45}{27}=\tfrac53$.
\end{proof}

\begin{lemma}[Two masses are bounded below near the curve]
\label{lem:twomass}
If $\theta\in\Simplex$ satisfies $P_2(\theta)\le\tfrac{11}{15}$, then at least two components of $\theta$ are at
least $\tfrac3{40}$.
\end{lemma}

\begin{proof}
Order the components as $x\ge y\ge w$, so $x\ge\tfrac13$. By the Cauchy--Schwarz inequality
$y^2+w^2\ge\tfrac12(y+w)^2=\tfrac12(1-x)^2$, hence $P_2\ge h(x):=x^2+\tfrac12(1-x)^2$. Since $h'(x)=3x-1\ge0$ with
equality only at $x=\tfrac13$, $h$ is strictly increasing on $[\tfrac13,1]$. Now
$h(\tfrac{17}{20})=\tfrac{289}{400}+\tfrac9{800}=\tfrac{587}{800}>\tfrac{11}{15}$, because
$587\cdot15=8805>8800=11\cdot800$. If $x>\tfrac{17}{20}$, then $P_2\ge h(x)>\tfrac{11}{15}$, a contradiction. So
$x\le\tfrac{17}{20}$ and $y\ge\tfrac12(y+w)=\tfrac12(1-x)\ge\tfrac3{40}$, while $x\ge\tfrac13>\tfrac3{40}$.
\end{proof}

\subsection{Entropy moduli}

The integral representation of the next lemma is due to \citet{jozsa2015symmetric}; \citet{yu2026rarity} derive
entropy bounds from it in the same coordinates.

\begin{lemma}[Entropy modulus and integral representation]
\label{lem:modulus}
For $\theta,\theta'\in\Simplex$, with zero components allowed, let $D:=D(\theta,\theta')$. Then $D\le\tfrac{10}{27}$,
\[
  H(\theta)-H(\theta')=\int_0^\infty\log\frac{\bar p_\theta(t)}{\bar p_{\theta'}(t)}\,\dd t,
\]
the integrand is absolutely integrable on $(0,\infty)$, and
\[
  |H(\theta)-H(\theta')|\le D\log2+\pi\sqrt{3D}\le C_E\sqrt D,\qquad C_E=\log2+\pi\sqrt3 .
\]
\end{lemma}

\begin{proof}
\emph{Integral representation.} For $x\in[0,1]$ and $\bar t>0$,
$\int_0^{\bar t}\log(t+x)\,\dd t=(\bar t+x)\log(\bar t+x)-\bar t-x\log x$. Summing over the three components and
subtracting the same identity for $\theta'$,
\[
  \int_0^{\bar t}\log\frac{\bar p_\theta(t)}{\bar p_{\theta'}(t)}\,\dd t
  =H(\theta)-H(\theta')+\sum_c\big[\varphi_{\bar t}(\theta_c)-\varphi_{\bar t}(\theta'_c)\big],
  \qquad\varphi_{\bar t}(x):=(\bar t+x)\log(\bar t+x).
\]
For $x\in[0,1]$ and $\bar t\ge2$,
$\varphi_{\bar t}(x)=\bar t\log\bar t+x\log\bar t+(\bar t+x)\log(1+x/\bar t)$, and
$(\bar t+x)\log(1+x/\bar t)=x+O(1/\bar t)$ uniformly in $x$, so
$\varphi_{\bar t}(x)=\bar t\log\bar t+x(\log\bar t+1)+O(1/\bar t)$. The components of each point sum to $1$, so the
sum of the brackets is $O(1/\bar t)$. The two estimates below show that the integrand is absolutely integrable on
$(0,\infty)$, and letting $\bar t\to\infty$ gives the representation.

\emph{Estimates.} If $D=0$, then $\bar p_\theta=\bar p_{\theta'}$, the integrand vanishes and all claims hold;
assume $D>0$. For $x,y>0$, $|\log(x/y)|\le\log\big(1+|x-y|/\min\{x,y\}\big)$. Both points have $e_0=e_1=1$, so
$\bar p_\theta(t)-\bar p_{\theta'}(t)=(e_2-e_2')t+(e_3-e_3')$.

On $t\ge1$ the difference is at most $Dt$ in absolute value and $\bar p\ge t^3+t^2$, so the integrand is at most
$\log\big(1+\tfrac D{t(t+1)}\big)\le\tfrac D{t(t+1)}$ in absolute value and its integral is at most
$D\int_1^\infty\frac{\dd t}{t(t+1)}=D\log2$.

On $0<t\le1$ the difference is at most $D$ in absolute value. The largest component of each point is at least
$\tfrac13$; bounding its factor $t+\theta_c$ below by $\tfrac13$ and the two other factors by $t$ gives
$\bar p(t)\ge\tfrac13t^2$. The integrand is at most $\log(1+3Dt^{-2})$ in absolute value. With $c:=3D$ and the
substitution $t=\sqrt c\,x$,
\[
  \int_0^1\log(1+ct^{-2})\,\dd t\le\sqrt c\int_0^\infty\log(1+x^{-2})\,\dd x=\pi\sqrt c,
\]
where integration by parts gives
$\int_0^\infty\log(1+x^{-2})\,\dd x=\big[x\log(1+x^{-2})\big]_0^\infty+\int_0^\infty\frac{2\,\dd x}{1+x^2}=\pi$.

Together these give the first inequality. By \cref{lem:inv4}, $e_2,e_2'\in[0,\tfrac13]$ and
$e_3,e_3'\in[0,\tfrac1{27}]$, so $D\le\tfrac13+\tfrac1{27}=\tfrac{10}{27}<1$ and $D\le\sqrt D$, which gives the second
inequality.
\end{proof}

\begin{lemma}[One-sided entropy moduli]
\label{lem:onesided}
Let $\theta,\theta'\in\Simplex$ and $D:=D(\theta,\theta')$. No assumption is made on $\theta'$.
\begin{enumerate}
  \item[(1)] If at least two components of $\theta$ are at least $\tau$, where $0<\tau\le\tfrac12$, then
        $|H(\theta)-H(\theta')|\le\dfrac{11}{\tau^2}\,\phi_1(D)$.
  \item[(2)] If all three components of $\theta$ are at least $\tau$, where $0<\tau\le\tfrac13$, then
        $|H(\theta)-H(\theta')|\le\dfrac5{\tau^3}\,D$.
\end{enumerate}
\end{lemma}

\begin{proof}
Write $\mathsf p:=\bar p_\theta$, $\mathsf p':=\bar p_{\theta'}$, $\alpha:=|e_2(\theta)-e_2(\theta')|$ and
$\varpi:=|e_3(\theta)-e_3(\theta')|$, so $D=\alpha+\varpi\le\tfrac{10}{27}$. By \cref{lem:modulus},
$H(\theta)-H(\theta')=\int_0^\infty\log(\mathsf p/\mathsf p')\,\dd t$ and
$|\mathsf p(t)-\mathsf p'(t)|\le\alpha t+\varpi$ for $t\ge0$. Three facts are used for $t>0$:
$\mathsf p(t),\mathsf p'(t)\ge t^3+t^2$; for $0<t\le1$, by \cref{lem:inv4},
$\mathsf p(t),\mathsf p'(t)\le1+1+\tfrac13+\tfrac1{27}<3$; and $|\log(x/y)|\le|x-y|/\min\{x,y\}$ for $x,y>0$. The
entropy lies in $[0,\log3]$, so always $|H(\theta)-H(\theta')|\le\log3$. The function $\phi_1$ is nondecreasing on
$(0,1]$, its derivative being $\log(1/x)\ge0$, and $\phi_1(x)\ge x$, $\phi_1(x)\ge x\log(1/x)$.

(1) The two components that are at least $\tau$ give $\mathsf p(t)\ge t(t+\tau)^2$, in particular
$\mathsf p(t)\ge\tau^2t$.

\emph{Case 1: $\alpha\le\tau^2/4$ and $\varpi\le\tau^2/4$.} Let $t_0:=4\varpi/\tau^2\in[0,1]$. For $t\ge t_0$,
$t>0$: $\alpha t\le\tau^2t/4\le\mathsf p(t)/4$ and $\varpi=\tau^2t_0/4\le\tau^2t/4\le\mathsf p(t)/4$, so
$|\mathsf p-\mathsf p'|\le\mathsf p/2$, $\min\{\mathsf p,\mathsf p'\}\ge\mathsf p/2$ and
\[
  \Big|\log\frac{\mathsf p(t)}{\mathsf p'(t)}\Big|\le\frac{2(\alpha t+\varpi)}{\mathsf p(t)}
  \le\frac{2\alpha}{(t+\tau)^2}+\frac{2\varpi}{t(t+\tau)^2}.
\]
The integral of the first term over $(0,\infty)$ is at most $2\alpha/\tau$. If $\varpi=0$, then $t_0=0$, the second
term vanishes and $|H(\theta)-H(\theta')|\le2\alpha/\tau\le\tau^{-2}D\le\tau^{-2}\phi_1(D)$, using
$2/\tau\le1/\tau^2$. If $\varpi>0$: on $[t_0,1]$ the second term is at most $2\varpi/(\tau^2t)$, with integral at
most $(2\varpi/\tau^2)\log(1/t_0)$; on $[1,\infty)$ it is at most $2\varpi/t^3$, with integral at most $\varpi$. On
$(0,t_0)$, $t^2\le\mathsf p,\mathsf p'<3$ gives $|\log(\mathsf p/\mathsf p')|\le\log3+2\log(1/t)$, with integral
$t_0(2+\log3)+2t_0\log(1/t_0)$. Altogether
\[
  |H(\theta)-H(\theta')|\le\frac{2\alpha}\tau+\varpi+\frac{4\varpi}{\tau^2}(2+\log3)
  +\frac{10\varpi}{\tau^2}\log\frac{\tau^2}{4\varpi}.
\]
For $\tau\le\tfrac12$, $\tau^2/4\le\tfrac1{16}$ and $\log\frac{\tau^2}{4\varpi}\le\log\frac1\varpi-\log16$. The terms
linear in $\varpi$ sum to
$\frac\varpi{\tau^2}\big[\tau^2+4(2+\log3)-10\log16\big]\le\frac\varpi{\tau^2}[0.25+12.4-27.7]<0$. Therefore
\[
  |H(\theta)-H(\theta')|\le\frac{2\alpha}\tau+\frac{10}{\tau^2}\,\varpi\log\frac1\varpi
  \le\Big(\frac2\tau+\frac{10}{\tau^2}\Big)\phi_1(D)\le\frac{11}{\tau^2}\phi_1(D),
\]
where $\alpha\le D\le\phi_1(D)$ and $\varpi\log(1/\varpi)\le\phi_1(\varpi)\le\phi_1(D)$.

\emph{Case 2: $\alpha>\tau^2/4$ or $\varpi>\tau^2/4$.} Then $D>\tau^2/4$ and
$|H(\theta)-H(\theta')|\le\log3<\frac{4\log3}{\tau^2}D\le\frac{11}{\tau^2}\phi_1(D)$.

(2) Three components at least $\tau$ give $\mathsf p(t)\ge(t+\tau)^3\ge3\tau^2t+\tau^3$.

\emph{Case 1: $\alpha\le\tau^2/2$ and $\varpi\le\tau^3/4$.} For $t>0$,
$\alpha t+\varpi\le\tfrac12\tau^2t+\tfrac14\tau^3\le\mathsf p(t)/2$, so
$|\log(\mathsf p/\mathsf p')|\le2(\alpha t+\varpi)/(t+\tau)^3$. Since
$\int_0^\infty\frac{t\,\dd t}{(t+\tau)^3}=\frac1{2\tau}$ and $\int_0^\infty\frac{\dd t}{(t+\tau)^3}=\frac1{2\tau^2}$,
$|H(\theta)-H(\theta')|\le\alpha/\tau+\varpi/\tau^2\le D/\tau^2\le5D/\tau^3$.

\emph{Case 2: otherwise.} Then $D>\tau^3/4$, because $\tau^2/2\ge\tau^3/4$, and
$|H(\theta)-H(\theta')|\le\log3<\frac{4\log3}{\tau^3}D\le\frac5{\tau^3}D$.
\end{proof}

\begin{lemma}[Jensen step]
\label{lem:jensen}
Let the random variable $D$ take values in $[0,1]$ with $\E D^2\le c'/y$, where $c'\ge1$ and $y>0$, and let
$A_0>0$ and $A_1>0$. Then
\[
  \E\min\{A_0^2,A_1^2\phi_1(D)^2\}\le\max\Big\{\frac{A_0^2}{\psi(c')},\ \tfrac94A_1^2c'\Big\}\,\psi(y).
\]
\end{lemma}

\begin{proof}
Let $g(t):=t\big(1+\tfrac12\log(1/t)\big)^2$ for $0<t\le1$ and $g(0):=0$, so that $\phi_1(D)^2=g(D^2)$. With
$\lambda:=\log(1/t)\ge0$, $g'(t)=(1+\lambda/2)\lambda/2\ge0$ and $g''(t)=-(1+\lambda)/(2t)<0$; thus $g$ is
continuous, nondecreasing and concave on $[0,1]$. By Jensen's inequality
$\E g(D^2)\le g(\E D^2)\le g(\min\{1,c'/y\})$. The function $x\mapsto x^{-1}\log^2(e+x)$ is nonincreasing on
$(0,\infty)$: its derivative is $x^{-2}\log(e+x)\big[\tfrac{2x}{e+x}-\log(e+x)\big]$, and
$\log(e+x)-\tfrac{2x}{e+x}$ has derivative $\tfrac{x-e}{(e+x)^2}$ and minimum $\log2>0$ at $x=e$. So $\psi$ is
nonincreasing.

If $y>c'$: $c'\ge1$ gives $0<\log(y/c')\le\log(e+y)$, and $\log(e+y)\ge1$, so
$g(c'/y)=\frac{c'}y\big(1+\tfrac12\log\frac y{c'}\big)^2\le\tfrac94c'y^{-1}\log^2(e+y)$ and the left side is at most
$\min\{A_0^2,\tfrac94A_1^2c'y^{-1}\log^2(e+y)\}\le\max\{A_0^2,\tfrac94A_1^2c'\}\psi(y)$. If $y\le c'$:
$\psi(y)\ge\psi(c')>0$ and the left side is at most $A_0^2\le A_0^2\psi(y)/\psi(c')$. Since $\psi(c')\le1$, the
stated constant covers both cases.
\end{proof}

\subsection{The estimator with a general threshold}

For $\rho_0\in(0,\tfrac1{30}]$ let $\hH_{\rho_0}$ be the estimator of \cref{alg:estimator} with the threshold
$\rho_0^*$ replaced by $\rho_0$; thus $\hH=\hH_{\rho_0^*}$ with $\rho_0^*=\min\{\tfrac1{30},\sqrt\delta\}$. Write
$\cE:=\{(e_2(\vartheta),e_3(\vartheta)):\vartheta\in\Simplex\}$, $\hat e:=(\he_2,\he_3)$, $\tilde e$ for the point of
$\cE$ closest to $\hat e$ in $\ell_1$ distance that the algorithm selects, and
$\hD:=|e_2(\htheta)-e_2(\theta)|+|e_3(\htheta)-e_3(\theta)|$. Define
\begin{gather*}
  C_B:=\tfrac13\big[4C_4\bg^6+16C_3\bg^4+(13+4B^2)^2C_2\bg^2\big],\qquad
  K_1:=\tfrac13\big[C_4\bg^6+4C_3\bg^4+(7+2B^2)^2C_2\bg^2\big],\\
  K_2:=4\big[784\,C_5\bg^8+3136\,C_4\bg^6+(142+56B^2)^2C_3\bg^4+(365+280B^2)^2C_2\bg^2\big],
\end{gather*}
with $C_v$ from \cref{lem:var}.

\begin{proposition}[Threshold $\rho_0$]
\label{prop:threshold}
Let $B\ge0$, $\rho_0\in(0,\tfrac1{30}]$ and $n\ge10$. For every $\theta\in\Simplex$, every law in $\cPB$ with meaning
distribution $\theta$ and every $(q,\Delta)$ satisfying \RR{}, the estimator $\hH_{\rho_0}$ satisfies:
\begin{enumerate}
  \item[(a)] if $d\ge2\rho_0$, then $\E\hD^2\le\dfrac{C_B}{d^2m_4}$;
  \item[(b)] if $d<2\rho_0$, then $\E\hD^2\le\dfrac{K_1}{\rho_0^2m_4}+\dfrac{K_2}{m_5}$.
\end{enumerate}
\end{proposition}

\begin{proof}
Fix $\theta$, the law, $(q,\Delta)$ and $\rho_0\in(0,\tfrac1{30}]$ as in the statement.

\emph{Well-definedness.} On the four-answer branch $|6\hp-4|=6\hat d\ge6\rho_0>0$. On the five-answer branch
$|\he_2-\tfrac16|=\tfrac12|\hp-\tfrac23|<\tfrac1{60}$, so $\he_2\in(\tfrac3{20},\tfrac{11}{60})$ and
$\hat f=f(\he_2)\ge f_0>0$ by \cref{lem:inv5}(1). Further $\hp\in[\tfrac13,1]$, $\he_2\in[0,\tfrac13]$ and
$\he_3\in[0,\tfrac1{27}]$; the observation $A$ takes finitely many values; $\cE$ is compact, so a closest point
exists; and two points with the same $(e_2,e_3)$ have the same multiset of components, so $\hH_{\rho_0}$ does not
depend on the choice of $\htheta$.

\emph{Characterization of $\he_3$ on the five-answer branch.} On this branch
$\zeta\mapsto J(\he_2,\zeta)=\hat c+\hat f\zeta+9\zeta^2$ is continuous and strictly increasing on $[0,\infty)$. Let
$\hat r:=\tfrac1{18}\big(\sqrt{\hat f^2+36\max\{0,\hI_4-\hat c\}}-\hat f\big)\ge0$, the unique nonnegative solution
of $9\hat r^2+\hat f\hat r=\max\{0,\hI_4-\hat c\}$; that is, $J(\he_2,\hat r)=\max\{J(\he_2,0),\hI_4\}$. Since
$\he_3=\min\{\tfrac1{27},\hat r\}$, monotonicity gives
\[
  J(\he_2,\he_3)=\min\big\{J(\he_2,\tfrac1{27}),\ \max\{J(\he_2,0),\hI_4\}\big\},
\]
so $J(\he_2,\he_3)$ is $\hI_4$ clipped to the interval $[J(\he_2,0),J(\he_2,\tfrac1{27})]$.

\emph{Step 1 (the four path statistics).} For $k=1,\dots,4$, $\hell_k$ is the U-statistic of a path on
$k+1\le5$ vertices and $n\ge10$, so \cref{lem:var} gives $\E\epsilon_k^2\le C_{k+1}\bg^{2k}/m_{k+1}$. The sequence
$m_v$ is nonincreasing in $v$: for $\delta\le1$, $N_v=n\delta^{v-1}\le n$ is nonincreasing in $v$; for $\delta\ge1$,
$N_v\ge n$ and $m_v=n$. Hence $\E\epsilon_k^2\le C_{k+1}\bg^{2k}/m_4$ for $k\le3$ and
$\E\epsilon_k^2\le C_{k+1}\bg^{2k}/m_5$ for $k\le4$.

\emph{Step 2 ($\epsilon_p$, $\epsilon_I$, $\epsilon_J$).} Since $\ell_1=p\in[\tfrac13,1]$ and clipping does not
increase the distance to $p$, $\epsilon_p\le\epsilon_1$. Also $0\le\ell_2=P_3+\mu_2\le1+B^2$,
$0\le\ell_3=P_4+2P_2\mu_2\le1+2B^2$ and $p,\hp\in[\tfrac13,1]$, so $|\hp^{\,2}-p^2|\le2\epsilon_p$,
$|\hp^{\,3}-p^3|\le3\epsilon_p$ and $|\hp^{\,4}-p^4|\le4\epsilon_p$. From
\[
  \hI_3-I_3=-(\hell_3-\ell_3)+2\hp(\hell_2-\ell_2)+2(\hp-p)\ell_2-(\hp^{\,3}-p^3)
\]
we get $\epsilon_I\le\epsilon_3+2\epsilon_2+(5+2B^2)\epsilon_1$. From
\begin{align*}
  \hI_4-I_4={}&-(\hell_4-\ell_4)+2\hp(\hell_3-\ell_3)+2(\hp-p)\ell_3+(\hell_2-\ell_2)^2+2\ell_2(\hell_2-\ell_2)\\
  &-3\hp^{\,2}(\hell_2-\ell_2)-3(\hp^{\,2}-p^2)\ell_2+(\hp^{\,4}-p^4)
\end{align*}
we get
\[
  \epsilon_J\le\epsilon_4+2\epsilon_3+(5+2B^2)\epsilon_2+\epsilon_2^2+(12+10B^2)\epsilon_p,
\]
where the coefficient of $\epsilon_2$ is $2(1+B^2)+3$ and that of $\epsilon_p$ is $2(1+2B^2)+6(1+B^2)+4$.

\emph{Step 3 (error bounds on the two branches, valid for every $\theta$).}

(3a) On the event $\{\hat d\ge\rho_0\}$ the four-answer branch is used. By \cref{lem:path,lem:inv4},
$I_3=c_0(p)+(6p-4)e_3$ and
\[
  \frac{\hI_3-c_0(\hp)}{6\hp-4}-e_3=\frac{(\hI_3-I_3)+(c_0(p)-c_0(\hp))+6(p-\hp)e_3}{6\hp-4},
\]
whose numerator is at most $\epsilon_I+\tfrac23\epsilon_p+\tfrac29\epsilon_p\le\epsilon_I+\epsilon_p$ in absolute
value. Clipping to the interval $[0,\tfrac1{27}]$, which contains $e_3$, does not increase the distance to $e_3$, so
\[
  |\he_3-e_3|\le\frac{\epsilon_I+\epsilon_p}{6\hat d}\qquad\text{on }\{\hat d\ge\rho_0\}.
\]

(3b) On the event $\{\hat d<\rho_0\}$ the five-answer branch is used. By \cref{lem:inv5}, $I_4=J(e_2,e_3)$ with
$e_2=\tfrac12(1-p)$. Since $e_3\in[0,\tfrac1{27}]$, monotonicity gives
$J(\he_2,e_3)\in[J(\he_2,0),J(\he_2,\tfrac1{27})]$, and $J(\he_2,\he_3)$ is $\hI_4$ clipped to this interval; hence
\[
  |J(\he_2,\he_3)-J(\he_2,e_3)|\le|\hI_4-J(\he_2,e_3)|\le\epsilon_J+|J(e_2,e_3)-J(\he_2,e_3)|
  \le\epsilon_J+\tfrac53|e_2-\he_2|=\epsilon_J+\tfrac56\epsilon_p,
\]
by the mean value theorem and \cref{lem:inv5}(3), with $e_2,\he_2\in[0,\tfrac13]$, $e_3\in[0,\tfrac1{27}]$ and
$|e_2-\he_2|=\epsilon_p/2$. On the other hand
$J(\he_2,\he_3)-J(\he_2,e_3)=(\he_3-e_3)\big(\hat f+9(\he_3+e_3)\big)$ with $\hat f+9(\he_3+e_3)\ge f_0$, and
$\he_3,e_3\in[0,\tfrac1{27}]$. Therefore
\[
  |\he_3-e_3|\le\min\Big\{\frac1{27},\ \frac{\epsilon_J+\tfrac56\epsilon_p}{f_0}\Big\}\qquad\text{on }\{\hat d<\rho_0\}.
\]

\emph{Projection.} Write $e(\theta):=(e_2,e_3)\in\cE$. Since $\tilde e$ is a point of $\cE$ closest to $\hat e$,
$\|\tilde e-\hat e\|_1\le\|e(\theta)-\hat e\|_1$ and
\[
  \hD=\|\tilde e-e(\theta)\|_1\le2\|\hat e-e(\theta)\|_1=\epsilon_p+2|\he_3-e_3| .
\]

\emph{Step 4 (case (a): $d\ge2\rho_0$).} If $\epsilon_p\le d/2$, then $\hat d\ge d-\epsilon_p\ge d/2\ge\rho_0$, the
four-answer branch is used and (3a) gives $|\he_3-e_3|\le(\epsilon_I+\epsilon_p)/(3d)$. If $\epsilon_p>d/2$, then
on either branch $|\he_3-e_3|\le\tfrac1{27}<\tfrac{2\epsilon_p}{27d}\le\tfrac{\epsilon_p}{3d}$. In both cases
$|\he_3-e_3|\le(\epsilon_I+\epsilon_p)/(3d)$. Since $d\le\tfrac13$,
\[
  \hD\le\epsilon_p+\frac{2\epsilon_I+2\epsilon_p}{3d}\le\frac{2\epsilon_I+3\epsilon_p}{3d}
  \le\frac{2\epsilon_3+4\epsilon_2+(13+4B^2)\epsilon_1}{3d}.
\]
By $(x+y+w)^2\le3(x^2+y^2+w^2)$ and Step 1,
\[
  \E\hD^2\le\frac{4\,\E\epsilon_3^2+16\,\E\epsilon_2^2+(13+4B^2)^2\,\E\epsilon_1^2}{3d^2}\le\frac{C_B}{d^2m_4}.
\]

\emph{Step 5 (case (b): $d<2\rho_0$).} On $\{\hat d\ge\rho_0\}$, (3a) and Step 2 give
$|\he_3-e_3|\le(\epsilon_I+\epsilon_p)/(6\rho_0)\le\big(\epsilon_3+2\epsilon_2+(6+2B^2)\epsilon_1\big)/(6\rho_0)$,
and with $3\rho_0\le1$,
\[
  \hD\le\epsilon_1+\frac{\epsilon_3+2\epsilon_2+(6+2B^2)\epsilon_1}{3\rho_0}
  \le Y_4:=\frac{\epsilon_3+2\epsilon_2+(7+2B^2)\epsilon_1}{3\rho_0}.
\]
On $\{\hat d<\rho_0\}$ let $U:=\epsilon_4+2\epsilon_3+(5+2B^2)\epsilon_2+(13+10B^2)\epsilon_1$. Step 2 gives
$\epsilon_J+\tfrac56\epsilon_p\le U+\epsilon_2^2$, using $12+\tfrac56\le13$. For $x,y\ge0$,
$\min\{\tfrac1{27},x+y\}\le x+\min\{\tfrac1{27},y\}$, and $\min\{u,v\}\le\sqrt{uv}$; so by (3b)
\[
  |\he_3-e_3|\le\frac{U}{f_0}+\min\Big\{\frac1{27},\frac{\epsilon_2^2}{f_0}\Big\}
  \le\frac{U}{f_0}+\frac{\epsilon_2}{\sqrt{27f_0}}\le14\,U+\tfrac34\epsilon_2,
\]
because $1/f_0=\tfrac{150}{11}\le14$ and $1/\sqrt{27f_0}=\sqrt{50/99}\le\tfrac34$. Hence
\[
  \hD\le\epsilon_1+28\,U+\tfrac32\epsilon_2
  \le Y_5:=28\epsilon_4+56\epsilon_3+(142+56B^2)\epsilon_2+(365+280B^2)\epsilon_1 .
\]
The two events are complementary, so $\hD^2\le Y_4^2+Y_5^2$ everywhere. By $(x+y+w)^2\le3(x^2+y^2+w^2)$,
$(x+y+w+u)^2\le4(x^2+y^2+w^2+u^2)$ and Step 1,
\begin{align*}
  \E Y_4^2&\le\frac{\E\epsilon_3^2+4\,\E\epsilon_2^2+(7+2B^2)^2\,\E\epsilon_1^2}{3\rho_0^2}\le\frac{K_1}{\rho_0^2m_4},\\
  \E Y_5^2&\le4\big[784\,\E\epsilon_4^2+3136\,\E\epsilon_3^2+(142+56B^2)^2\,\E\epsilon_2^2
  +(365+280B^2)^2\,\E\epsilon_1^2\big]\le\frac{K_2}{m_5}.
\end{align*}
So $\E\hD^2\le K_1/(\rho_0^2m_4)+K_2/m_5$. All constants depend only on $B$.
\end{proof}

\subsection{Proof of \texorpdfstring{\cref{thm:upper}}{Theorem 3}}

Let $K_B:=\max\{225\,C_B,\ 4(900K_1+K_2)\}$ and, for $0<\tau\le\tfrac12$,
\[
  C_W(B,\tau):=\max\Big\{\frac{(\log3)^2}{\psi(K_B)},\ \tfrac94\Big(\frac{11}{\tau^2}\Big)^2K_B\Big\},\qquad
  \Ccur:=C_W(B,\tfrac3{40}),\qquad \Cvert:=\max\{(\log3)^2,15\,C_E^2\sqrt{K_B}\}.
\]
At $B=0$, where $\bg=1$, the values of $C_v$ in \cref{lem:var} give $K_B=4(900K_1+K_2)\approx4.10\times10^9$.

\begin{theorem}[Full statement of \cref{thm:upper}]
\label{thm:upper-full}
Let $B\ge0$, $n\ge10$ and $\hH=\hH_{\rho_0^*}$. For every $\theta\in\Simplex$, every law in $\cPB$ with meaning
distribution $\theta$ and every $(q,\Delta)$ satisfying \RR{}:
\begin{enumerate}
  \item[(i)] $\E\hD^2\le\dfrac{K_B}{m_\theta}$.
  \item[(ii)] $\E\big(\hH-H(\theta)\big)^2\le\min\Big\{(\log3)^2,\ C_E^2\sqrt{K_B/m_\theta}\Big\}$.
  \item[(iii)] If at least two components of $\theta$ are at least $\tau$, where $0<\tau\le\tfrac12$, then
        $\E(\hH-H(\theta))^2\le C_W(B,\tau)\,\psi(m_\theta)$; this holds with $\tau=\tfrac3{40}$ whenever
        $d\le\tfrac1{15}$. If all three components of $\theta$ are at least $\tau$, where $0<\tau\le\tfrac13$, then
        $\E(\hH-H(\theta))^2\le\max\{(\log3)^2,25K_B/\tau^6\}\,\psi_0(m_\theta)$ with $\psi_0(x):=\min\{1,x^{-1}\}$.
  \item[(iv)] Uniformly over the simplex and over all propensity laws,
        $\E\big(\hH-H(\theta)\big)^2\le\Ccur\,\psi(m_5)+\Cvert\min\{1,m_4^{-1/2}\}$. More precisely, the risk is at
        most $\Ccur\psi(m_5)$ when $d\le\tfrac1{15}$ and at most $\Cvert\min\{1,m_4^{-1/2}\}$ when $d>\tfrac1{15}$.
\end{enumerate}
All constants depend only on $B$ and $\tau$.
\end{theorem}

\begin{proof}
(i) Take $\rho_0=\rho_0^*$. Since $p\in[\tfrac13,1]$, $d\le\tfrac13$; Step 1 of the proof of \cref{prop:threshold}
shows $m_5\le m_4$.

\emph{The case $\delta\le\tfrac1{900}$.} Here $\rho_0=\sqrt\delta$, $m_4=N_4$, $m_5=N_5=\delta N_4$ and
$\rho_0^2m_4=m_5$. If $d\ge2\rho_0$, then $d^2m_4\ge4\delta N_4=4m_5$, so $m_\theta=d^2m_4$ and
\cref{prop:threshold}(a) gives $\E\hD^2\le C_B/m_\theta$. If $d<2\rho_0$, then $d^2m_4<4m_5$, so $m_\theta\le4m_5$
and \cref{prop:threshold}(b) gives $\E\hD^2\le(K_1+K_2)/m_5\le4(K_1+K_2)/m_\theta$.

\emph{The case $\delta>\tfrac1{900}$.} Here $\rho_0=\tfrac1{30}$ and $m_4\le900m_5$: for $\delta\ge1$,
$m_4=m_5=n$; for $\tfrac1{900}<\delta<1$, $m_4=N_4=N_5/\delta<900N_5=900m_5$. If $d\ge\tfrac1{15}$,
\cref{prop:threshold}(a) gives $\E\hD^2\le C_B/(d^2m_4)\le225\,C_B/m_4$, and
$m_\theta=\max\{m_5,d^2m_4\}\le m_4$, so $\E\hD^2\le225\,C_B/m_\theta$. If $d<\tfrac1{15}$,
\cref{prop:threshold}(b) gives $\E\hD^2\le900K_1/m_4+K_2/m_5\le(900K_1+K_2)/m_5$, and
$m_\theta\le\max\{m_5,m_4/225\}\le4m_5$, so $\E\hD^2\le4(900K_1+K_2)/m_\theta$.

The constants in the four cases are at most $K_B$.

(ii) Since $\htheta,\theta\in\Simplex$, both entropies lie in $[0,\log3]$ and the squared error is at most
$(\log3)^2$. By \cref{lem:modulus}, $(\hH-H(\theta))^2\le C_E^2\hD$, and by the Cauchy--Schwarz inequality and
(i), $\E\hD\le(\E\hD^2)^{1/2}\le\sqrt{K_B/m_\theta}$.

(iii) By \cref{lem:onesided}(1), $(\hH-H(\theta))^2\le\min\{(\log3)^2,(11/\tau^2)^2\phi_1(\hD)^2\}$. Here
$\hD\le\tfrac{10}{27}<1$ by \cref{lem:modulus}, $\E\hD^2\le K_B/m_\theta$ and $K_B\ge225\,C_B\ge1$. \Cref{lem:jensen}
with $c'=K_B$, $y=m_\theta$, $A_0=\log3$ and $A_1=11/\tau^2$ gives the stated bound. If $d\le\tfrac1{15}$, then
$P_2\le\tfrac23+\tfrac1{15}=\tfrac{11}{15}$ and by \cref{lem:twomass} at least two components of $\theta$ are at
least $\tfrac3{40}$. When all three components are at least $\tau$, \cref{lem:onesided}(2) gives
$(\hH-H(\theta))^2\le25\hD^2/\tau^6$, and the risk is at most
$\min\{(\log3)^2,25K_B/(\tau^6m_\theta)\}\le\max\{(\log3)^2,25K_B/\tau^6\}\psi_0(m_\theta)$.

(iv) If $d\le\tfrac1{15}$, (iii) with $\tau=\tfrac3{40}$ bounds the risk by
$\Ccur\psi(m_\theta)\le\Ccur\psi(m_5)$, because $m_\theta\ge m_5$ and $\psi$ is nonincreasing, as shown in the proof
of \cref{lem:jensen}. If $d>\tfrac1{15}$, then $m_\theta\ge d^2m_4>m_4/225$ and by (ii) the risk is at most
$\min\{(\log3)^2,15\,C_E^2\sqrt{K_B}\,m_4^{-1/2}\}\le\Cvert\min\{1,m_4^{-1/2}\}$. Both bounds are nonnegative, so
their sum bounds the risk for every $\theta$.
\end{proof}

\section{The information inequality for \texorpdfstring{$K$}{K} types and a fixed kernel}
\label{app:info}

This appendix states and proves a general bound for $K$ latent types and a fixed kernel. It is self-contained.
The inequality extends the one of
\citet{liu2026pairdependent}, which treats three meanings, a kernel that may move along the path and an arbitrary tree
order and has the same six terms; here the number of types is $K$ and the kernel is fixed, and the proof follows
theirs step by step.

\paragraph{Notation.}
Let $\Theta_K$ be the set of probability vectors on $[K]$. For a graph $G$, a vector $\pi\in\Theta_K$ and a symmetric
$K\times K$ matrix $M$,
\[
  \homd(G;\pi,M):=\sum_{z\in[K]^{V(G)}}\prod_{x\in V(G)}\pi_{z_x}\prod_{xy\in E(G)}M[z_x,z_y].
\]
The edge variables are $\xi_{ij}:=\Delta(A_{ij}-q)/(q(1-q))$, and $g_{ij}(z):=M[z_i,z_j]$. For a connected graph $G$,
$\mathrm{cr}(G):=e(G)-v(G)+1$ is its cycle rank; trees have $\mathrm{cr}=0$ and unicyclic graphs have
$\mathrm{cr}=1$.

\begin{proposition}[Information inequality]
\label{prop:info}
Let $K\ge2$ and let $M$ be a symmetric real $K\times K$ matrix with $\max|M|\le\Mhi$. Let $t\mapsto\pi_t\in\Theta_K$ be
real analytic on a neighborhood of an interval $[t_-,t_+]$, with $\pi_{t,a}>0$, $\|\dot\pi_t\|_1\le L$ and
$\max_a|\dot\pi_{t,a}|/\pi_{t,a}\le L$, where $L\ge1$. The types $Z_1,\dots,Z_n$ are i.i.d.\ from $\pi_t$, and given
$Z$ the verdicts are independent with $A_{ij}\sim\Bern(q+\Delta M[Z_i,Z_j])$, $\Delta>0$. Let $\Prob_t$ and $\E_t$
denote the joint law of $(Z,A)$ and its expectation, $\PA{t}$ the marginal law of $A$, and $\cI(t)$ the Fisher
information of $\PA{t}$. Let $v_*\ge2$, $r\ge1$ and $D_0\ge r+2$ be integers, $q_0\in(0,\tfrac12]$ and
$0\le\etree\le\euni\le1$, and assume:
\begin{itemize}
  \item for every tree $T$ on at most $v_*-1$ vertices, $\homd(T;\pi_t,M)$ does not depend on $t$;
  \item for every tree $T$ whose number of vertices lies between $v_*$ and $r$,
        $|\partial_t\homd(T;\pi_t,M)|\le L\etree$;
  \item for every connected unicyclic graph $G$ on at most $r$ vertices, $|\partial_t\homd(G;\pi_t,M)|\le L\euni$.
\end{itemize}
Then there are $C_I$, $n_I$ and $\varsigma_0>0$, depending only on $(K,\Mhi,L,q_0,r,D_0)$, such that for
$n\ge n_I$, $q\in[q_0,1-q_0]$, $\delta\le1$, $\sqrt\delta\log n\le\varsigma_0$ and every $t\in[t_-,t_+]$,
\[
  \cI(t)\le C_I\Big[N_{v_*}\etree^2+\delta^3\euni^2+\frac{\delta^5}n+n\delta^r
  +n^{r+3}\delta^{D_0+1}(\log n)^{2(D_0-r)}+n^{4D_0+1}e^{-q_0^2\log^2n/36}\Big].
\]
\end{proposition}

\begin{proof}
Fix $t$ and write $\pi=\pi_t$, $\lambda_a:=\dot\pi_a/\pi_a$ and $\eta:=\|\dot\pi\|_1\le L$. Consider the condition
\begin{equation}
  \label{eq:condA}
  q\in[q_0,1-q_0],\qquad 0<\Delta\le\Delta_0:=\frac{q_0}{8\max\{1,\Mhi\}}.\tag{A}
\end{equation}
For $n\ge\Delta_0^{-2}$ and $\delta\le1$, $\Delta=\sqrt{\delta/n}\le n^{-1/2}\le\Delta_0$, so \eqref{eq:condA} holds.

\medskip\noindent\textbf{Step 1 (edge variables).}
(i) $\Prob_t(A\mid Z)=\prod_{i<j}\Bern(A_{ij};q)\prod_{i<j}(1+g_{ij}(Z)\xi_{ij})$.
(ii) $|\xi_{ij}|\le2\Delta/q_0$ and $|g_{ij}\xi_{ij}|\le\tfrac14$.
(iii) Given $Z$ the $\xi_{ij}$ are independent, $\E[\xi_{ij}\mid Z]=\Delta^2g_{ij}/(q(1-q))$, and for every integer
$k\ge1$, $|\E[\xi_{ij}^k\mid Z]|\le(C_\xi\Delta)^{c(k)}$, where $c(1):=2$, $c(k):=k$ for $k\ge2$,
$C_\xi:=4\max\{1,\Mhi\}/q_0$ and $C_\xi\Delta\le\tfrac12$.

\emph{Proof.} (i) For $x\in\{0,1\}$ and real $g$ with $q+\Delta g\in[0,1]$,
$\Bern(x;q+\Delta g)/\Bern(x;q)=1+\Delta g(x-q)/(q(1-q))$: the ratio is $1+\Delta g/q$ for $x=1$ and
$1-\Delta g/(1-q)$ for $x=0$; by \eqref{eq:condA}, $|\Delta g|\le q_0/8$. (ii) $|A-q|\le1$ and $q(1-q)\ge q_0/2$;
$2\Mhi\Delta/q_0\le\tfrac14$. (iii) $\E[A_{ij}-q\mid Z]=\Delta g_{ij}$, so the first moment is at most
$2\Mhi\Delta^2/q_0\le(C_\xi\Delta)^2$ in absolute value; for $k\ge2$ use (ii).

\medskip\noindent\textbf{Step 2 (Glauber identity and score).}
Let $f_{ia}:=\prod_{j\ne i}(1+M[a,Z_j]\xi_{ij})$, $f_i:=(f_{ia})_{a\in[K]}$,
$\Phi(f):=\sum_a\dot\pi_af_a/\sum_a\pi_af_a$ and $\widetilde S:=\sum_i\Phi(f_i)$.
(i) For $U\subseteq[n]$, the conditional law of $Z_U$ given $(A,Z_{-U})$ is proportional to
$z'_U\mapsto\prod_{k\in U}\pi_{z'_k}\prod_{e\cap U\ne\emptyset}(1+g_e(z)\xi_e)$ with $z=(z'_U,Z_{-U})$; in particular
$\Prob_t(Z_i=a\mid A,Z_{-i})=\pi_af_{ia}/\sum_b\pi_bf_{ib}$.
(ii) $S_{\mathrm{obs}}:=\partial_t\log\PA{t}(A)=\E_t[\widetilde S\mid A]$, $\E_tS_{\mathrm{obs}}=0$ and
$\cI(t)=\E_tS_{\mathrm{obs}}^2$; for $\xi=0$, $f_i=\mathbf 1$ and $\Phi(f_i)=0$; and for every $f$ with positive
components, $|\Phi(f)|\le\max_a|\lambda_a|\le L$.

\emph{Proof.} (i) The joint law is $\prod_i\pi_{z_i}\prod_e\Bern(A_e;q)\prod_e(1+g_e(z)\xi_e)$, and the factors
without $z'_U$ cancel. By Step 1(ii), $f_{ia}\ge(3/4)^{n-1}>0$. (ii)
$\PA{t}(A)=\sum_z\prod_i\pi_{t,z_i}\prod_e\Bern(A_e;q)\prod_e(1+g_e(z)\xi_e)$ is a finite sum and $M$, $q$, $\Delta$ do
not depend on $t$; differentiating term by term gives $S_{\mathrm{obs}}=\E_t[\sum_i\lambda_{Z_i}\mid A]$. By (i) and
the tower property,
$\E_t[\lambda_{Z_i}\mid A]=\E_t\big[\sum_a\lambda_a\pi_af_{ia}/\sum_b\pi_bf_{ib}\mid A\big]=\E_t[\Phi(f_i)\mid A]$,
because $f_i$ is a function of $(A,Z_{-i})$. Further $\E_tS_{\mathrm{obs}}=\sum_A\partial_t\PA{t}(A)=0$, and
$\PA{t}(A)>0$, so $\cI(t)=\E_tS_{\mathrm{obs}}^2$. Also $\Phi(\mathbf 1)=\sum_a\dot\pi_a=0$, and for $f>0$,
$\Phi(f)$ is the average of the $\lambda_a$ with the positive weights $\pi_af_a$.

\medskip\noindent\textbf{Step 3 (sweep).}
For $U\subseteq[n]$ let $\mathcal Q_Uf:=\E_t[f\mid A,Z_{-U}]$, for $S\subseteq[n]$ let
$\mathcal D_S:=\sum_{U\subseteq S}(-1)^{|S|-|U|}\mathcal Q_U$, and let
$\mathrm{Sw}_r:=\sum_{|S|\le r}\mathcal D_S\widetilde S$. Then $\E_t[\mathcal D_Sf\mid A]=0$ for $S\ne\emptyset$;
$\E_t[\mathrm{Sw}_r\mid A]=S_{\mathrm{obs}}$; $\E_tS_{\mathrm{obs}}^2\le\E_t\mathrm{Sw}_r^2$; and
$\sum_{S\subseteq T}\mathcal D_S=\mathcal Q_T$ for every $T$.

\emph{Proof.} Since $\sigma(A)\subseteq\sigma(A,Z_{-U})$, $\E_t[\mathcal Q_Uf\mid A]=\E_t[f\mid A]$, hence
$\E_t[\mathcal D_Sf\mid A]=\E_t[f\mid A]\sum_{U\subseteq S}(-1)^{|S|-|U|}=0$. The operator $\mathcal D_\emptyset$ is the
identity, which gives the second claim; the third is the conditional Jensen inequality; the fourth is Möbius
inversion on the lattice of subsets.

\medskip\noindent\textbf{Subgraph systems.}
Fix $z\in[K]^n$, let $\mathsf w(z;\xi):=\prod_v\pi_{z_v}\prod_{k<l}(1+g_{kl}(z)\xi_{kl})$ and write
$\mathcal Q_Uf(z)=\sum_{z'_U}\mathsf w(z'_U,z_{-U})f(z'_U,z_{-U})/\sum_{z'_U}\mathsf w(z'_U,z_{-U})$; for $\xi=\xi(A)$
this is the conditional expectation of Step 3, by Step 2(i). After canceling the factors that depend only on
$z_{-U}$ the denominator is $\sum_{z'_U}\prod_{k\in U}\pi_{z'_k}\prod_{e\cap U\ne\emptyset}(1+g_e\xi_e)$, which equals
$1$ at $\xi=0$. So $\widetilde S$ and every $\mathcal D_S\widetilde S$ are rational functions of $\xi$, analytic in a
complex neighborhood of $\xi=0$, and $\mathrm{Sw}_r=\mathcal S_r(\xi;z)$. A \emph{subgraph term} $\Gamma$ is a
multiset of pairs with multiplicities $\mathsf m_e$; $\xi^\Gamma:=\prod_e\xi_e^{\mathsf m_e}$,
$|\Gamma|:=\sum_e\mathsf m_e$, $V(\Gamma)$ is the set of vertices it involves, $v(\Gamma):=|V(\Gamma)|$,
$d(\Gamma)$ is the number of distinct pairs and $G_\Gamma$ is the underlying graph. Let
$\mathcal B^{(r)}_\Gamma(z):=[\xi^\Gamma]\mathcal S_r(\cdot;z)$. The system on a vertex set $V$ is the same
construction using only pairs inside $V$; it is marked by the superscript $(V)$.

\medskip\noindent\textbf{Step 4 (locality).}
Let $\Gamma$ be a subgraph term and $V:=V(\Gamma)$.
(i) If $S\not\subseteq V$, then $[\xi^\Gamma]\mathcal D_S\widetilde S=0$.
(ii) If $S\subseteq V$, then $[\xi^\Gamma]\mathcal D_S\widetilde S(z)=[\xi^\Gamma]\mathcal D^{(V)}_S\widetilde S^{(V)}(z_V)$.
(iii) $\mathcal B^{(r)}_\Gamma$ depends only on $z_V$, and
$\mathcal B^{(r)}_\Gamma=[\xi^\Gamma]\sum_{S\subseteq V,\,|S|\le r}\mathcal D^{(V)}_S\widetilde S^{(V)}$.
(iv) If $G_\Gamma$ is disconnected, then $\mathcal B^{(r)}_\Gamma=0$.

\emph{Proof.} The coefficient $[\xi^\Gamma]$ of an analytic function depends only on its restriction to the subspace
$\{\xi_e=0,\ e\notin\Gamma\}$, so we compute there. For a vertex $u\notin V$ all edge variables vanish: its only
factor in $\mathsf w$ is $\pi_{z_u}$, $f_u=\mathbf 1$ and $\Phi(f_u)=0$; for $i\in V$ the factor
$1+M[a,z_u]\xi_{iu}$ of $f_{ia}$ equals $1$, so $f_i$ does not depend on $z_u$. Hence on the subspace
$\widetilde S=\widetilde S^{(V)}(z_V)$ and $\mathsf w(z;\xi)=\prod_{u\notin V}\pi_{z_u}\cdot\mathsf w^{(V)}(z_V;\xi)$;
the conditional law of $z'_U$ is the product of the posterior of $z'_{U\cap V}$ in the system on $V$ and the prior of
$z'_{U\setminus V}$, so $\mathcal Q_Uf=\mathcal Q^{(V)}_{U\cap V}f$ for every $f$ that depends only on $z_V$.
(i) Take $u\in S\setminus V$ and pair $U$ with $U\triangle\{u\}$ in $\mathcal D_S$: the signs are opposite and the
values equal, so the terms cancel. (ii) For $S\subseteq V$ every $U\subseteq S$ has $U\cap V=U$. (iii) By (i) and
(ii). (iv) Split $V$ into nonempty disjoint $V_1$ and $V_2$ with no pair of $\Gamma$ joining them. On the subspace
every pair between $V_1$ and $V_2$ has $\xi_e=0$, whatever the entries of $M$, so for $i\in V_1$, $\Phi(f_i)$ involves
only $z_{V_1}$ and pairs inside $V_1$, and symmetrically for $V_2$; for $U\subseteq V$ the conditional weight of
$z'_U$ is a product of a function of the labels in $V_1$ and a function of the labels in $V_2$. Hence
$\widetilde S^{(V)}=\widetilde S^{(V_1)}+\widetilde S^{(V_2)}$, and $\mathcal Q^{(V)}_Uh=\mathcal Q^{(V_1)}_{U\cap V_1}h$
for every $h$ that depends only on $z_{V_1}$ and pairs inside $V_1$. If $S$ meets $V_2$, take $u\in S\cap V_2$: the
terms for $U$ and $U\triangle\{u\}$ have opposite signs and equal values on $\widetilde S^{(V_1)}$, so
$\mathcal D^{(V)}_S\widetilde S^{(V_1)}=0$. If $S\subseteq V_1$,
$\mathcal D^{(V)}_S\widetilde S^{(V_1)}=\mathcal D^{(V_1)}_S\widetilde S^{(V_1)}$ contains no pair meeting $V_2$, whereas
$\xi^\Gamma$ contains a pair inside $V_2$, because every vertex of $V_2$ lies on a pair of $\Gamma$ and that pair is
inside $V_2$; so the coefficient is zero. The same holds for $V_2$, and (iii) concludes.

\medskip\noindent\textbf{Step 5 (exact identity).}
For every subgraph term $\Gamma$ with $V:=V(\Gamma)$, every $r\ge0$ and every $z$,
\[
  \mathcal B^{(r)}_\Gamma(z)=\partial_tC_\Gamma-\sum_{S\subseteq V,\,|S|>r}[\xi^\Gamma]\big(\mathcal D^{(V)}_S\widetilde S^{(V)}\big)(z),
  \qquad C_\Gamma:=[\xi^\Gamma]\log\E_\pi\prod_{e\subseteq V}\big(1+g_e(Z)\xi_e\big),
\]
where $Z\sim\pi^{\otimes V}$. The quantity $C_\Gamma$ is a polynomial in the numbers $\homd(Q;\pi,M)$, with $Q$
ranging over the connected subgraphs of $G_\Gamma$ and coefficients depending only on $\Gamma$; if $G_\Gamma$ is a
tree, only trees occur, and if $\mathrm{cr}(G_\Gamma)=1$, only trees and unicyclic graphs occur.

\emph{Proof.} On the system on $V$, $\sum_{S\subseteq V}\mathcal D^{(V)}_S=\mathcal Q^{(V)}_V$ by Step 3, and by
Step 4(iii),
$\mathcal B^{(r)}_\Gamma=[\xi^\Gamma]\mathcal Q^{(V)}_V\widetilde S^{(V)}-\sum_{|S|>r}[\xi^\Gamma]\mathcal D^{(V)}_S\widetilde S^{(V)}$.
As a function of $z_i$, $\mathsf w_V(z)$ is $\pi_{z_i}f_{i,z_i}$ times a factor free of $z_i$, and $f_i$ does not
depend on $z_i$, so $\sum_{z_i}\mathsf w_V\lambda_{z_i}=\Phi(f_i)\sum_{z_i}\mathsf w_V$ and therefore
$\sum_z\mathsf w_V\widetilde S^{(V)}=\sum_z\mathsf w_V\sum_{i\in V}\lambda_{z_i}$. The kernel does not depend on $t$, so
$\partial_t\mathsf w_V=\mathsf w_V\sum_{i\in V}\lambda_{z_i}$. Hence
\[
  \mathcal Q^{(V)}_V\widetilde S^{(V)}=\frac{\sum_z\partial_t\mathsf w_V(z)}{\sum_z\mathsf w_V(z)}
  =\partial_t\log\sum_z\mathsf w_V(z)=\partial_t\log\E_\pi\prod_{e\subseteq V}(1+g_e\xi_e).
\]
The function $\log\sum_z\mathsf w_V$ is jointly analytic in $t$, on the neighborhood of the interval, and in $\xi$,
near $0$, because $\pi_t$ is analytic and $\sum_z\mathsf w_V=1$ at $\xi=0$; so $[\xi^\Gamma]$ and $\partial_t$ commute.
For the structure:
$\E\prod_e(1+g_e\xi_e)=\sum_{\mathsf B\subseteq E_V}\xi^{\mathsf B}\,\E\prod_{e\in\mathsf B}g_e(Z)$ and
$\E\prod_{e\in\mathsf B}g_e(Z)=\prod_Q\homd(Q;\pi,M)$, with $Q$ ranging over the connected components of
$(V(\mathsf B),\mathsf B)$, because the labels of different components are independent. Expanding $\log(1+y)$, the
coefficient of $\xi^\Gamma$ involves only sets $\mathsf B\subseteq\operatorname{supp}\Gamma$, whose components are
connected subgraphs of $G_\Gamma$.

\medskip\noindent\textbf{Step 6 (small subgraphs).}
If $v(\Gamma)\le r$, then $\mathcal B^{(r)}_\Gamma=\partial_tC_\Gamma$ does not depend on $z$, and:
$\mathcal B^{(r)}_\Gamma=0$ if $G_\Gamma$ is a tree on at most $v_*-1$ vertices;
$|\mathcal B^{(r)}_\Gamma|\le\chi_\Gamma L\etree$ if $G_\Gamma$ is a tree whose number of vertices lies between $v_*$
and $r$; $|\mathcal B^{(r)}_\Gamma|\le\chi_\Gamma L\euni$ if $\mathrm{cr}(G_\Gamma)=1$; and
$|\mathcal B^{(r)}_\Gamma|\le\chi_\Gamma L$ otherwise. Here $\chi_\Gamma$ depends only on the isomorphism type of
$\Gamma$, on $r$ and on $\Mhi$.

\emph{Proof.} For $v(\Gamma)\le r$ the sum over $|S|>r$ in Step 5 is empty. Since
$|\homd(Q)|\le\Mhi^{e(Q)}\le\Upsilon_r:=\max\{1,\Mhi\}^{\binom r2}$, and the values may be negative, bound the partial
derivatives of the polynomial on the symmetric cube $[-\Upsilon_r,\Upsilon_r]$ and apply the chain rule. A subgraph of
a tree on at most $v_*-1$ vertices is again such a tree, whose $\homd$ is constant. For a tree whose number of
vertices lies between $v_*$ and $r$, the derivative of each subtree is zero or at most $L\etree$. For
$\mathrm{cr}=1$ the subgraphs are trees or unicyclic graphs on at most $r$ vertices, with derivatives at most
$L\euni$, using $\etree\le\euni$. In general $\homd(Q;\pi,M)$ is linear in the copy of $\pi$ at each vertex and $M$
is fixed, so $|\partial_t\homd(Q)|\le v(Q)\max\{1,\Mhi\}^{e(Q)}\eta\le r\Upsilon_rL$.

\medskip\noindent\textbf{Step 7 (uniform coefficient bound).}
For a subgraph term with $v:=v(\Gamma)\ge2$, every $r\ge0$ and every $z\in[K]^V$,
$|\mathcal B^{(r)}_\Gamma(z)|\le c_v\varrho_v^{-|\Gamma|}\eta$, where
$\varrho_v:=\log(3/2)/(\binom v2\max\{1,\Mhi\})$ and $c_v:=3^{v+1}v$.

\emph{Proof.} On the system on $V$ take the complex polydisc $\mathbb D:=\{|\xi_e|\le\varrho_v,\ e\subseteq V\}$.
(1) For any set of pairs inside $V$ the product $\prod_e(1+g_e\xi_e)$ is within
$e^{\binom v2\Mhi\varrho_v}-1\le\tfrac12$ of $1$. So every conditional denominator
$\sum_{z'_U}\prod_k\pi_{z'_k}\prod_e(1+g_e\xi_e)$ is within $\tfrac12$ of $1$, since $\pi$ is positive with sum $1$;
its modulus is at least $\tfrac12$ and the moduli of its terms sum to at most $\tfrac32$.
(2) Likewise $|f_{ia}-1|\le\tfrac12$, so $|\sum_a\pi_af_{ia}|\ge\tfrac12$; by $\sum_a\dot\pi_a=0$,
$|\sum_a\dot\pi_af_{ia}|=|\sum_a\dot\pi_a(f_{ia}-1)|\le\eta/2$, hence $|\Phi(f_i)|\le\eta$ and
$|\widetilde S^{(V)}|\le v\eta$.
(3) $|\mathcal Q^{(V)}_U\widetilde S^{(V)}|\le3v\eta$ and $|\mathcal D^{(V)}_S\widetilde S^{(V)}|\le2^{|S|}3v\eta$.
These functions are analytic on $\mathbb D$, where the denominators do not vanish. The Cauchy estimate
$|[\xi^\Gamma]F|\le\sup_{\mathbb D}|F|\,\varrho_v^{-|\Gamma|}$, the identity $\sum_{S\subseteq V}2^{|S|}=3^v$ and
Step 4(iii) give the claim.

\medskip\noindent\textbf{Step 8 (pairing).}
Let $\Pi_{D_0}:=\sum_{1\le|\Gamma|\le D_0}\xi^\Gamma\mathcal B^{(r)}_\Gamma(Z)$. At $\xi=0$, $\widetilde S\equiv0$, so
$\mathcal S_r(0;z)=0$ and $\Pi_{D_0}$ is the Taylor polynomial of degree $D_0$ of $\mathrm{Sw}_r$ in $\xi$. Under
\eqref{eq:condA}, the hypotheses of the proposition and $\delta\le1$,
\[
  \Var_t(\Pi_{D_0})\le C_{D_0}\big[N_{v_*}\etree^2+\delta^3\euni^2+\delta^5/n+n\delta^r\big],
\]
with $C_{D_0}$ depending only on $(q_0,r,D_0,L,\Mhi)$.

\emph{Proof.} Sort the subgraph terms into five classes. \emph{Null}: disconnected, or $G_\Gamma$ a tree with
$v(\Gamma)\le\min\{r,v_*-1\}$; the coefficient vanishes identically by Steps 4(iv) and 6. \emph{Tree}: $G_\Gamma$ a
tree with $v_*\le v(\Gamma)\le r$. \emph{Unicyclic}: $v(\Gamma)\le r$ and $\mathrm{cr}=1$. \emph{Multicyclic}:
$v(\Gamma)\le r$ and $\mathrm{cr}\ge2$. \emph{Large}: connected with $v(\Gamma)\ge r+1$, where the coefficient is at
most $c_v\varrho_v^{-|\Gamma|}L$ by Step 7, and $v\le D_0+1$ because $|\Gamma|\le D_0$. Then
$\Var_t(\Pi_{D_0})\le4\sum\Var_t(\Pi_{\text{class}})$ over the four nonnull classes. For two placed subgraph terms
$\Gamma,\Gamma'$ of the same class write $W_\Gamma:=\xi^\Gamma\mathcal B^{(r)}_\Gamma(Z)$. If their vertex sets are
disjoint, $W_\Gamma$ and $W_{\Gamma'}$ are functions of $(Z_{V(\Gamma)},(A_e)_{e\in\Gamma})$ and of
$(Z_{V(\Gamma')},(A_e)_{e\in\Gamma'})$ respectively and are independent. Otherwise the union
$U:=\Gamma\uplus\Gamma'$, with multiplicities $\mathsf n_e=\mathsf m_e+\mathsf m'_e$, is connected. Given $Z$ the
pairs are independent, and by Step 1(iii) and $C_\xi\Delta\le1$,
\[
  |\Cov(W_\Gamma,W_{\Gamma'})|\le2(C_\xi\Delta)^{2d(U)}\|\mathcal B_\Gamma\|_\infty\|\mathcal B_{\Gamma'}\|_\infty,
\]
because
$|\E[W_\Gamma W_{\Gamma'}]|\le\|\mathcal B_\Gamma\|_\infty\|\mathcal B_{\Gamma'}\|_\infty(C_\xi\Delta)^{\sum_ec(\mathsf n_e)}$
with $c(\cdot)\ge2$, while the exponent of $|\E W_\Gamma\,\E W_{\Gamma'}|$ is
$\sum c(\mathsf m_e)+\sum c(\mathsf m'_e)\ge2d(\Gamma)+2d(\Gamma')\ge2d(U)$. Fix the isomorphism types of the two terms
and their overlap pattern; there are finitely many, depending only on $D_0$. There are at most $n^{v(U)}$
placements, and $d(U)\le2D_0$.
\emph{Tree class}: $d(U)\ge d(\Gamma)=v(\Gamma)-1\ge v_*-1$ and $v(U)\le d(U)+1$, so
$n^{v(U)}\Delta^{2d(U)}\le n\delta^{d(U)}\le n\delta^{v_*-1}=N_{v_*}$, and the coefficients contribute at most
$CL^2\etree^2$ by Step 6.
\emph{Unicyclic class}: $U$ contains the cycle of $G_\Gamma$, so $v(U)\le d(U)$ and $d(U)\ge3$; hence
$n^{v(U)}\Delta^{2d(U)}\le\delta^{d(U)}\le\delta^3$, and the coefficients contribute at most $CL^2\euni^2$.
\emph{Multicyclic class}: $\mathrm{cr}(U)\ge2$ and $v(U)\le d(U)-1$, and a connected simple graph of cycle rank $2$
has at least $5$ edges, so $n^{v(U)}\Delta^{2d(U)}\le\delta^{d(U)}/n\le\delta^5/n$; the coefficients contribute at
most $CL^2$.
\emph{Large class}: $d(U)\ge v(\Gamma)-1\ge r$ and $v(U)\le d(U)+1$, so the placements contribute at most
$n\delta^r$ and the coefficients at most $CL^2$. Sum over the finitely many types.

\medskip\noindent\textbf{Step 9 (remainder).}
Let $\mathrm{Rem}_{D_0}:=\mathrm{Sw}_r-\Pi_{D_0}$, $\varsigma:=\sqrt\delta\log n$ and
\[
  \mathcal G:=\Big\{\max_{v\in[n],\,a\in[K]}\Big|\sum_{u\ne v}\xi_{vu}\ind\{Z_u=a\}\Big|\le\varsigma\Big\}.
\]
Under \eqref{eq:condA}, the hypotheses of the proposition, $\delta\le1$ and $D_0\ge r+2$:
(i) there is $n_0$ depending only on $(q_0,\Mhi)$ such that
$\Prob_t(\mathcal G^c)\le2Kn\exp(-q_0^2\log^2n/36)$ for $n\ge n_0$;
(ii) there are $C$ and $n_R$ depending only on $(K,q_0,r,D_0,L,\Mhi)$ and $c_R\in(0,1]$ depending only on
$(K,r,\Mhi)$ such that, for $n\ge n_R$ and $\varsigma\le c_R/2$,
$|\mathrm{Rem}_{D_0}|\le C\eta\,n(n\Delta)^{r+1}\varsigma^{D_0-r}$ on $\mathcal G$ and
$|\mathrm{Rem}_{D_0}|\le Cn^{2D_0}$ everywhere;
(iii) consequently
$\E_t\mathrm{Rem}_{D_0}^2\le C\big[n^{r+3}\delta^{D_0+1}(\log n)^{2(D_0-r)}+n^{4D_0+1}e^{-q_0^2\log^2n/36}\big]$.

\emph{Proof.} (i) Given $Z$, $\sum_u\xi_{vu}\ind\{Z_u=a\}$ is a sum of at most $n$ independent terms, each of
modulus at most $2\Delta/q_0$; the sum of the conditional means has modulus at most $2\Mhi\delta/q_0$, which is at
most $\varsigma/2$ when $\log n\ge4\Mhi/q_0$, using $\delta\le\sqrt\delta$; and the sum of the conditional variances
is at most $4\delta/q_0^2$. Bernstein's inequality, with centered terms of modulus at most $4\Delta/q_0$ and
deviation $\varsigma/2$, bounds the tail probability by
$2\exp\big(-\tfrac{\varsigma^2/4}{2(4\delta/q_0^2+2\Delta\varsigma/(3q_0))}\big)$; since
$\Delta\varsigma=\delta\log n/\sqrt n\le\delta$, the denominator is at most $9\delta/q_0^2$ and the exponent at most
$-q_0^2\log^2n/36$. Take a union bound over the $nK$ pairs $(v,a)$.

(ii) \emph{Local decomposition.} $\mathrm{Sw}_r=\sum_i\sum_{|S|\le r}\mathcal D_S\Phi(f_i)$. For a root $i$ and a
sweep set $S$ let $\Omega:=\{i\}\cup S$, the inner variables $x:=(\xi_e)_{e\subseteq\Omega}$ and the outer factors
$\phi_{va}:=\prod_{u\notin\Omega}(1+M[a,z_u]\xi_{vu})$ for $v\in\Omega$. Given the labels outside $\Omega$, the term is
a function $g_{i,S}(x,\phi;z_\Omega)$: the conditional weight of $z'_U$, $U\subseteq S$, is proportional to
$\prod_{k\in U}\pi_{z'_k}\phi_{k,z'_k}\prod_{e\subseteq\Omega,\,e\cap U\ne\emptyset}(1+g_e\xi_e)$, and
$f_{ia}=\phi_{ia}\prod_{k\in\Omega\setminus\{i\}}(1+M[a,z_k]\xi_{ik})$.

\emph{Connected decomposition.} If the graph $(\Omega,\operatorname{supp}x)$ is disconnected, then $g_{i,S}=0$. Indeed,
take a component $W$ not containing $i$, so $W\subseteq S$. Given the outer labels, $\phi_{ka}$ depends only on
$(k,a)$; it is a single-vertex potential and couples no two labels. No pair of $\operatorname{supp}x$ joins $W$ and
$\Omega\setminus W$, so the conditional weight of $z'_U$ is a product of a function of the labels in $W$ and a
function of the labels in $\Omega\setminus W$. Moreover $\Phi(f_i)$ does not depend on $z_W$, because the factors of
$f_{ia}$ with $k\in W$ equal $1$. Summing over the labels in $W$ shows that $\mathcal Q_U$ and
$\mathcal Q_{U\setminus W}$ agree on $\Phi(f_i)$; taking $u\in W$, the terms for $U$ and $U\triangle\{u\}$ have
opposite signs and equal values, and the alternating sum vanishes. Apply inclusion and exclusion over sets of pairs:
$g_{i,S}(x)=\sum_{\mathsf B\subseteq E_\Omega}\sum_{\mathsf B'\subseteq\mathsf B}(-1)^{|\mathsf B\setminus\mathsf B'|}g_{i,S}(x_{\mathsf B'},0)$,
and the inner sum equals $x^{\mathsf B}h_{\mathsf B}(x_{\mathsf B},\phi)$ with
$h_{\mathsf B}:=\int_{[0,1]^{\mathsf B}}\partial_{x_{\mathsf B}}g_{i,S}(\tau\odot x_{\mathsf B},0,\phi)\,\dd\tau$. If
$(\Omega,\mathsf B)$ is disconnected, every term of the inner sum is evaluated at a point whose support is contained
in $\mathsf B$ and vanishes. Hence $g_{i,S}=\sum_{\mathsf B}x^{\mathsf B}h_{\mathsf B}(x_{\mathsf B},\phi)$, the sum
running over the sets $\mathsf B$ for which $(\Omega,\mathsf B)$ is connected; then $|\mathsf B|\ge s':=|\Omega|-1$.

\emph{Bounds on a complex neighborhood.} Let $\rho_x:=\log(5/4)/(\binom{r+1}2\max\{1,\Mhi\})$,
$c_\phi:=(6/5)^{1/(r+1)}-1$ and $c_R:=\min\{1,\log(1+c_\phi)/(3K\max\{1,\Mhi\})\}$. On the region
$\{|x_e|\le\rho_x\}\times\{|\phi_{va}-1|\le c_\phi\}$ every product
$\prod_{k\in U}\phi_{k,z'_k}\prod_e(1+g_ex_e)$ in a conditional denominator is within
$(1+c_\phi)^{r+1}\tfrac54-1\le\tfrac12$ of $1$, and so is $f_{ia}$. The argument of Step 7 then shows that $g_{i,S}$
is analytic on this region with $|g_{i,S}|\le3\cdot2^r\eta$. For $|x_e|\le\rho_x/2$ the Cauchy estimate with radius
$\rho_x/2$ gives $|h_{\mathsf B}|\le C'\eta$ with $C':=3\cdot2^r(2/\rho_x)^{\binom{r+1}2}$.

\emph{Radial continuation.} Replace all edge variables by $w\xi$ with $w\in\mathbb C$,
$|w|\le\mathcal R:=c_R/\varsigma$; then $\mathcal R\ge2$ for $\varsigma\le c_R/2$. On $\mathcal G$:
$|wM[a,z_u]\xi_{vu}|\le2c_R\Mhi/(q_0\sqrt n\log n)\le\tfrac12$ for $n\ge n_R$, so
\[
  \log\phi_{va}(w)=w\sum_{a'\in[K]}M[a,a']\sum_{u\notin\Omega:\,z_u=a'}\xi_{vu}+\rho_{va},\qquad
  |\rho_{va}|\le\sum_u|wM\xi_{vu}|^2\le\frac{4c_R^2\Mhi^2}{q_0^2\log^2n}.
\]
Each inner sum differs from the full sum in $\mathcal G$ by at most $(r+1)2\Delta/q_0\le\varsigma$ for $n\ge n_R$, so
its modulus is at most $2\varsigma$ and the linear part has modulus at most $2Kc_R\Mhi$; and
$|\rho_{va}|\le Kc_R\Mhi$ for $n\ge n_R$. Hence $|\phi_{va}(w)-1|\le e^{3Kc_R\Mhi}-1\le c_\phi$. The inner variables
satisfy $|wx_e|\le2c_R/(q_0\sqrt n\log n)\le\rho_x/2$ for $n\ge n_R$. Therefore
$G_{\mathsf B}(w):=h_{\mathsf B}(wx_{\mathsf B},\phi(w))$ is analytic on $|w|\le\mathcal R$ with
$|G_{\mathsf B}|\le C'\eta$.

\emph{Taylor tail.} The monomial $x^{\mathsf B}$ has degree $|\mathsf B|$. For $G$ analytic on $|w|\le\mathcal R$,
the homogeneous part of degree $j$ of $G(\xi)$ is $[w^j]G(w\xi)$, of modulus at most
$\sup_{|w|=\mathcal R}|G|\,\mathcal R^{-j}$. So the Taylor polynomial of degree $D_0$ of
$x^{\mathsf B}h_{\mathsf B}$ is $x^{\mathsf B}T_{D_0-|\mathsf B|}h_{\mathsf B}$, and for $|\mathsf B|\le D_0$,
$|(h_{\mathsf B}-T_{D_0-|\mathsf B|}h_{\mathsf B})(\xi)|\le2C'\eta\mathcal R^{-(D_0+1-|\mathsf B|)}$, using
$\mathcal R\ge2$; for $|\mathsf B|\ge D_0+1$, $T_{D_0-|\mathsf B|}=0$. Also
$|x^{\mathsf B}|\le(2\Delta/q_0)^{|\mathsf B|}$, $2\Delta/q_0\le\varsigma/c_R\le\tfrac12$ for $n\ge n_R$, and
$|\mathsf B|\ge s'$. In both cases
$|x^{\mathsf B}(h_{\mathsf B}-T_{D_0-|\mathsf B|}h_{\mathsf B})|\le C\eta\,\Delta^{s'}\varsigma^{D_0+1-s'}$.

\emph{Counting.} There are at most $2n^{s'+1}$ pairs $(i,S)$ with $|\{i\}\cup S|=s'+1$, $0\le s'\le r$, and each
has at most $2^{\binom{r+1}2}$ sets $\mathsf B$. Since $\Pi_{D_0}$ is the Taylor polynomial of degree $D_0$ of
$\mathrm{Sw}_r=\sum g_{i,S}$ and $n\Delta/\varsigma=\sqrt n/\log n\ge1$, on $\mathcal G$
\[
  |\mathrm{Rem}_{D_0}|\le C\eta\sum_{s'=0}^{r}n^{s'+1}\Delta^{s'}\varsigma^{D_0+1-s'}
  \le C''\eta\,n(n\Delta)^{r}\varsigma^{D_0+1-r}\le C''\eta\,n(n\Delta)^{r+1}\varsigma^{D_0-r}.
\]

\emph{Bound everywhere.} For real $\xi=\xi(A)$, $|\Phi(f_i)|\le L$ by Step 2, conditional expectations do not
increase the supremum, $|\mathcal D_S\Phi(f_i)|\le2^rL$, and there are at most $(r+1)n^{r+1}$ pairs $(i,S)$; hence
$|\mathrm{Sw}_r|\le Cn^{r+1}$. There are at most $n^{2D_0}$ subgraph terms with $|\Gamma|\le D_0$, $|\xi^\Gamma|\le1$,
and the coefficients are bounded by Step 7 with $v\le2D_0$; hence $|\Pi_{D_0}|\le Cn^{2D_0}$. Since $D_0\ge r+2$,
$|\mathrm{Rem}_{D_0}|\le Cn^{2D_0}$.

(iii) $n^2(n\Delta)^{2r+2}\varsigma^{2(D_0-r)}=n^{r+3}\delta^{r+1}\cdot\delta^{D_0-r}(\log n)^{2(D_0-r)}$; on
$\mathcal G^c$ use the bound that holds everywhere together with (i); and $\eta\le L$.

\medskip\noindent\textbf{Step 10 (assembly).}
By Steps 2 and 3, $\cI(t)=\E_tS_{\mathrm{obs}}^2\le\E_t\mathrm{Sw}_r^2$ and
$\E_t\mathrm{Sw}_r=\E_tS_{\mathrm{obs}}=0$, so $\E\Pi_{D_0}=-\E\mathrm{Rem}_{D_0}$ and
\[
  \E_t\mathrm{Sw}_r^2\le2\E\Pi_{D_0}^2+2\E\mathrm{Rem}_{D_0}^2
  =2\Var(\Pi_{D_0})+2(\E\mathrm{Rem}_{D_0})^2+2\E\mathrm{Rem}_{D_0}^2
  \le2\Var_t(\Pi_{D_0})+4\E_t\mathrm{Rem}_{D_0}^2.
\]
Insert Steps 8 and 9 and take $\varsigma_0:=c_R/2$ and $n_I:=\max\{n_0,n_R,\lceil\Delta_0^{-2}\rceil\}$. The
constants depend only on $(K,\Mhi,L,q_0,r,D_0)$. The scales $\etree$ and $\euni$ enter only through Steps 6 and 8,
and $\min_a\pi_a$ enters no constant: Step 2 and the bound of Step 9 that holds everywhere use only the bound $L$ on
the relative derivatives, and Step 7 and the bounds on complex neighborhoods in Step 9 use only that $\pi$ is
positive with sum $1$ and the bound on $\|\dot\pi\|_1$.
\end{proof}

\section{The lower bound on the curve}
\label{app:curve}

\subsection{The path and its closed forms}

\paragraph{The curve path.}
Let $\nu:=(-\tfrac12,-\tfrac15,\tfrac15,\tfrac35)$, $\eps_0:=\tfrac1{400}$,
$w^0:=(\tfrac15,\tfrac3{10},\tfrac7{20},\tfrac3{20})$ and
\[
  g^{(2)}:=\big(\tfrac{200}{77},-\tfrac{25}8,-\tfrac{25}{28},\tfrac{125}{88}\big),\qquad
  g^{(3)}:=\big(-\tfrac{1000}{231},\tfrac{125}{12},-\tfrac{125}{14},\tfrac{125}{44}\big).
\]
For $t\in(0,\tfrac1{160})$ let $x(t):=\tfrac12\big(1-t+\sqrt{\tfrac13+2t-3t^2}\big)$. For $a\in(0,1]$,
$\eps\in(0,a^3\eps_0]$ and $u\in[1,2]$ define
\begin{gather*}
  \theta(u):=\big(x(u\eps),\ 1-x(u\eps)-u\eps,\ u\eps\big),\qquad e_3(u):=\theta_1(u)\theta_2(u)\theta_3(u),\\
  \mathsf d_a:=-\frac3{a^2}\,g^{(2)}+\frac2{a^3}\,g^{(3)},\qquad w^{(a)}(u):=w^0+\big(e_3(u)-e_3(1)\big)\mathsf d_a .
\end{gather*}
Let $Q^{\mathrm{cur},a}_{\eps,u}$ be the law of $(Z_1,b_1)$ under which $Z_1\sim\theta(u)$ and $b_1$ is independent of
$Z_1$ with values $a\nu_j$ and probabilities $w^{(a)}_j(u)$. Let $\PA{u}$ be the law of the verdicts of $n$ answers
under $Q^{\mathrm{cur},a}_{\eps,u}$ and $\cI_{a,\eps}(u):=\sum_A\PA{u}(A)\big(\partial_u\log\PA{u}(A)\big)^2$ its
Fisher information.

\paragraph{Augmented types.}
A type is a pair $(c,j)$ of a meaning $c\in[3]$ and an atom index $j\in[4]$, so $K=12$. Its law and the kernel are
\[
  \pi^{(a)}_{(c,j)}(u):=\theta_c(u)\,w^{(a)}_j(u),\qquad
  M_a[(c,j),(c',j')]:=\ind\{c=c'\}+a\nu_j+a\nu_{j'} .
\]
Along the path $\mu_k(u):=\sum_jw^{(a)}_j(u)(a\nu_j)^k$. For a graph $G$ let
$F_G:=\E\prod_{xy\in E(G)}(\ind\{Z_x=Z_y\}+b_x+b_y)$. Let
$G_\infty:=\max_j\big(3|g^{(2)}_j|+2|g^{(3)}_j|\big)=\tfrac{725}{24}$ and
$G_1:=\sum_j\big(3|g^{(2)}_j|+2|g^{(3)}_j|\big)=\tfrac{71275}{924}<77.2$.

\begin{lemma}[Closed forms]
\label{lem:closed}
Let the propensities be i.i.d., independent of the meanings, with mean zero and finitely many values $\nu_j$ taken
with probabilities $w_j$; write $\mu_k:=\sum_jw_j\nu_j^k$, $\pi_{(c,j)}:=\theta_cw_j$ and
$M[(c,j),(c',j')]:=\ind\{c=c'\}+\nu_j+\nu_{j'}$. Then the edge has $F=P_2$; the wedge, the path on three vertices,
has $F=P_3+\mu_2$; the path with three edges has $F=P_4+2P_2\mu_2$; the star with three leaves has
$F=P_4+3P_2\mu_2+\mu_3$. Moreover $F_G=\homd(G;\pi,M)$ for every graph $G$.
\end{lemma}

\begin{proof}
Expand the factor of every edge into three terms; $F_G$ is the sum over all selections of
$\ind\{Z_x=Z_y\}$, $b_x$ or $b_y$ for each edge $xy$. Let $k_v$ be the number of edges that select $b_v$. By
independence the expectation of a selection is
$\E[\prod_{\text{edges selecting the indicator}}\ind\{Z_x=Z_y\}]\cdot\prod_v\E[b_v^{k_v}]$, which vanishes as soon
as some $k_v=1$. \emph{Edge}: only the indicator remains, giving $P_2$. \emph{Wedge} with edges $12$ and $23$: all
indicators give $\Prob(Z_1=Z_2=Z_3)=P_3$; both edges selecting $b_2$ give $\mu_2$; every other selection has some
$k_v=1$. \emph{Path with edges $12$, $23$, $34$}: the propensities of the leaves $1$ and $4$ occur in one edge only
and cannot be selected; all indicators give $P_4$; the selections $(b_2,b_2,\ind\{Z_3=Z_4\})$ and
$(\ind\{Z_1=Z_2\},b_3,b_3)$ give $\mu_2P_2$ each; in every other selection $b_2$ or $b_3$ occurs exactly once.
\emph{Star with center $1$ and leaves $2,3,4$}: the leaves cannot be selected; if $j$ edges select the propensity
$b_1$ of the center, then $j=0$ gives $P_4$,
$j=1$ gives zero, $j=2$ occurs in three ways with $\mu_2P_2$ each, and $j=3$ gives $\mu_3$. Finally
$F_G=\homd(G;\pi,M)$ is the expectation written out over the values of the types $(Z_x,b_x)$.
\end{proof}

\begin{lemma}[Properties of the curve path]
\label{lem:curve-path}
Let $a\in(0,1]$ and $\eps\in(0,a^3\eps_0]$, let $u$ range over $(\tfrac12,\tfrac52)$ and write
$t:=u\eps\in(0,\tfrac1{160})$, $x:=x(t)$ and $y:=1-x-t$.
\begin{enumerate}
  \item[(i)] $\theta(u)\in\Simplex$ and $P_2(\theta(u))=\tfrac23$; $x\in[0.78,0.80]$, $y\in[0.19,0.22]$ and
        $x'(t)\in[0.31,0.37]$.
  \item[(ii)] $\sum_j\mathsf d_{a,j}=0$, $\sum_ja\nu_j\,\mathsf d_{a,j}=0$, $\sum_j(a\nu_j)^2\mathsf d_{a,j}=-3$ and
        $\sum_j(a\nu_j)^3\mathsf d_{a,j}=2$; $\|\mathsf d_a\|_\infty\le G_\infty a^{-3}$ and
        $\|\mathsf d_a\|_1\le G_1a^{-3}$. The vector $w^{(a)}(u)$ is a probability vector with
        $\sum_ja\nu_jw^{(a)}_j(u)=0$ and $w^{(a)}_j(u)\ge\tfrac18$, and
        $\mu_2(u)-\mu_2(1)=-3(e_3(u)-e_3(1))$, $\mu_3(u)-\mu_3(1)=2(e_3(u)-e_3(1))$.
  \item[(iii)] The moments $\homd(T;\pi^{(a)}(u),M_a)$ of the edge, the wedge, the path with three edges and the star
        with three leaves do not depend on $u$.
  \item[(iv)] $u\mapsto\pi^{(a)}(u)$ is real analytic on $(\tfrac12,\tfrac52)$, $\pi^{(a)}_{(c,j)}(u)>0$,
        $\|\dot\pi^{(a)}(u)\|_1\le17\,\eps/a^3$ and
        $\max_{(c,j)}|\dot\pi^{(a)}_{(c,j)}(u)|/\pi^{(a)}_{(c,j)}(u)\le3$.
  \item[(v)] $\max|M_a|\le\tfrac{11}5$. For every integer $k\ge0$, $|\mu_k(u)|\le1$ and
        $|\partial_u\mu_k(u)|\le1.81\,\eps$. For every simple graph $G$ on at most $r$ vertices,
        $|\partial_u\homd(G;\pi^{(a)}(u),M_a)|\le5\,r\,3^{\binom r2}\,\eps$.
  \item[(vi)] $H(\theta(2))-H(\theta(1))\ge\tfrac12\eps\log(1/\eps)$.
\end{enumerate}
\end{lemma}

\begin{proof}
(i) Let $R(t):=\tfrac13+2t-3t^2$. By definition $2x-(1-t)=\sqrt R$; squaring,
$4x^2-4x(1-t)+(1-t)^2=\tfrac13+2t-3t^2$, that is, $x^2+(1-x-t)^2+t^2=\tfrac23$. Indeed the left side equals
$2x^2-2x(1-t)+(1-t)^2+t^2$, and inserting the previous identity gives
$\tfrac12[\tfrac13+2t-3t^2-(1-t)^2]+(1-t)^2+t^2=\tfrac23$. For $t\in(0,\tfrac1{100}]$: $R$ increases on
$[0,\tfrac13]$, so $R\in[\tfrac13,\tfrac13+0.02]$ and $\sqrt R\in[0.5773,0.5945]$; hence
$x=(1-t+\sqrt R)/2\in[0.7836,0.7973]$ and $y=1-x-t\in[0.1927,0.2164]$, and the three components are positive with
sum $1$. Further $x'(t)=\tfrac12\big(-1+(1-3t)/\sqrt R\big)$ and
$(1-3t)/\sqrt R\in[0.97/0.5945,\,1/0.5773]\subset[1.63,1.74]$, so $x'\in[0.31,0.37]$.

(ii) Let $V$ be the $4\times4$ matrix $V_{kj}:=\nu_j^k$, $k=0,1,2,3$. Substituting the rational numbers,
$Vg^{(2)}=(0,0,1,0)^\top$ and $Vg^{(3)}=(0,0,0,1)^\top$; for example
$\sum_jg^{(2)}_j=\tfrac{200}{77}-\tfrac{25}8-\tfrac{25}{28}+\tfrac{125}{88}=\tfrac{1600-1925-550+875}{616}=0$, and the
seven other equalities are checked in the same way. Hence $V\mathsf d_a=(0,0,-3a^{-2},2a^{-3})^\top$, and
multiplying the four rows by $1$, $a$, $a^2$ and $a^3$ gives the four identities. Since $0<a\le1$,
$a^{-2}\le a^{-3}$, so $|\mathsf d_{a,j}|\le\big(3|g^{(2)}_j|+2|g^{(3)}_j|\big)a^{-3}$; the four values of
$3|g^{(2)}_j|+2|g^{(3)}_j|$ are $\tfrac{3800}{231}$, $\tfrac{725}{24}$, $\tfrac{575}{28}$ and $\tfrac{875}{88}$,
with maximum $\tfrac{725}{24}$ and sum $\tfrac{71275}{924}$.

The vector $w^0$ satisfies $\sum_jw^0_j=1$ and
$\sum_j\nu_jw^0_j=-\tfrac1{10}-\tfrac3{50}+\tfrac7{100}+\tfrac9{100}=0$. Hence $\sum_jw^{(a)}_j(u)=1$,
$\sum_ja\nu_jw^{(a)}_j(u)=0$, $\mu_2(u)=\mu_2(1)-3(e_3(u)-e_3(1))$ and $\mu_3(u)=\mu_3(1)+2(e_3(u)-e_3(1))$. From
$x+y=1-t$ and $xy+t(x+y)=\tfrac12\big((x+y+t)^2-P_2\big)=\tfrac16$ we get $xy=\tfrac16-t+t^2$, so
$e_3=xyt=\tfrac t6-t^2+t^3$ and $\dd e_3/\dd t=\tfrac16-2t+3t^2\in[0.146,\tfrac16]\subset[0.13,0.18]$. Therefore
$|e_3(u)-e_3(1)|\le0.18\,|u-1|\,\eps\le0.27\,\eps\le0.27\,a^3\eps_0$ and
\[
  |w^{(a)}_j(u)-w^0_j|\le0.27\,a^3\eps_0\cdot G_\infty a^{-3}=\frac{0.27}{400}\cdot\frac{725}{24}<0.021,\qquad
  w^{(a)}_j(u)\ge0.15-0.021>\tfrac18 .
\]

(iii) By (ii), $b_1$ is independent of $Z_1$ with mean zero and finitely many values, so \cref{lem:closed} applies
for every $u$ and $\homd(G;\pi^{(a)}(u),M_a)=F_G$. The edge: $P_2=\tfrac23$. For three masses Newton's identities give
$P_3=1-3e_2+3e_3$ and $P_4=P_3-e_2P_2+e_3$ with $e_2=(1-P_2)/2=\tfrac16$, so on the curve $P_3=\tfrac12+3e_3$ and
$P_4=\tfrac7{18}+4e_3$. Write $\Delta e_3:=e_3(u)-e_3(1)$. The wedge moment $P_3+\mu_2$ changes by
$3\Delta e_3-3\Delta e_3=0$; the moment $P_4+2P_2\mu_2=P_4+\tfrac43\mu_2$ of the path with three edges changes by
$4\Delta e_3-4\Delta e_3=0$; and the star moment $P_4+3P_2\mu_2+\mu_3=P_4+2\mu_2+\mu_3$ changes by
$4\Delta e_3-6\Delta e_3+2\Delta e_3=0$.

(iv) Since $\tfrac13+2t-3t^2>0$, the functions $x$, $\theta$, $e_3$, $w^{(a)}$ and $\pi^{(a)}$ are real analytic in
$u$; positivity follows from (i) and (ii). Now $\dot\theta=\eps(x',-x'-1,1)$, so
$\|\dot\theta\|_1=\eps(2x'+2)\le2.74\,\eps\le2.74\,\eps/a^3$, and $\dot w^{(a)}=\eps\,(\dd e_3/\dd t)\,\mathsf d_a$, so
$\|\dot w^{(a)}\|_1\le0.18\,\eps\,G_1a^{-3}\le13.9\,\eps/a^3$, because $0.18\times77.2<13.9$. Since
$\dot\pi^{(a)}_{(c,j)}=\dot\theta_cw^{(a)}_j+\theta_c\dot w^{(a)}_j$ and $\sum_jw^{(a)}_j=\sum_c\theta_c=1$,
$\|\dot\pi^{(a)}\|_1\le\|\dot\theta\|_1+\|\dot w^{(a)}\|_1\le16.64\,\eps/a^3\le17\,\eps/a^3$. For the relative
derivatives,
$|\dot\pi^{(a)}_{(c,j)}|/\pi^{(a)}_{(c,j)}\le|\dot\theta_c|/\theta_c+|\dot w^{(a)}_j|/w^{(a)}_j$. For $c=3$,
$\dot\theta_3/\theta_3=1/u\le2$; for $c=1$ the ratio is at most $0.37\,\eps/0.78$ and for $c=2$ at most
$1.37\,\eps/0.19$, both below $0.02$ because $\eps\le\tfrac1{400}$. Further
$|\dot w^{(a)}_j|/w^{(a)}_j\le0.18\,\eps\,G_\infty a^{-3}\cdot8\le0.18\cdot\tfrac1{400}\cdot\tfrac{725}{24}\cdot8<0.11$.
The total is at most $2.11<3$.

(v) The entries of $M_a$ are $\ind\{c=c'\}+a\nu_j+a\nu_{j'}$, at most $1+\tfrac{6a}5\le\tfrac{11}5$ and at least
$-a\ge-1$, so $\max|M_a|\le\tfrac{11}5$.

\emph{Moments of the propensity.} Since $w^{(a)}(u)$ is a probability vector and $|a\nu_j|\le\tfrac35$,
$|\mu_k(u)|\le(\tfrac35)^k\le1$. Next
$\partial_u\mu_k=\sum_j\dot w^{(a)}_j(a\nu_j)^k=\eps\,\tfrac{\dd e_3}{\dd t}\sum_j\mathsf d_{a,j}(a\nu_j)^k$ with
$\dd e_3/\dd t\in[0.13,0.18]$. By (ii) this is zero for $k=0,1$; it equals $-3\eps\,\dd e_3/\dd t$ for $k=2$, of
absolute value at most $0.54\,\eps$; and $2\eps\,\dd e_3/\dd t$ for $k=3$, at most $0.36\,\eps$. For $k\ge4$,
$|\sum_j\mathsf d_{a,j}(a\nu_j)^k|\le a^k(\tfrac35)^k\|\mathsf d_a\|_1\le a^{k-3}(\tfrac35)^kG_1\le(\tfrac35)^4G_1<10.01$,
because $a^{k-3}\le1$, $(\tfrac35)^k\le(\tfrac35)^4=0.1296$ and $0.1296\times77.2<10.01$; hence
$|\partial_u\mu_k|\le0.18\times10.01\,\eps<1.81\,\eps$.

\emph{Graph moments.} By (ii) and \cref{lem:closed}, $\homd(G;\pi^{(a)}(u),M_a)=F_G$. Expand the factor of every
edge into three terms as in the proof of \cref{lem:closed}: $F_G$ is a sum over the $3^{e(G)}$ selections
$\varsigma$ of $\ind\{Z_x=Z_y\}$, $b_x$ or $b_y$ for each edge $xy$, and the expectation of a selection is
\[
  S_\varsigma(\theta)\cdot\prod_{v\in V(G)}\mu_{k_v},\qquad
  S_\varsigma(\theta):=\E\prod_{xy\text{ selecting the indicator}}\ind\{Z_x=Z_y\}=\prod_{C}P_{|C|}(\theta),
\]
where $k_v$ is the number of edges selecting $b_v$ and $C$ ranges over the connected components of the graph on
$V(G)$ whose edges are those selecting the indicator, with $P_1=1$. Here $0\le S_\varsigma\le1$ and
$|\partial_uP_m|=|m\sum_c\theta_c^{m-1}\dot\theta_c|\le m\|\dot\theta\|_1$, so
$|\partial_uS_\varsigma|\le\sum_C|C|\,\|\dot\theta\|_1=v(G)\|\dot\theta\|_1\le2.74\,r\,\eps$. Differentiating the
product, in which every other factor has absolute value at most $1$,
\[
  \Big|\partial_u\Big(S_\varsigma\prod_v\mu_{k_v}\Big)\Big|\le|\partial_uS_\varsigma|+\sum_v|\partial_u\mu_{k_v}|
  \le2.74\,r\,\eps+1.81\,r\,\eps=4.55\,r\,\eps .
\]
Summing over the $3^{e(G)}\le3^{\binom r2}$ selections,
$|\partial_uF_G|\le4.55\,r\,3^{\binom r2}\eps\le5\,r\,3^{\binom r2}\eps$.

(vi) Write $H(\theta)=h(x)+h(y)+h(t)$ with $h(s):=-s\log s$, so $h'(s)=-1-\log s$; with $y'=-x'-1$,
$\dd H/\dd t=x'\log(y/x)+\log(y/t)$. By (i), $x'\log(y/x)\ge0.37\log(0.19/0.80)\ge-0.54$ and
$\log y\ge\log0.19\ge-1.67$, so $\dd H/\dd t\ge\log(1/t)-2.21$. Therefore
\[
  H(\theta(2))-H(\theta(1))=\int_\eps^{2\eps}\frac{\dd H}{\dd t}\,\dd t
  \ \ge\ \eps\big(\log\tfrac1{2\eps}-2.21\big)\ \ge\ \eps\big(\log\tfrac1\eps-2.91\big)\ \ge\ \tfrac12\eps\log\tfrac1\eps,
\]
the last step using $\log(1/\eps)\ge\log400>5.99>5.82$.
\end{proof}

\subsection{Information along the curve path}

\begin{proposition}[Information bound on the curve]
\label{prop:curve-info}
Let $q_0\in(0,\tfrac12]$ and let $r\ge5$ and $D_0\ge r+2$ be integers. There are $C_I'$, $n_I'$ and
$\varsigma_0'>0$, depending only on $(q_0,r,D_0)$, such that for all $a\in(0,1]$, $n\ge n_I'$, $q\in[q_0,1-q_0]$,
$\Delta>0$ with $\delta\le1$ and $\sqrt\delta\log n\le\varsigma_0'$, $\eps\in(0,a^3\eps_0]$ and $u\in[1,2]$,
\[
  \cI_{a,\eps}(u)\le C_I'\Big[N_5\eps^2+\delta^3\eps^2+\frac{\delta^5}{n}+n\delta^r
  +n^{r+3}\delta^{D_0+1}(\log n)^{2(D_0-r)}+n^{4D_0+1}e^{-q_0^2\log^2n/36}\Big].
\]
The right side does not involve $a$, which only restricts the range of $\eps$.
\end{proposition}

\begin{proof}
Fix $a\in(0,1]$ and $\eps\in(0,a^3\eps_0]$ and apply \cref{prop:info} with $K:=12$, kernel $M:=M_a$,
$\Mhi:=\tfrac{11}5$, $[t_-,t_+]:=[1,2]$, $\pi_u:=\pi^{(a)}(u)=\theta(u)\otimes w^{(a)}(u)$, $v_*:=5$,
\[
  \etree:=\euni:=\eps\le\eps_0<1,\qquad L:=L'(r):=\max\Big\{3,\ 5\,r\,3^{\binom r2}\Big\}.
\]
We check its hypotheses.
\begin{itemize}
  \item \emph{Kernel.} $M_a$ is a symmetric real $12\times12$ matrix with $\max|M_a|\le\Mhi$, by
        \cref{lem:curve-path}(v).
  \item \emph{Model.} The augmented types $(Z_i,J_i)$ of the answers, with $J_i$ the atom index of answer $i$, are
        i.i.d.\ from $\pi^{(a)}(u)$; given the types the verdicts are independent with probabilities
        $q+\Delta M_a[(Z_i,J_i),(Z_j,J_j)]=q+\Delta(\ind\{Z_i=Z_j\}+a\nu_{J_i}+a\nu_{J_j})$. This is the model under
        $Q^{\mathrm{cur},a}_{\eps,u}$, so the law and the Fisher information of \cref{prop:info} are $\PA{u}$ and
        $\cI_{a,\eps}(u)$.
  \item \emph{Path.} It is real analytic on the neighborhood $(\tfrac12,\tfrac52)$ of $[1,2]$, positive, with
        $\|\dot\pi^{(a)}\|_1\le17\,\eps/a^3\le\tfrac{17}{400}\le L$ and relative derivatives at most $3\le L$, by
        \cref{lem:curve-path}(iv); and $L\ge1$.
  \item \emph{Integers and scales.} $v_*=5\ge2$, $r\ge5\ge1$, $D_0\ge r+2$ and $0\le\etree\le\euni\le1$.
  \item \emph{Small trees.} The trees on at most $v_*-1=4$ vertices are the single vertex, the edge, the wedge, the
        path with three edges and the star with three leaves. The single vertex has $\homd=1$ and the four others
        do not depend on $u$, by \cref{lem:curve-path}(iii).
  \item \emph{Larger graphs.} Trees whose number of vertices lies between $5$ and $r$ and connected unicyclic graphs
        on at most $r$ vertices are simple graphs on at most $r$ vertices, so
        $|\partial_u\homd|\le5\,r\,3^{\binom r2}\eps\le L\,\etree=L\,\euni$, by \cref{lem:curve-path}(v).
\end{itemize}
\Cref{prop:info} gives constants depending only on $(K,\Mhi,L,q_0,r,D_0)=(12,\tfrac{11}5,L'(r),q_0,r,D_0)$, that is,
only on $(q_0,r,D_0)$: they do not depend on the entries of $M_a$, hence not on $a$, nor on $\eps$ and $u$.
Inserting $v_*=5$ and $\etree=\euni=\eps$ gives the claim.
\end{proof}

\subsection{Two tools}

\begin{lemma}[Hellinger path bound]
\label{lem:hellinger}
Let $\{P_u\}_{u\in[1,2]}$ be positive probability distributions on a finite set, continuously differentiable in
$u$, with Fisher information $\cI(u)$. Then $\TV(P_1,P_2)\le\tfrac12\big(\int_1^2\cI(u)\,\dd u\big)^{1/2}$.
\end{lemma}

\begin{proof}
Let $\mathcal H(P,Q):=\big(\sum_A(\sqrt{P(A)}-\sqrt{Q(A)})^2\big)^{1/2}$. By the Cauchy--Schwarz inequality
$\sum_A|P(A)-Q(A)|\le\mathcal H(P,Q)\big(\sum_A(\sqrt{P(A)}+\sqrt{Q(A)})^2\big)^{1/2}\le2\mathcal H(P,Q)$, so
$\TV\le\mathcal H$. The map $u\mapsto(\sqrt{P_u(A)})_A$ is continuously differentiable with
$\partial_u\sqrt{P_u(A)}=\tfrac12\sqrt{P_u(A)}\,\partial_u\log P_u(A)$, hence
$\mathcal H(P_1,P_2)\le\int_1^2\big(\sum_A(\partial_u\sqrt{P_u(A)})^2\big)^{1/2}\dd u
=\tfrac12\int_1^2\sqrt{\cI(u)}\,\dd u\le\tfrac12\big(\int_1^2\cI\big)^{1/2}$.
\end{proof}

\begin{lemma}[Two-point bound]
\label{lem:twopoint}
Let $\cC$ be a set of laws of $(Z_1,b_1)$. If $\cC$ contains two feasible laws whose meaning distributions have
entropies differing by at least $\omega\ge0$ and whose observation laws are within total variation distance
$\tfrac12$, then $\Rstar(\cC)\ge\omega^2/16$.
\end{lemma}

\begin{proof}
For an estimator $\hH$ let $\cE_i:=\{|\hH-H^{(i)}|\ge\omega/2\}$, $i=0,1$, where $H^{(i)}$ is the entropy under
the $i$th law. Then $\cE_0^c\subseteq\cE_1$ and
$P^{(0)}(\cE_0)+P^{(1)}(\cE_1)\ge P^{(0)}(\cE_0)+P^{(1)}(\cE_0^c)\ge1-\TV\ge\tfrac12$, the auxiliary randomness of
the estimator being the same under both laws. One of the two probabilities is at least $\tfrac14$, and by Markov's
inequality the corresponding risk is at least $(\omega/2)^2/4$.
\end{proof}

\subsection{Proof of \texorpdfstring{\cref{thm:curve}}{Theorem 4}}

Let $r:=\max\{5,\lfloor1/\kappa\rfloor+1\}$ and $D_0:=\max\{r+2,\lceil(r+4)/\kappa\rceil\}$, and let $C_I'$, $n_I'$
and $\varsigma_0'$ be the constants of \cref{prop:curve-info} for $(q_0,r,D_0)$; they depend only on $(q_0,\kappa)$,
and we may replace $C_I'$ by $\max\{C_I',1\}$. Let
\[
  c_1:=(8C_I')^{-1/2}\le1,\qquad \eps:=\min\big\{a^3\eps_0,\ c_1N_5^{-1/2}\big\}\in(0,a^3\eps_0].
\]
Then $C_I'N_5\,\eps^2\le C_I'c_1^2=\tfrac18$. On the window $\delta\le n^{-\kappa}$: $\delta^3\eps^2\le\delta^3\le
n^{-3\kappa}$; $\delta^5/n\le n^{-1}$; $n\delta^r\le n^{1-\kappa r}$ with a negative exponent, because
$r>1/\kappa$; $n^{r+3}\delta^{D_0+1}(\log n)^{2(D_0-r)}\le n^{r+3-\kappa(D_0+1)}(\log n)^{2D_0}$ with exponent at most
$-1-\kappa<-1$, because $\kappa D_0\ge r+4$; the last term decays faster than every power of $n$; and
$\sqrt\delta\log n\le n^{-\kappa/2}\log n\to0$. None of these bounds involves $a$, $\eps$, $q$ or $\Delta$. Hence
there is $n_C'\ge n_I'$, depending only on $(q_0,\kappa)$, such that for $n\ge n_C'$ we have $\delta\le1$,
$\sqrt\delta\log n\le\varsigma_0'$ and the five later terms, multiplied by $C_I'$, sum to at most $\tfrac18$.
\Cref{prop:curve-info} then gives $\sup_{u\in[1,2]}\cI_{a,\eps}(u)\le\tfrac14$.

For $n\ge n_I'$ condition \eqref{eq:condA} of \cref{prop:info} holds, so
$\Delta\le\Delta_0=q_0/(8\max\{1,\Mhi\})$, $|\Delta M_a|\le q_0/8$ and the verdict probabilities lie in
$[q-q_0/8,q+q_0/8]\subset(0,1)$; every $Q^{\mathrm{cur},a}_{\eps,u}$ is feasible. Since $\pi^{(a)}(u)>0$, every
$\PA{u}$ is a positive distribution on a finite set, and $\PA{u}(A)$ is a polynomial in $\pi^{(a)}(u)$, hence
continuously differentiable in $u$. \Cref{lem:hellinger} gives $\TV(\PA{1},\PA{2})\le\tfrac12(\tfrac14)^{1/2}=\tfrac14$.
The laws $Q^{\mathrm{cur},a}_{\eps,1}$ and $Q^{\mathrm{cur},a}_{\eps,2}$ belong to $\cC$ and are feasible, their
meaning distributions are $\theta(1)$ and $\theta(2)$, and by \cref{lem:curve-path}(vi) their entropies differ by at
least $\omega:=\tfrac12\eps\log(1/\eps)$. \Cref{lem:twopoint} gives
\[
  \Rstar(\cC)\ \ge\ \frac{\omega^2}{16}=\frac{\eps^2\log^2(1/\eps)}{64}.
\]
Let $c_3:=\eps_0^2\log^2(1/\eps_0)/64$ and distinguish two cases.
\begin{itemize}
  \item $\eps=a^3\eps_0$: then $\log(1/\eps)=\log(1/\eps_0)+3\log(1/a)\ge\log(1/\eps_0)>0$, so
        $\Rstar(\cC)\ge a^6c_3$.
  \item $\eps=c_1N_5^{-1/2}<a^3\eps_0$: then $\log(1/\eps)=\tfrac12\log N_5+\log(1/c_1)\ge\tfrac12\log N_5$ and
        $\log(1/\eps)>\log(1/(a^3\eps_0))\ge\log400$. If $N_5\ge e^2$, then
        $\log(e+N_5)\le\log N_5+1\le\tfrac32\log N_5$ and $\log(1/\eps)\ge\tfrac12\log N_5\ge\tfrac13\log(e+N_5)$; if
        $N_5<e^2$, then $\log(e+N_5)<\log(e+e^2)<2.4<3\log400$. In both cases
        $\log(1/\eps)\ge\tfrac13\log(e+N_5)>0$, hence
        \[
          \Rstar(\cC)\ \ge\ \frac{c_1^2}{64\,N_5}\cdot\frac{\log^2(e+N_5)}9=\frac{c_1^2}{576}\cdot\frac{\log^2(e+N_5)}{N_5}
          \ \ge\ \frac{c_1^2}{576}\,\psi(N_5).
        \]
\end{itemize}
Let $c^\circ:=\min\{c_3,c_1^2/576\}$, which depends only on $(q_0,\kappa)$. In both cases
$\Rstar(\cC)\ge c^\circ\min\{a^6,\psi(N_5)\}$. \qed

\section{The lower bound near a vertex}
\label{app:vertex}

\subsection{The path}

\paragraph{The vertex path.}
Let $B>0$ and $b_0:=\min\{B,\tfrac12\}$. For $s\in(0,b_0/4]$ and $u\in[1,2]$ let
\begin{gather*}
  \lambda(u):=\tfrac u4,\qquad\gamma(u):=1-\lambda(u)\big(1-\lambda(u)\big),\qquad R(u):=\sqrt{1-4\gamma(u)s},\qquad
  \sigma(u):=\frac{2s}{1+R(u)},\\
  \theta(u):=\big(1-\sigma(u),\ \lambda(u)\sigma(u),\ (1-\lambda(u))\sigma(u)\big),\qquad e_3(u):=e_3(\theta(u)),\\
  \mu_2(u):=\tfrac12b_0^2-3\big(e_3(u)-e_3(1)\big),\qquad
  w(u):=\Big(\frac{\mu_2(u)}{2b_0^2},\ 1-\frac{\mu_2(u)}{b_0^2},\ \frac{\mu_2(u)}{2b_0^2}\Big).
\end{gather*}
Let $Q_{s,u}$ be the law of $(Z_1,b_1)$ under which $Z_1\sim\theta(u)$ and $b_1$ is independent of $Z_1$ with values
$\nu:=(-b_0,0,b_0)$ and probabilities $w(u)$. Let $\PA{u}$ be the law of the verdicts under $Q_{s,u}$ and
$\cI_s(u):=\sum_A\PA{u}(A)\big(\partial_u\log\PA{u}(A)\big)^2$.

Along this path the rare mass $\sigma\in(s,1.18s)$ is split in the proportion $\lambda:(1-\lambda)$ between meanings
$2$ and $3$, with $\lambda$ moving from $\tfrac14$ to $\tfrac12$; $\sigma$ is adjusted, with a derivative of order
$s^2$, so that $e_2(\theta(u))=s$ stays fixed, that is, $P_2=1-2s$; and the second moment $\mu_2$ of the propensity
moves so that the wedge moment stays fixed.

\paragraph{Augmented types.}
A type is a pair $(c,j)$ of a meaning $c\in[3]$ and an atom index $j\in[3]$, so $K=9$;
$\pi_{(c,j)}(u):=\theta_c(u)w_j(u)$ and $M[(c,j),(c',j')]:=\ind\{c=c'\}+\nu_j+\nu_{j'}$, a symmetric kernel with
$|M|\le1+2b_0\le2$. A prime denotes the derivative in $u$, and $h_2(x):=-x\log x-(1-x)\log(1-x)$, so
$h_2'(x)=\log\frac{1-x}x$.

\begin{lemma}[Properties of the vertex path]
\label{lem:vertex-path}
Let $b_0\in(0,\tfrac12]$ and $s\in(0,b_0/4]$, so that $s\le\tfrac18$, and let $u$ range over $(\tfrac12,\tfrac52)$.
\begin{enumerate}
  \item[(i)] $\lambda\in(\tfrac18,\tfrac58)$, $\gamma\in[\tfrac34,1)$, $R\in(\tfrac1{\sqrt2},1)$,
        $\gamma\sigma^2-\sigma+s=0$ and $s<\sigma<1.18s<0.15$. Further $\theta(u)\in\Simplex$ with positive
        components, $e_2(\theta(u))=s$, $P_2(\theta(u))=1-2s$ and $\max_c\theta_c(u)=\theta_1(u)>1-1.18s$.
  \item[(ii)] $\sigma'=\gamma'\sigma^2/R$ and $|\sigma'|\le0.37s^2$; on $[1,2]$, $\sigma'\le0$ and
        $|\sigma'|\le0.486\,(1-\tfrac u2)\,s^2$. Moreover $e_3=(1-\sigma)(s-\sigma+\sigma^2)$, $0<e_3<0.35s^2$ and
        $|e_3'|\le0.42s^2$.
  \item[(iii)] $w(u)$ is a probability vector with $w_j(u)\ge0.21$, $\sum_jw_j\nu_j=0$ and
        $\sum_jw_j\nu_j^2=\mu_2(u)$. Further $|\mu_2'|\le1.26s^2$, $\|w'\|_1\le0.16$ and $|w_j'|/w_j\le0.19$.
  \item[(iv)] The edge and wedge moments do not depend on $u$: $\homd(\text{edge};\pi(u),M)=1-2s$ and
        $\homd(\text{wedge};\pi(u),M)=1-3s+3e_3(1)+\tfrac12b_0^2$.
  \item[(v)] $u\mapsto\pi(u)$ is real analytic on $(\tfrac12,\tfrac52)$, $\pi_a(u)>0$, $\|\pi'(u)\|_1\le1$ and
        $\max_a|\pi_a'(u)|/\pi_a(u)\le3$.
  \item[(vi)] For every simple graph $G$,
        $\big|\partial_u\homd(G;\pi(u),M)\big|\le(\tfrac52)^{e(G)}\,\big(2v(G)+1.4\,e(G)\big)\,s^2$.
  \item[(vii)] $H(\theta(2))-H(\theta(1))\ge s/12$.
\end{enumerate}
\end{lemma}

\begin{proof}
(i) $\lambda=u/4\in(\tfrac18,\tfrac58)$. On this interval $\lambda(1-\lambda)$ takes values in $(\tfrac7{64},\tfrac14]$,
so $\gamma\in[\tfrac34,\tfrac{57}{64})\subset[\tfrac34,1)$. Since $0<4\gamma s<4\cdot\tfrac18=\tfrac12$,
$R\in(\tfrac1{\sqrt2},1)$ and $\sigma=2s/(1+R)\in\big(s,\ 2s/(1+\tfrac1{\sqrt2})\big)$; as
$2/(1+\tfrac1{\sqrt2})=4-2\sqrt2<1.1716$, $s<\sigma<1.18s\le0.1475$. From $(1-R)(1+R)=4\gamma s$,
$\sigma=(1-R)/(2\gamma)$, hence
\[
  \gamma\sigma^2-\sigma+s=\frac{(1-R)^2}{4\gamma}-\frac{1-R}{2\gamma}+s=-\frac{(1-R)(1+R)}{4\gamma}+s=0.
\]
The three components are positive with sum $1$. Next
$e_2=\theta_1(\theta_2+\theta_3)+\theta_2\theta_3=(1-\sigma)\sigma+\lambda(1-\lambda)\sigma^2=\sigma-\gamma\sigma^2=s$
and $P_2=(\sum_c\theta_c)^2-2e_2=1-2s$. Finally $\theta_1=1-\sigma>0.85>\sigma\ge\max\{\theta_2,\theta_3\}$.

(ii) Differentiating $\gamma\sigma^2-\sigma+s=0$ gives $\gamma'\sigma^2+(2\gamma\sigma-1)\sigma'=0$, and
$1-2\gamma\sigma=R$, so $\sigma'=\gamma'\sigma^2/R$. Here $\gamma'=-(1-2\lambda)\lambda'=-\tfrac14(1-2\lambda)$; on
$(\tfrac12,\tfrac52)$, $1-2\lambda\in(-\tfrac14,\tfrac34)$ and $|\gamma'|<\tfrac3{16}$, so
\[
  |\sigma'|\le\tfrac3{16}\,(4-2\sqrt2)^2\,\sqrt2\,s^2=\tfrac3{16}\,(24\sqrt2-32)\,s^2<0.364\,s^2\le0.37s^2.
\]
On $[1,2]$, $1-2\lambda=1-\tfrac u2\in[0,\tfrac12]$, so $\sigma'=-(1-\tfrac u2)\sigma^2/(4R)\le0$ and
$|\sigma'|\le\tfrac14(24\sqrt2-32)(1-\tfrac u2)s^2\le0.486\,(1-\tfrac u2)\,s^2$.

Since $\theta_2\theta_3=e_2-\theta_1(\theta_2+\theta_3)=s-(1-\sigma)\sigma$, $e_3=(1-\sigma)(s-\sigma+\sigma^2)$.
Clearly $e_3>0$, and by the inequality of arithmetic and geometric means
$e_3\le\theta_1(\theta_2+\theta_3)^2/4<\sigma^2/4<0.3481s^2$. For fixed $s$, $e_3$ depends on $u$ only through
$\sigma$, and
\[
  \frac{\dd e_3}{\dd\sigma}=-(s-\sigma+\sigma^2)+(1-\sigma)(2\sigma-1)=-1-s+4\sigma-3\sigma^2 .
\]
For $\sigma\in(0,0.1475]$, $0<4\sigma-3\sigma^2<0.6$, so $-1-s<\dd e_3/\dd\sigma<-0.4$,
$|\dd e_3/\dd\sigma|<1+s\le\tfrac98$ and $|e_3'|\le\tfrac98\cdot0.364s^2<0.41s^2\le0.42s^2$.

(iii) Both $e_3(u)$ and $e_3(1)$ lie in $(0,0.3481s^2)$, so
$3|e_3(u)-e_3(1)|<1.05s^2\le1.05\,b_0^2/16<0.066\,b_0^2$ and $\mu_2(u)/b_0^2\in(0.434,0.566)$. Hence
$w_1=w_3=\mu_2/(2b_0^2)\in(0.217,0.283)$ and $w_2=1-\mu_2/b_0^2\in(0.434,0.566)$, with sum $1$. Also
$\sum_jw_j\nu_j=-b_0w_1+b_0w_3=0$ and $\sum_jw_j\nu_j^2=b_0^2(w_1+w_3)=\mu_2$. Since $\mu_2'=-3e_3'$,
$|\mu_2'|\le1.26s^2$; $w'=(\mu_2'/b_0^2)(\tfrac12,-1,\tfrac12)$, so
$\|w'\|_1=2|\mu_2'|/b_0^2\le2.52\,s^2/b_0^2\le2.52/16<0.16$;
$|w_1'|/w_1=|w_3'|/w_3=|\mu_2'|/\mu_2\le1.26s^2/(0.434\,b_0^2)\le1.26/(16\cdot0.434)<0.19$ and
$|w_2'|/w_2\le(1.26/16)/0.434<0.19$.

(iv) Under $Q_{s,u}$ the propensities are i.i.d., have mean zero by (iii) and are independent of the meanings, so
\cref{lem:closed} applies and its $F_G$ equals $\homd(G;\pi(u),M)$. The edge: $F=P_2=1-2s$. The wedge:
$F=P_3+\mu_2(u)$ with $P_3=1-3e_2+3e_3=1-3s+3e_3(u)$, so
$F=1-3s+3e_3(u)+\tfrac12b_0^2-3(e_3(u)-e_3(1))=1-3s+3e_3(1)+\tfrac12b_0^2$.

(v) On $(\tfrac12,\tfrac52)$, $1-4\gamma s>\tfrac12$, so $R$ is real analytic and so are $\sigma$, $\theta$, $e_3$,
$\mu_2$, $w$ and $\pi$; positivity follows from (i) and (iii). With $\lambda'=\tfrac14$,
\[
  \theta'=\big(-\sigma',\ \tfrac\sigma4+\lambda\sigma',\ -\tfrac\sigma4+(1-\lambda)\sigma'\big),\qquad
  \|\theta'\|_1\le\tfrac\sigma2+2|\sigma'|<0.59s+0.74s^2\le0.69s\le0.087,
\]
using $s\le\tfrac18$. Since $\pi'_{(c,j)}=\theta_c'w_j+\theta_cw_j'$,
$\|\pi'\|_1\le\|\theta'\|_1+\|w'\|_1\le0.087+0.16<1$. For the relative derivatives:
$|\theta_1'|/\theta_1\le0.37s^2/0.85<0.01$;
$\theta_2'/\theta_2=\tfrac1{4\lambda}+\tfrac{\sigma'}\sigma=\tfrac1u+\tfrac{\sigma'}\sigma$ with $u>\tfrac12$ and
$|\sigma'|/\sigma\le0.37s^2/s\le0.05$, so $|\theta_2'|/\theta_2\le2.05$; and
$\theta_3'/\theta_3=-\tfrac1{4(1-\lambda)}+\tfrac{\sigma'}\sigma$ with $4(1-\lambda)>\tfrac32$, so
$|\theta_3'|/\theta_3<0.72$. Hence $|\pi_a'|/\pi_a\le|\theta_c'|/\theta_c+|w_j'|/w_j\le2.05+0.19<3$.

(vi) Write $V:=V(G)$, $v:=v(G)$ and $e:=e(G)$ in this part, and let $k_x$ be the degree of the vertex $x$. Since
$\homd(G;\pi,M)$ is linear in the weight at each vertex and the kernel does not depend on $u$,
$\partial_u\homd(G;\pi(u),M)=\sum_{x\in V}\mathsf H_x$, where $\mathsf H_x$ is the sum obtained by replacing the
weight at $x$ by $\pi'$ and keeping $\pi$ at the other vertices. By the expression of $\theta'$ in (v),
\[
  \theta'=\sigma'\,(-1,\lambda,1-\lambda)+\tfrac\sigma4\,(0,1,-1),
\]
so $\mathsf H_x=\mathsf H^{(1)}_x+\mathsf H^{(2)}_x+\mathsf H^{(3)}_x$, the three terms corresponding to the weights
$\sigma'(-1,\lambda,1-\lambda)_c\,w_j$, $\tfrac\sigma4(\ind\{c=2\}-\ind\{c=3\})\,w_j$ and $\theta_c\,w_j'$ at $x$.

\emph{First term.} The weight vector has $\ell_1$ norm $2|\sigma'|$, the weights at the other vertices are
probability vectors and $|M|\le2$, so $|\mathsf H^{(1)}_x|\le2|\sigma'|\,2^e$.

\emph{Second term.} $\mathsf H^{(2)}_x=\tfrac\sigma4\,\E[\Psi(2)-\Psi(3)]$, where the expectation is over
$j_x\sim w$ and i.i.d.\ types from $\pi$ at the other vertices and $\Psi(c)$ is the product of the kernel over all
edges when the meaning at $x$ is set to $c$. The factors of edges not incident to $x$ do not involve this meaning.
On the event that every neighbor of $x$ has meaning $1$, the factor of an edge $xy$ is
$\ind\{c=1\}+\nu_{j_x}+\nu_{j_y}$, the same for $c=2$ and $c=3$, so $\Psi(2)=\Psi(3)$. The complementary event has
probability at most $k_x(\theta_2+\theta_3)=k_x\sigma$, and on it $|\Psi(2)-\Psi(3)|\le2\cdot2^e$. Hence
$|\mathsf H^{(2)}_x|\le\tfrac\sigma4\cdot2\cdot2^e\cdot k_x\sigma=\tfrac12k_x\sigma^2\,2^e$.

\emph{Third term.} $\mathsf H^{(3)}_x=\sum_jw_j'\,p_x(\nu_j)$, where
\[
  p_x(b):=\E\Big[\prod_{yy'\in E(G),\ x\notin\{y,y'\}}M[t_y,t_{y'}]\ \prod_{y\sim x}\big(\ind\{c_x=c_y\}+b+\nu_{j_y}\big)\Big],
\]
the expectation being over $c_x\sim\theta$ and the types $t_y=(c_y,j_y)$ of the other vertices. This is a
polynomial of degree $k_x$ in $b$, $p_x(b)=\sum_{i=0}^{k_x}\alpha_ib^i$. From
$w'=(\mu_2'/b_0^2)(\tfrac12,-1,\tfrac12)$: $\sum_jw_j'\nu_j^i$ is $\sum_jw_j'=0$ for $i=0$, vanishes for odd $i$ and
equals $\mu_2'\,b_0^{\,i-2}$ for even $i\ge2$. So
$\mathsf H^{(3)}_x=\mu_2'\sum_{i\ge2,\ i\text{ even}}\alpha_ib_0^{\,i-2}$, which is zero when $k_x\le1$. Inside the
expectation the coefficient of $b^i$ is the elementary symmetric polynomial of degree $k_x-i$ in the quantities
$\chi_y:=\ind\{c_x=c_y\}+\nu_{j_y}$, $y\sim x$, times the factors of the other edges, and $|\chi_y|\le1+b_0$; hence
$|\alpha_i|\le2^{e-k_x}\binom{k_x}i(1+b_0)^{k_x-i}$. Since $b_0\le\tfrac12$, $b_0^{\,i-2}\le1$ for $i\ge2$, and
\[
  |\mathsf H^{(3)}_x|\le|\mu_2'|\,2^{e-k_x}\sum_{i=0}^{k_x}\binom{k_x}i(1+b_0)^{k_x-i}
  =|\mu_2'|\,2^{e-k_x}(2+b_0)^{k_x}\le|\mu_2'|\,(\tfrac52)^e .
\]

\emph{Total.} By $\sum_xk_x=2e$, $\sigma^2<1.3924s^2$ and (ii), (iii),
\[
  \big|\partial_u\homd(G;\pi(u),M)\big|\le(\tfrac52)^e\big[2v|\sigma'|+e\sigma^2+v|\mu_2'|\big]
  \le(\tfrac52)^e\big[0.74v+1.3924e+1.26v\big]s^2\le(\tfrac52)^e(2v+1.4e)s^2 .
\]

(vii) Since
$H(\theta(u))=-(1-\sigma)\log(1-\sigma)-\lambda\sigma\log(\lambda\sigma)-(1-\lambda)\sigma\log((1-\lambda)\sigma)
=h_2(\sigma)+\sigma h_2(\lambda)$,
\[
  \frac{\dd}{\dd u}H(\theta(u))=\tfrac14\,\sigma\,h_2'(\lambda)+\sigma'\big(h_2'(\sigma)+h_2(\lambda)\big).
\]
On $[1,2]$, $\lambda\in[\tfrac14,\tfrac12]$, $h_2'(\lambda)\ge0$ and $\sigma>s$, so the integral of the first term is
at least $s\int_1^2h_2'(\tfrac u4)\tfrac14\,\dd u=s\big(h_2(\tfrac12)-h_2(\tfrac14)\big)
=s\big(\tfrac34\log3-\log2\big)>0.1308\,s$. For the second term: since $\sigma<\tfrac12$,
$0<h_2'(\sigma)<\log(1/\sigma)<\log(1/s)$ and $0<h_2(\lambda)\le\log2$, and by (ii)
$\int_1^2|\sigma'|\,\dd u\le0.486\,s^2\int_1^2(1-\tfrac u2)\,\dd u=0.1215\,s^2$, so its integral is at least
$-0.1215\,s^2\log(2/s)$. The function $s\log(2/s)$ increases on $(0,2/e)$ and is at most $\tfrac18\log16<0.3466$
for $s\le\tfrac18$. Therefore
\[
  H(\theta(2))-H(\theta(1))\ge s\,(0.1308-0.1215\cdot0.3466)>0.088\,s>\frac s{12}.\qedhere
\]
\end{proof}

\subsection{Information along the vertex path}

\begin{proposition}[Information bound near a vertex]
\label{prop:vertex-info}
Let $q_0\in(0,\tfrac12]$ and let $r\ge4$ and $D_0\ge r+2$ be integers. There are $C_I\ge1$, $n_I$ and
$\varsigma_0>0$, depending only on $(q_0,r,D_0)$, such that for all $B>0$, $s\in(0,b_0/4]$, $u\in[1,2]$,
$n\ge n_I$, $q\in[q_0,1-q_0]$ and $\Delta>0$ with $\delta\le1$ and $\sqrt\delta\log n\le\varsigma_0$,
\[
  \cI_s(u)\le C_I\Big[N_4s^4+\delta^3s^4+\frac{\delta^5}{n}+n\delta^r
  +n^{r+3}\delta^{D_0+1}(\log n)^{2(D_0-r)}+n^{4D_0+1}e^{-q_0^2\log^2n/36}\Big].
\]
\end{proposition}

\begin{proof}
Apply \cref{prop:info} with $K:=9$, the kernel $M$ above, $\Mhi:=2$, $[t_-,t_+]:=[1,2]$,
$\pi_u:=\theta(u)\otimes w(u)$, $v_*:=4$, $\etree:=\euni:=s^2$ and
$L:=\Lambda_r:=(\tfrac52)^{\binom r2}\big(2r+1.4\binom r2\big)$. We check its hypotheses.
\begin{itemize}
  \item \emph{Model.} Under $Q_{s,u}$ the augmented types of the answers are i.i.d.\ from $\pi_u$ and the verdict
        probabilities are $q+\Delta M[\cdot,\cdot]$; this is the model of \cref{prop:info}, with the same law and
        Fisher information. Also $\max|M|=1+2b_0\le2=\Mhi$.
  \item \emph{Regularity of the path.} It is real analytic and positive on the neighborhood $(\tfrac12,\tfrac52)$
        of $[1,2]$, $\|\pi_u'\|_1\le1\le L$ and $\max_a|\pi'_{u,a}|/\pi_{u,a}\le3\le L$, by
        \cref{lem:vertex-path}(v); for $r\ge4$, $\Lambda_r\ge(\tfrac52)^6\cdot16.4>3$.
  \item \emph{Trees on at most $v_*-1=3$ vertices.} These are the single vertex, the edge and the wedge. The single
        vertex has $\homd=\sum_a\pi_a=1$, and the edge and wedge moments do not depend on $u$, by
        \cref{lem:vertex-path}(iv).
  \item \emph{Trees whose number of vertices lies between $4$ and $r$ and connected unicyclic graphs on at most $r$
        vertices.} They have at most $r$ vertices and at most $\binom r2$ edges, so by \cref{lem:vertex-path}(vi)
        $|\partial_u\homd|\le(\tfrac52)^{\binom r2}(2r+1.4\binom r2)s^2=L\,s^2$.
  \item $0\le\etree\le\euni=s^2\le\tfrac1{64}\le1$ and $L\ge1$.
\end{itemize}
\Cref{prop:info} gives $C_I$, $n_I$ and $\varsigma_0$ depending only on
$(K,\Mhi,L,q_0,r,D_0)=(9,2,\Lambda_r,q_0,r,D_0)$, that is, only on $(q_0,r,D_0)$, for which the stated inequality
holds, since $N_{v_*}\etree^2=N_4s^4$ and $\delta^3\euni^2=\delta^3s^4$. These constants do not depend on $B$, $b_0$,
$s$ or $u$: $b_0$ and $s$ enter through the kernel, the type law $\pi_u=\theta(u)\otimes w(u)$, whose second factor
involves $\mu_2(u)/b_0^2$, and the scales $\etree$ and $\euni$, whereas the constants of \cref{prop:info} involve only
the bound on the kernel, the two bounds on the derivative of the type law and the coefficient $L$ of the
graph-moment derivatives. The bound $\Mhi=2$ serves every $b_0\le\tfrac12$, and the three others hold uniformly in
$b_0\in(0,\tfrac12]$ and $s\in(0,b_0/4]$ by \cref{lem:vertex-path}(v) and (vi). Replace $C_I$ by $\max\{C_I,1\}$.
\end{proof}

\subsection{Proof of \texorpdfstring{\cref{thm:vertex}}{Theorem 5}}

Let $r:=\max\{4,\lfloor1/\kappa\rfloor+1\}$ and $D_0:=\max\{r+2,\lceil(r+4)/\kappa\rceil\}$, and let $C_I\ge1$,
$n_I$ and $\varsigma_0$ be the constants of \cref{prop:vertex-info} for $(q_0,r,D_0)$; they depend only on
$(q_0,\kappa)$. Let $c_2:=(8C_I)^{-1/4}\le1$ and
\[
  s:=\min\big\{\bar s,\ c_2N_4^{-1/4}\big\}\in(0,\bar s\,]\subseteq(0,b_0/4].
\]
Then $C_IN_4s^4\le C_Ic_2^4=\tfrac18$. On the window $\delta\le n^{-\kappa}$, using $s\le1$:
$\delta^3s^4\le n^{-3\kappa}$; $\delta^5/n\le n^{-1}$; $n\delta^r\le n^{1-\kappa r}$ with a negative exponent, as
$r>1/\kappa$; $n^{r+3}\delta^{D_0+1}(\log n)^{2(D_0-r)}\le n^{r+3-\kappa(D_0+1)}(\log n)^{2D_0}$ with exponent below
$-1$, as $\kappa(D_0+1)>r+4$; the last term decays faster than every power of $n$; and
$\sqrt\delta\log n\le n^{-\kappa/2}\log n\to0$. None of these bounds involves $s$, $b_0$, $q$ or $\Delta$, so there
is $n_V\ge n_I$, depending only on $(q_0,\kappa)$, such that for $n\ge n_V$ we have $\delta\le1$,
$\sqrt\delta\log n\le\varsigma_0$ and the five later terms, multiplied by $C_I$, sum to at most $\tfrac18$. Hence
$\sup_{u\in[1,2]}\cI_s(u)\le\tfrac14$.

For $n\ge n_I$, condition \eqref{eq:condA} gives $\Delta\le q_0/16$, so the verdict probabilities $q+\Delta M$ lie
in $[q-q_0/8,q+q_0/8]\subset(0,1)$ and every $Q_{s,u}$ is feasible. Since $\pi_u>0$, every $\PA{u}$ is a positive
distribution on a finite set and $\PA{u}(A)$ is a polynomial in $\pi_u$, continuously differentiable in $u$.
\Cref{lem:hellinger} gives $\TV(\PA{1},\PA{2})\le\tfrac12(\tfrac14)^{1/2}=\tfrac14$. The laws $Q_{s,1}$ and $Q_{s,2}$
are feasible members of $\cC$, because $s\le\bar s$, and the entropies of their meaning distributions differ by at
least $\omega:=s/12$ by \cref{lem:vertex-path}(vii). \Cref{lem:twopoint} gives
\[
  \Rstar(\cC)\ \ge\ \frac{\omega^2}{16}=\frac{s^2}{2304}.
\]
If $s=\bar s$ the right side is $\bar s^{\,2}/2304$; otherwise $s^2=c_2^2N_4^{-1/2}$ and the right side is
$c_2^2N_4^{-1/2}/2304$. As $c_2\le1$, in both cases $\Rstar(\cC)\ge c_V\min\{\bar s^{\,2},N_4^{-1/2}\}$ with
$c_V:=c_2^2/2304$, which depends only on $(q_0,\kappa)$. \qed

\subsection{Vertex neighborhoods and the proof of \texorpdfstring{\cref{cor:separated}}{Corollary 6}}

For a set $\Theta\subseteq\Simplex$ write $\cPB(\Theta)$ for the laws in $\cPB$ whose meaning distribution lies in
$\Theta$, so that $\Rstar(\Theta)=\Rstar(\cPB(\Theta))$. For $s\in(0,b_0/4]$ and $u\in\{1,2\}$, $Q_{s,u}\in\cPB$:
$|b_1|\le b_0\le B$, and $b_1$ is independent of $Z_1$ with mean zero by \cref{lem:vertex-path}(iii), so
$\E[b_1\mid Z_1]=0$. These laws are feasible for $n\ge n_V$, by the proof of \cref{thm:vertex}.

\begin{corollary}[Neighborhoods of a vertex]
\label{cor:vertex-nbhd}
Let $B>0$, $q_0\in(0,\tfrac12]$, $\kappa\in(0,1)$, $q\in[q_0,1-q_0]$ and $n\Delta^2\le n^{-\kappa}$, with $c_V$ and
$n_V$ as in \cref{thm:vertex}. For $\varrho\in(0,1]$ let $\cV_\varrho:=\{\theta\in\Simplex:\max_c\theta_c\ge1-\varrho\}$
and $\bar s:=\min\{b_0/4,\ 5\varrho/6\}$. Then $\Rstar(\cV_\varrho)\ge c_V\min\{\bar s^{\,2},N_4^{-1/2}\}$ for
$n\ge n_V$.
\end{corollary}

\begin{proof}
For $s\le\bar s\le5\varrho/6$, \cref{lem:vertex-path}(i) gives
$\max_c\theta_c(u)>1-1.18s\ge1-1.18\cdot\tfrac56\varrho>1-\varrho$, so $Q_{s,u}\in\cPB(\cV_\varrho)$. Apply
\cref{thm:vertex} with $\cC:=\cPB(\cV_\varrho)$.
\end{proof}

\begin{proof}[Proof of \cref{cor:separated}]
Let $\bar s_\rho:=\min\{b_0/4,\ (1-3\rho)/6\}$.

\emph{Lower bound.} For $s\le\bar s_\rho\le(1-3\rho)/6$, $P_2(\theta(u))=1-2s\ge\tfrac23+\rho$, so
$Q_{s,u}\in\cPB(\Simplex(\rho))$, and \cref{thm:vertex} with $\cC:=\cPB(\Simplex(\rho))$ gives
$\Rstar(\Simplex(\rho))\ge c_V\min\{\bar s_\rho^{\,2},N_4^{-1/2}\}$ for $n\ge n_V$.

\emph{Upper bound.} For $n\ge\lceil((1+2B)/q_0)^2\rceil$ and $n\Delta^2\le1$, $(1+2B)\Delta\le q_0$, so \RR{} holds
and every law in $\cPB$ is feasible; $n\ge10$; and $m_4=N_4$ because $\delta\le1$. For $\theta\in\Simplex(\rho)$,
$d\ge\rho$ and $m_\theta\ge d^2m_4\ge\rho^2N_4$. The estimator $\hH$ depends only on $(A,n,q,\Delta)$, and
\cref{thm:upper-full}(ii) gives, for every law in $\cPB(\Simplex(\rho))$,
\[
  \E(\hH-H(\theta))^2\le\min\{(\log3)^2,C_E^2\sqrt{K_B/m_\theta}\}
  \le\min\Big\{(\log3)^2,\frac{C_E^2\sqrt{K_B}}{\rho\sqrt{N_4}}\Big\}.
\]

\emph{Same order.} Since $\bar s_\rho\le1$, the lower bound is at least
$c_V\bar s_\rho^{\,2}\min\{1,N_4^{-1/2}\}$, and the upper bound is at most
$\max\{(\log3)^2,C_E^2\sqrt{K_B}/\rho\}\min\{1,N_4^{-1/2}\}$. If $N_4\to\infty$ the upper bound tends to zero; if
$N_4\le\bar N$ along a subsequence, the lower bound is at least $c_V\min\{\bar s_\rho^{\,2},\bar N^{-1/2}\}>0$. For
$\Delta=n^{-\beta}$, $\delta=n^{1-2\beta}\le n^{-\kappa}$ holds with $\kappa:=\min\{2\beta-1,\tfrac12\}$ and
$N_4=n\delta^3=n^{4-6\beta}$: for $\beta<\tfrac23$, $N_4\to\infty$ and $\min\{1,N_4^{-1/2}\}=n^{-(2-3\beta)}$; for
$\beta\ge\tfrac23$, $N_4\le1$.
\end{proof}

\section{Proof of \texorpdfstring{\cref{thm:main}}{Theorem 1}}
\label{app:main}

Let $n\ge n_0:=\max\{n_W',n_V\}$ with $n_W':=\max\{n_C',10,\lceil((1+2B)/q_0)^2\rceil\}$, $q\in[q_0,1-q_0]$ and
$n\Delta^2\le n^{-\kappa}$. Then $\delta\le1$ and $\Delta\le n^{-1/2}$, and $n\ge\lceil((1+2B)/q_0)^2\rceil$ gives
$(1+2B)\Delta\le q_0$; hence \RR{} holds, every law in $\cPB$ is feasible, $m_4=N_4$ and $m_5=N_5$.

\emph{Upper bound.} The estimator $\hH$ depends only on $(A,n,q,\Delta)$ and $n\ge10$, so \cref{thm:upper-full}(iv)
applies to every law in $\cPB$ and $\Rstar\le\Ccur\psi(N_5)+\Cvert\min\{1,N_4^{-1/2}\}$.

\emph{Lower bound from the curve.} With $a=\min\{1,\tfrac{5B}3\}\in(0,1]$, every $Q^{\mathrm{cur},a}_{\eps,u}$,
$\eps\in(0,a^3\eps_0]$, $u\in\{1,2\}$, belongs to $\cPB$: $|b_1|\le\tfrac{3a}5\le B$, and $b_1$ is independent of
$Z_1$ with mean zero by \cref{lem:curve-path}(ii), so $\E[b_1\mid Z_1]=0$. Since $n\ge n_W'\ge n_C'$,
\cref{thm:curve} with $\cC:=\cPB$ gives $\Rstar\ge c^\circ\min\{a^6,\psi(N_5)\}$.

\emph{Lower bound from the vertex.} Since $B>0$ and $n\ge n_V$, \cref{cor:vertex-nbhd} with $\varrho=1$, for which
$\cV_1=\Simplex$ and $\bar s=\min\{b_0/4,\tfrac56\}=b_0/4$, gives $\Rstar\ge c_V\min\{b_0^2/16,N_4^{-1/2}\}$.

\emph{Assembly.} The larger of the two lower bounds is at least their average, which is the lower bound of the
theorem. Moreover $\min\{a^6,\psi(N_5)\}\ge a^6\psi(N_5)$ and
$\min\{b_0^2/16,N_4^{-1/2}\}\ge\tfrac{b_0^2}{16}\min\{1,N_4^{-1/2}\}$, because $a^6\le1$, $\psi\le1$ and
$b_0^2/16\le1$; so
\[
  \Rstar\ \ge\ c_*(q_0,\kappa,B)\Big[\psi(N_5)+\min\{1,N_4^{-1/2}\}\Big],\qquad
  c_*(q_0,\kappa,B):=\tfrac12\min\Big\{c^\circ a^6,\ \frac{c_V\,b_0^2}{16}\Big\}.
\]
The constants $c^\circ$ and $c_V$ depend only on $(q_0,\kappa)$, $a$ and $b_0$ only on $B$, and $\Ccur$ and $\Cvert$
only on $B$. Since $\log(e+x)\ge1$ and $\psi(x)=\min\{1,x^{-1}\log^2(e+x)\}$, both sides differ from
$\min\{1,N_4^{-1/2}\}+\min\{1,N_5^{-1}\log^2(e+N_5)\}$ by constant factors only.

\emph{Consequence (i).} If $N_5\to\infty$, then $N_4=N_5/\delta\ge N_5\to\infty$ and the upper bound tends to zero.
If $N_5$ does not tend to infinity, then $N_5\le\bar N$ along a subsequence, and since $\psi$ is nonincreasing, as
shown in the proof of \cref{lem:jensen}, $\Rstar\ge c_*(q_0,\kappa,B)\,\psi(\bar N)>0$ along it.

\emph{Consequence (ii).} The condition $n\Delta^2\le n^{-1/5}$ is $n\delta^5\le1$, that is,
$N_5^2=n^2\delta^8\le n\delta^3=N_4$; then $N_4^{-1/2}\le N_5^{-1}$ and
$\min\{1,N_4^{-1/2}\}\le\min\{1,N_5^{-1}\}\le\psi(N_5)$. The upper bound is at most $(\Ccur+\Cvert)\psi(N_5)$, and
the lower bound is the one from the curve.

\emph{Consequence (iii).} For $\Delta=n^{-\beta}$, $\delta=n^{1-2\beta}$ and the window condition holds with
$\kappa:=\min\{2\beta-1,\tfrac12\}$; $N_4=n^{4-6\beta}$ and $N_5=n^{5-8\beta}$. For $x\ge1$,
$1\le\log(e+x)\le2+\log x$.
\begin{itemize}
  \item $\tfrac12<\beta<\tfrac35$: $\min\{1,N_4^{-1/2}\}=n^{-(2-3\beta)}$, while
        $\psi(N_5)\le n^{-(5-8\beta)}(2+\log n)^2=n^{-(2-3\beta)}\cdot n^{-(3-5\beta)}(2+\log n)^2$, and the last
        factor is bounded in $n$ by a constant depending on $\beta$. So $\Rstar\asymp n^{-(2-3\beta)}$.
  \item $\beta=\tfrac35$: $N_4^{-1/2}=n^{-1/5}$ and $N_5=n^{1/5}$, and for large $n$,
        $\psi(N_5)=n^{-1/5}\log^2(e+n^{1/5})\asymp n^{-1/5}\log^2n$, which is at least $N_4^{-1/2}$.
  \item $\tfrac35<\beta<\tfrac58$: $n\delta^5=n^{6-10\beta}\le1$, so $\min\{1,N_4^{-1/2}\}\le\psi(N_5)$ as in (ii),
        and for large $n$, $\psi(N_5)=n^{-(5-8\beta)}\log^2(e+n^{5-8\beta})\asymp n^{-(5-8\beta)}\log^2n$.
  \item $\beta\ge\tfrac58$: $N_5\le1$, so $\psi(N_5)\ge\psi(1)$ and the lower bound is a positive constant, while
        the upper bound is at most $\Ccur+\Cvert$.
\end{itemize}
In each case the thresholds in $n$ and the constants depend on $(q_0,B,\beta)$. \qed

\begin{corollary}[Consistency without a window]
\label{cor:consistency}
Let $B>0$ and $q_0\in(0,\tfrac12]$. Along any sequence of $(n,q,\Delta)$ with $n\to\infty$, $q\in[q_0,1-q_0]$ and
\RR, $\Rstar\to0$ if and only if $N_5\to\infty$.
\end{corollary}

\begin{proof}
Let $N_5\to\infty$. If $\delta\le1$ then $N_4=N_5/\delta\ge N_5$, and if $\delta>1$ then $N_4=n\delta^3>n$; hence
$m_4\ge\min\{n,N_5\}=m_5\to\infty$. By \cref{thm:upper-full}(iv), which needs only $n\ge10$ and \RR,
$\Rstar\le\Ccur\psi(m_5)+\Cvert\min\{1,m_4^{-1/2}\}\to0$, because $\psi(x)\to0$ as $x\to\infty$.

Conversely, suppose that $N_5\le\bar N$ along a subsequence, where $\bar N\ge1$. Along this subsequence,
$\delta=(N_5/n)^{1/4}\le(\bar N/n)^{1/4}\le n^{-1/5}$ as soon as $n\ge\bar N^5$, so the window condition holds
with $\kappa=\tfrac15$. As in the proof of \cref{thm:main}, every $Q^{\mathrm{cur},a}_{\eps,u}$ belongs to $\cPB$,
and \cref{thm:curve} with $\cC:=\cPB$ and this $\kappa$ gives, for the large $n$ of the subsequence,
$\Rstar\ge c^\circ\min\{a^6,\psi(N_5)\}\ge c^\circ\min\{a^6,\psi(\bar N)\}>0$, since $\psi$ is nonincreasing.
\end{proof}

\section{Propensity independent of the meaning}
\label{app:independent}

For $B\ge0$ let $\cPperp$ be the set of laws in $\cPB$ under which $b_1$ is independent of $Z_1$; then
$\E[b_1\mid Z_1]=0$ reduces to $\E b_1=0$. For a real number $\bmu$ let $\cPperp(\bmu)$ be the set of laws in
$\cPperp$ with $\E b_1^3=\bmu$, so that $\cPperp(\bmu)\subseteq\cPperp\subseteq\cPB$. An estimator for the class
$\cPperp(\bmu)$ may use the value $\bmu$.

\paragraph{The estimator $\hH^\star$.}
Let $n\ge8$ and let $X_{ij}$, $\hell_1$, $\hell_2$, $\hell_3$, $\hp$ and $\he_2$ be as in \cref{alg:estimator}. The
U-statistic of the star with three leaves is
\[
  \hFstar:=\frac{(n-4)!}{n!}\sum_{(i_1,i_2,i_3,i_4)\text{ distinct}}X_{i_1i_2}X_{i_1i_3}X_{i_1i_4}.
\]
Define
\[
  \hat\mu_2:=\frac{\hFstar-\hell_3-\bmu}{\hp},\qquad
  \he_3:=\min\Big\{\tfrac1{27},\max\Big\{0,\ \tfrac13\Big(\hell_2-\hat\mu_2-\tfrac12(3\hp-1)\Big)\Big\}\Big\},
\]
project $\hat e:=(\he_2,\he_3)$ onto $\cE$ as in the last step of \cref{alg:estimator} to obtain $\htheta$, and let
$\hH^{\star}:=H(\htheta)$. This estimator uses only tree statistics on at most four answers; it uses $A$, $n$, $q$,
$\Delta$ and $\bmu$, and not $B$. Write $\hD:=|e_2(\htheta)-e_2(\theta)|+|e_3(\htheta)-e_3(\theta)|$,
$\epsilon_\star:=|\hFstar-\Fstar|$, $\epsilon_k:=|\hell_k-\ell_k|$ and
$\epsilon_p:=|\hp-p|$. Let
\[
  K_T:=32\,C_4\bg^6+\tfrac{16}9\,C_3\bg^4+16(1+B^2)^2C_2\bg^2,\qquad C_T:=\max\big\{(\log3)^2,\ C_E^2\sqrt{K_T}\big\}.
\]

\begin{lemma}[The star moment]
\label{lem:star}
Let $\Fstar:=\E[g_{12}g_{13}g_{14}]$ be the moment of the star with center $1$ and leaves $2,3,4$. For every law in
$\cPB$,
\[
  \Fstar=P_4+3\,\E\big[\theta_{Z_1}b_1^2\big]+\mu_3 .
\]
Consequently $\Fstar-\ell_3=P_2\mu_2+\mu_3+3\Cov(\theta_{Z_1},b_1^2)$. For every law with
$\Cov(\theta_{Z_1},b_1^2)=0$, in particular for every law in $\cPperp$, $\Fstar=P_4+3P_2\mu_2+\mu_3$ and
$\Fstar-\ell_3=P_2\mu_2+\mu_3$. The lemma holds for any finite number of meanings.
\end{lemma}

\begin{proof}
Given $(Z_1,b_1)$, the three factors $g_{1a}=\ind\{Z_a=Z_1\}+b_1+b_a$, $a=2,3,4$, are functions of the pairs
$(Z_a,b_a)$, which are independent of one another and of $(Z_1,b_1)$. Hence the factors are conditionally
independent with conditional mean
\[
  \E[g_{1a}\mid Z_1,b_1]=\theta_{Z_1}+b_1+\E b_a=\theta_{Z_1}+b_1,
\]
because $\E b_a=\E\,\E[b_a\mid Z_a]=0$. Therefore
\[
  \Fstar=\E\big(\theta_{Z_1}+b_1\big)^3=\E\theta_{Z_1}^3+3\,\E\big[\theta_{Z_1}^2b_1\big]
  +3\,\E\big[\theta_{Z_1}b_1^2\big]+\E b_1^3 .
\]
Here $\E\theta_{Z_1}^3=\sum_c\theta_c\cdot\theta_c^3=P_4$,
$\E[\theta_{Z_1}^2b_1]=\E\big[\theta_{Z_1}^2\,\E[b_1\mid Z_1]\big]=0$ and $\E b_1^3=\mu_3$, which gives the first
formula. By \cref{lem:path}, $\ell_3=P_4+2P_2\mu_2$, and
$\E[\theta_{Z_1}b_1^2]=\Cov(\theta_{Z_1},b_1^2)+\E\theta_{Z_1}\cdot\E b_1^2=\Cov(\theta_{Z_1},b_1^2)+P_2\mu_2$;
subtracting gives the second formula. If the covariance vanishes, as it does when $b_1$ is independent of $Z_1$,
this is $\Fstar=P_4+3P_2\mu_2+\mu_3$ and $\Fstar-\ell_3=P_2\mu_2+\mu_3$. The number of meanings was not used.
\end{proof}

\begin{proof}[Proof of \cref{cor:independent}(a)]
Fix $\theta\in\Simplex$, a law in $\cPperp(\bmu)$ with meaning distribution $\theta$ and $(q,\Delta)$ satisfying
\RR{}.

\emph{Well-definedness.} $\hp\in[\tfrac13,1]$, so the division is defined; $\he_2\in[0,\tfrac13]$ and
$\he_3\in[0,\tfrac1{27}]$; the projection and $\hH^\star$ are well defined as in the proof of
\cref{prop:threshold}.

\emph{Inversion at the population level.} By \cref{lem:path}, $\ell_1=p$ and $\ell_2=P_3+\mu_2$; by
\cref{lem:star} and $\mu_3=\bmu$, $\Fstar-\ell_3-\bmu=p\,\mu_2$. The proof of \cref{lem:inv4} gives
$P_3=\tfrac12(3p-1)+3e_3$. Hence
\[
  \mu_2=\frac{\Fstar-\ell_3-\bmu}{p},\qquad e_3=\tfrac13\Big(\ell_2-\mu_2-\tfrac12(3p-1)\Big).
\]

\emph{Errors of the statistics.} $\hell_1$, $\hell_2$ and $\hell_3$ are the U-statistics of the paths on $2$, $3$
and $4$ vertices, and $\hFstar$ is the U-statistic $\hF_T$ of the star $T$ on $4$ vertices, the sum over distinct
$(i_1,i_2,i_3,i_4)$ being the sum over injections $V(T)\to[n]$. Since $n\ge8$, \cref{lem:var} gives
\[
  \E\epsilon_1^2\le\frac{C_2\bg^2}{m_2},\qquad\E\epsilon_2^2\le\frac{C_3\bg^4}{m_3},\qquad
  \E\epsilon_3^2\le\frac{C_4\bg^6}{m_4},\qquad\E\epsilon_\star^2\le\frac{C_4\bg^6}{m_4}.
\]
The sequence $m_v$ is nonincreasing in $v$, by Step 1 of the proof of \cref{prop:threshold}, so all four
denominators may be replaced by $m_4$. Clipping does not increase the distance to $p\in[\tfrac13,1]$, so
$\epsilon_p\le\epsilon_1$.

\emph{Error of $\hat\mu_2$.} Using $\Fstar-\ell_3-\bmu=p\mu_2$,
\[
  \hat\mu_2-\mu_2=\frac{(\hFstar-\Fstar)-(\hell_3-\ell_3)}{\hp}+p\mu_2\Big(\frac1{\hp}-\frac1p\Big)
  =\frac{(\hFstar-\Fstar)-(\hell_3-\ell_3)}{\hp}+\frac{\mu_2(p-\hp)}{\hp}.
\]
Since $\hp\ge\tfrac13$ and $0\le\mu_2\le B^2$,
$|\hat\mu_2-\mu_2|\le3\epsilon_\star+3\epsilon_3+3B^2\epsilon_p$.

\emph{Error of $\he_3$.} Let $\hat\zeta:=\tfrac13\big(\hell_2-\hat\mu_2-\tfrac12(3\hp-1)\big)$. By the inversion
at the population level,
\[
  3(\hat\zeta-e_3)=(\hell_2-\ell_2)-(\hat\mu_2-\mu_2)-\tfrac32(\hp-p),
\]
so $|\hat\zeta-e_3|\le\tfrac13\epsilon_2+\epsilon_\star+\epsilon_3+(B^2+\tfrac12)\epsilon_p$. Since $\he_3$ is
$\hat\zeta$ clipped to the interval $[0,\tfrac1{27}]$, which contains $e_3$, $|\he_3-e_3|\le|\hat\zeta-e_3|$.

\emph{Projection.} As in the proof of \cref{prop:threshold}, $\hD\le\epsilon_p+2|\he_3-e_3|$, hence
\[
  \hD\le2\epsilon_\star+2\epsilon_3+\tfrac23\epsilon_2+(2+2B^2)\epsilon_1 .
\]
By $(x+y+w+u)^2\le4(x^2+y^2+w^2+u^2)$,
\[
  \E\hD^2\le4\Big[4\,\E\epsilon_\star^2+4\,\E\epsilon_3^2+\tfrac49\,\E\epsilon_2^2+(2+2B^2)^2\,\E\epsilon_1^2\Big]
  \le\frac{32\,C_4\bg^6+\tfrac{16}9C_3\bg^4+16(1+B^2)^2C_2\bg^2}{m_4}=\frac{K_T}{m_4}.
\]

\emph{Entropy.} Both entropies lie in $[0,\log3]$, so the squared error is at most $(\log3)^2$. By
\cref{lem:modulus}, $(\hH^\star-H(\theta))^2\le C_E^2\hD$, and by the Cauchy--Schwarz inequality
$\E\hD\le(\E\hD^2)^{1/2}\le\sqrt{K_T/m_4}$. So the risk is at most
$\min\{(\log3)^2,C_E^2\sqrt{K_T}\,m_4^{-1/2}\}\le C_T\min\{1,m_4^{-1/2}\}$. All constants depend only on $B$.
\end{proof}

\begin{proof}[Proof of \cref{cor:independent}(b)]
\emph{The vertex path lies in $\cPperp(0)$.} Under $Q_{s,u}$, $b_1$ is independent of $Z_1$ with values
$(-b_0,0,b_0)$, so $|b_1|\le b_0\le B$, and with probabilities
$w(u)=\big(\tfrac{\mu_2(u)}{2b_0^2},1-\tfrac{\mu_2(u)}{b_0^2},\tfrac{\mu_2(u)}{2b_0^2}\big)$; by
\cref{lem:vertex-path}(iii), $w(u)$ is a probability vector with $\sum_jw_j\nu_j=0$. The two nonzero atoms are
opposite with equal probabilities, so $\E b_1^3=b_0^3\big(w_3(u)-w_1(u)\big)=0$. Hence $Q_{s,u}\in\cPperp(0)$ for
all $s\in(0,b_0/4]$ and $u\in\{1,2\}$.

\emph{Lower bound.} \Cref{thm:vertex} with $\bar s:=b_0/4$ and $\cC:=\cPperp(0)$ gives, for $n\ge n_V$,
$\Rstar(\cPperp(0))\ge c_V\min\{b_0^2/16,N_4^{-1/2}\}$.

\emph{Upper bound.} $n\Delta^2\le n^{-\kappa}$ gives $\delta\le1$ and $\Delta\le n^{-1/2}$, and
$n\ge\lceil((1+2B)/q_0)^2\rceil$ gives $(1+2B)\Delta\le q_0$; so \RR{} holds, every law in $\cPB$ is feasible and
$m_4=N_4$. The estimator $\hH^\star$ with $\bmu=0$ depends only on $(A,n,q,\Delta)$, $n\ge8$, and part (a) applies to
every law in $\cPperp(0)$.

\emph{Same order.} Since $b_0^2/16\le1$, the lower bound is at least $c_V\tfrac{b_0^2}{16}\min\{1,N_4^{-1/2}\}$. If
$N_4\to\infty$ the upper bound tends to zero; if $N_4\le\bar N$ along a subsequence, the lower bound is at least
$c_V\min\{b_0^2/16,\bar N^{-1/2}\}>0$. For $\Delta=n^{-\beta}$ the window condition holds with
$\kappa:=\min\{2\beta-1,\tfrac12\}$ and $N_4=n^{4-6\beta}$: for $\beta<\tfrac23$, $N_4\to\infty$ and
$\min\{1,N_4^{-1/2}\}=n^{-(2-3\beta)}$; for $\beta\ge\tfrac23$, $N_4\le1$ and the lower bound is a positive
constant. The same two-sided bound holds for every class $\cC$ with $\{Q_{s,u}\}\subseteq\cC\subseteq\cPperp(0)$,
for example the laws with propensity independent of the meaning and symmetric about zero.
\end{proof}

\begin{proof}[Proof of \cref{cor:independent}(c)]
Under the hypotheses of \cref{thm:main}, \RR{} holds and every law in $\cPB$ is feasible.

\emph{Upper bound.} Since $\cPperp\subseteq\cPB$, for every estimator the supremum over the smaller set is not
larger, so $\Rstar(\cPperp)\le\Rstar$, and the upper bound of \cref{thm:main} applies.

\emph{Lower bound from the curve.} For $\eps\in(0,a^3\eps_0]$ and $u\in\{1,2\}$, under
$Q^{\mathrm{cur},a}_{\eps,u}$ the propensity is independent of the meaning, takes the values $a\nu_j$ with
$|b_1|\le\tfrac{3a}5\le B$ and has mean zero by \cref{lem:curve-path}(ii); so
$Q^{\mathrm{cur},a}_{\eps,u}\in\cPperp$. Since $n\ge n_W'\ge n_C'$, \cref{thm:curve} with $\cC:=\cPperp$ gives
$\Rstar(\cPperp)\ge c^\circ\min\{a^6,\psi(N_5)\}$.

\emph{Lower bound from the vertex.} By the proof of part (b), $Q_{s,u}\in\cPperp(0)\subseteq\cPperp$. Since
$n\ge n_V$, \cref{thm:vertex} with $\cC:=\cPperp$ and $\bar s:=b_0/4$ gives
$\Rstar(\cPperp)\ge c_V\min\{b_0^2/16,N_4^{-1/2}\}$.

\emph{Assembly.} The larger of the two lower bounds is at least their average, so the two-sided bound of
\cref{thm:main} holds for $\cPperp$. Consequences (i) and (iii) of \cref{thm:main} follow from this two-sided bound
alone, as in \cref{app:main}, and hold for $\cPperp$ as well. If moreover $n\Delta^2\le n^{-1/5}$, then
$N_5^2/N_4=n\delta^5\le1$, so $\min\{1,N_4^{-1/2}\}\le\psi(N_5)$ and
\[
  c^\circ\min\{a^6,\psi(N_5)\}\le\Rstar(\cPperp)\le(\Ccur+\Cvert)\,\psi(N_5).\qedhere
\]
\end{proof}

\begin{remark}[The cap in $B$ on the independent class]
\label{rem:cap}
The curve term of part (c) carries the cap $a^6$ and cannot be replaced by a constant that does not depend on $B$.
Apply $\hH^\star$ with $\bmu=0$ to a law in $\cPperp$ with unknown third moment $\mu_3$, and let $\hat e$ and
$\hat e^{\,0}$ be the pairs $(\he_2,\he_3)$ before projection computed with $\bmu=\mu_3$ and with $\bmu=0$. They
share $\he_2$; $\hat\mu_2$ is shifted by $\mu_3/\hp$ and, clipping being nonexpansive, $\he_3$ by at most
$|\mu_3|/(3\hp)\le B^3$. With $e:=(e_2,e_3)$ the true pair, the projection step applied to the estimator with
$\bmu=0$ gives
\[
  \hD\le2\|\hat e^{\,0}-e\|_1\le2\|\hat e-e\|_1+2B^3,
\]
and the proof of \cref{cor:independent}(a) bounds the second moment of $2\|\hat e-e\|_1$ by $K_T/m_4$, so that
by \cref{lem:modulus} the risk of this estimator on $\cPperp$ is at most $C_E^2\big(\sqrt{K_T/m_4}+2B^3\big)$. When
$N_4\to\infty$, for example for $\beta=\tfrac58$, this gives $\limsup_n\Rstar(\cPperp)\le2C_E^2B^3$, which tends to
zero with $B$. The sharp dependence of the lower bound on $B$
is open. In both parts (b) and (c) the requirement $B>0$ comes from the lower bounds only; for $B=0$ there is no
propensity and trees on three answers identify $e_3$.
\end{remark}

\begin{remark}[The general class]
\label{rem:general-star}
The proofs of parts (a) and (b) of \cref{cor:independent} use the independence of $b_1$ and $Z_1$ only through
$\Cov(\theta_{Z_1},b_1^2)=0$, which gives $\Fstar-\ell_3-\bmu=p\,\mu_2$ in the inversion. With the same
estimator, proofs and constants, the risk bound of part (a) therefore holds for every law in $\cPB$ with
$\Cov(\theta_{Z_1},b_1^2)=0$ and $\E b_1^3=\bmu$, and the two-sided bound of part (b) holds for the minimax risk
over this class with $\bmu=0$, to which the vertex family belongs. Since
$\E[\theta_{Z_1}b_1^2]=\sum_c\theta_c^2\,\Var(b_1\mid Z_1=c)$, the covariance vanishes whenever the conditional
variance of the propensity is the same for all meanings of positive mass, whatever the conditional laws. Under
$\E[b_1\mid Z_1]=0$ alone the covariance is a further unknown and the inversion no longer returns $\mu_2$.
Attributing the five-answer term to the unknown third moment is therefore a statement about
laws with vanishing covariance.
\end{remark}

\section{Two remarks on the invariants}
\label{app:remarks}

\begin{remark}[The path invariants are Boolean cumulants]
\label{rem:boolean}
Let $\ell_0:=1$, $L(t):=\sum_{k\ge0}\ell_kt^k$ and
$g(t):=\sum_{r\ge0}P_{r+1}t^r=\sum_c\theta_c/(1-t\theta_c)$. Grouping the formula of \cref{lem:path} by $h$ gives,
as formal power series, $L=\sum_{h\ge0}(\mu_2t^2)^hg^{h+1}=g/(1-\mu_2t^2g)$, hence
\[
  \frac1{L(t)}=\frac1{g(t)}-\mu_2t^2 .
\]
For a moment sequence $(\ell_k)$ the coefficient of $t^k$ in $1-1/L$ is its Boolean cumulant of order $k$
\citep{speicher1997boolean}. So the propensity changes the second cumulant only, and $I_3$ and $I_4$ are the
negatives of the third and fourth cumulants. This is an instance of the additivity of Boolean cumulants. Let $K_0$
be the integral operator of the meaning kernel $\ind\{Z=Z'\}$ and $T$ that of the propensity kernel $b+b'$, so that
$\ell_k=\langle1,(K_0+T)^k1\rangle$. The condition $\E[b\mid Z]=0$ makes $b$ orthogonal to every function of the
meaning alone, so $K_0$ and $T$ are Boolean independent with respect to the state $X\mapsto\langle1,X1\rangle$, and
$T1=b$, $Tb=\mu_2\,1$ give $T$ the cumulant series $\mu_2t^2$. The same identity for rooted graphs is Proposition~2.1
of \citet{arizmendi2023cyclic}. The graph cumulant of the path with three edges appears in
\citet{bravohermsdorff2023quantifying}: two vertex-disjoint edges are independent here, their joint moments
factorize, and for the normalized edge variables $X_{ij}$ this cumulant equals
$\ell_3-2\ell_1\ell_2+\ell_1^3=-I_3$.
\end{remark}

\begin{remark}[Information on three answers]
\label{rem:triangle}
In $\cPB$ the edge still identifies $P_2$, since $\ell_1=P_2$, while the wedge moment $\ell_2=P_3+\mu_2$ is
confounded by the unknown $\mu_2$. The triangle moment is $F_\triangle:=\E[g_{12}g_{23}g_{13}]=P_3+3P_2\mu_2$:
expanding as in the proof of \cref{lem:path}, the propensity of each vertex occurs zero or two times, and when it
occurs twice the third edge selects the indicator. With $p=\ell_1$,
\[
  F_\triangle-3p\,\ell_2=(1-3p)P_3 ,
\]
an identity that holds for any finite number of meanings and recovers $P_3$ at the population level when
$p>\tfrac13$; for at most three meanings $p=\tfrac13$ forces the uniform distribution. The propensity therefore
removes the identification of $P_3$ by the wedge, and not all information on three answers. The triangle contains a
cycle and enters the information bound only at the scale $\delta^3$: in Step~8 of the proof of
\cref{prop:info} the terms of cyclic subgraphs on at most $r$ vertices contribute only $\delta^3\euni^2+\delta^5/n$,
those of larger subgraphs are absorbed in $n\delta^r$, and the part of degree above $D_0$ in the remainder of
Step~9. On both lower-bound paths the triangle moment varies while the total information stays bounded: on the
curve path it equals $P_3+2\mu_2$, with derivative $3\dot e_3-6\dot e_3=-3\dot e_3$. The triangle enters the
expansion of the log-likelihood through the coefficient $F_\triangle-3\ell_1\ell_2+2\ell_1^3$ of its square-free
monomial, the joint cumulant of its three edges; on both paths $\ell_1$ and $\ell_2$ are constant, so this
coefficient has the derivative of $F_\triangle$. The scale of each path keeps the
leading tree term bounded, and the choice of $r$ and $D_0$ from $\kappa$ makes the other terms vanish on polynomial
windows. For $B=0$ the wedge gives $P_3$ and trees on three answers suffice; at $P_2=\tfrac13$ and $P_2=1$ the
power sum $P_2$ alone determines the multiset of masses and hence $e_3$.
\end{remark}

\section{Details of the simulation and of the archived judges}
\label{app:numerics}

\subsection{Simulation}
\label{app:simulation}

\paragraph{Design.}
The calibration is $q=0.3$ and $\Delta=n^{-1/2}$ with $n\in\{200,400,800,1600,3200,6400\}$, so that
$n\Delta^2=1$, $N_4=N_5=n$ and $\rho_0^*=\tfrac1{30}$. There are four meaning distributions, written with the
largest mass first: the point of the curve $P_2=\tfrac23$ with smallest mass $\tfrac1{20}$, the point
$(\tfrac{41}{50},\tfrac3{25},\tfrac3{50})$ inside the band, the point $(\tfrac12,\tfrac3{10},\tfrac15)$ away from
the curve, and the low-entropy point $(\tfrac12,\tfrac9{20},\tfrac1{20})$. The first three were planned. The fourth was added before the
run, after implementation checks had shown that at the planned distributions the shift of the wedge moment
changes the entropy little; it was chosen because its entropy is close to the smallest value compatible with its
$e_2$. There are three propensity laws: $b\equiv0$; a law that depends on the meaning, with $b=\pm\tfrac3{10}$
with probability $\tfrac12$ each given the first meaning, $b\in\{-\tfrac1{10},\tfrac15\}$ with probabilities
$\tfrac23,\tfrac13$ given the second, and $b\in\{-\tfrac25,\tfrac1{10},\tfrac3{10}\}$ with probabilities
$\tfrac14,\tfrac58,\tfrac18$ given the third, so that the conditional means are zero and the conditional variances
are $0.09$, $0.02$ and $0.0575$; and the same law with every atom doubled, for which $|b|\le0.8$ and all verdict
probabilities lie in $[0.18,0.46]$. The $72$ cells have $1000$ replicates each for $n\le1600$, $400$ for
$n=3200$ and $200$ for $n=6400$, in total $55200$ replicates.

\paragraph{Estimators.}
All three estimators use the true $(q,\Delta)$ and the clipped $\hp$ and $\he_2$ of \cref{alg:estimator}, and all
end with the same projection. The path statistics are not computed by enumerating tuples: each $\hell_k$ is a
closed-form expression in the matrix $X$, its entrywise powers, its row sums and the product $X^2$, obtained by
inclusion and exclusion over repeated vertices, at the cost of one matrix product. \emph{Wedge inversion} takes $\he_3=(\hell_2-1+3\he_2)/3$, which inverts
$P_3=1-3e_2+3e_3$ and is the natural estimator when the propensity is ignored. The \emph{four-answer} estimator
always takes the first branch of \cref{alg:estimator}, with $\he_3=0$ when $6\hp-4=0$; at a point of the curve
its population version is of the form $0/0$ and does not identify $e_3$. \emph{Switching} is
\cref{alg:estimator}. The simulations compute the projection on the grid $e_2=j/120000$, $j=0,\dots,40000$, with
the whole feasible interval of $e_3$ at each grid point, and return an $\ell_1$-nearest point of these $40001$
segments, whereas the theorems use the nearest point of the full image. The four meaning distributions have
$e_2=j/120000$ with $j=20000$, $18576$, $37200$ and $32700$, so $(e_2(\theta),e_3(\theta))$ lies on a segment
and, up to floating-point rounding, is a candidate for the gridded projection. The projection step in the proof
of \cref{prop:threshold} uses only that the true pair is a candidate and that the selected point belongs to the
image; hence \cref{thm:upper} holds for switching as implemented at these four distributions. For rational $\Delta$, that is, for $n\in\{400,1600,6400\}$,
the edge density can fall exactly on the threshold $|\hp-\tfrac23|=\tfrac1{30}$. This happened in $20$ of the
$55200$ replicates, $18$ at $n=400$ and $2$ at $n=1600$; these ties are detected from the edge count and sent to
the four-answer branch, as \cref{alg:estimator} prescribes.

\paragraph{Checks of the implementation.}
Two criteria were fixed before the run. First, the $288$ standardized biases of the four path statistics over the
$72$ cells, bias divided by Monte Carlo standard error, are at most $2.76$ in absolute value, and $6$ cells
contain one above $2$ in absolute value. Second, the population identities behind \cref{prop:paths} hold exactly in rational
arithmetic at $344$ combinations of a meaning distribution and a propensity law: $\ell_1$, $I_3$ and $I_4$ do not
change with the law, $\ell_2$ moves by $\mu_2$, and the unprojected wedge inversion equals $e_3+\mu_2/3$.
\Cref{tab:sim-wedge} shows the shift of the wedge moment in every cell with propensity.

\begin{table}[h]
  \centering
  \caption{Mean of $\hell_2-P_3$ with one Monte Carlo standard error, against $\mu_2$, in the $48$ cells with
  propensity.}
  \label{tab:sim-wedge}
  \small\setlength{\tabcolsep}{5pt}
  \begin{tabular}{llrrrr}
\toprule
law & & on the curve & in the band & off the curve & low-entropy point\\
\midrule
propensity law 1 & $\mu_2$ & 0.0780 & 0.0796 & 0.0625 & 0.0569\\
 & $n=200$ & 0.0762 $\pm$ 0.0032 & 0.0769 $\pm$ 0.0034 & 0.0623 $\pm$ 0.0019 & 0.0551 $\pm$ 0.0019\\
 & $n=400$ & 0.0775 $\pm$ 0.0023 & 0.0801 $\pm$ 0.0025 & 0.0610 $\pm$ 0.0013 & 0.0562 $\pm$ 0.0014\\
 & $n=800$ & 0.0771 $\pm$ 0.0017 & 0.0799 $\pm$ 0.0018 & 0.0616 $\pm$ 0.0009 & 0.0548 $\pm$ 0.0009\\
 & $n=1600$ & 0.0802 $\pm$ 0.0012 & 0.0802 $\pm$ 0.0013 & 0.0623 $\pm$ 0.0006 & 0.0573 $\pm$ 0.0007\\
 & $n=3200$ & 0.0786 $\pm$ 0.0014 & 0.0788 $\pm$ 0.0014 & 0.0627 $\pm$ 0.0007 & 0.0555 $\pm$ 0.0008\\
 & $n=6400$ & 0.0796 $\pm$ 0.0013 & 0.0795 $\pm$ 0.0013 & 0.0625 $\pm$ 0.0007 & 0.0566 $\pm$ 0.0008\\
\addlinespace
law 1 with doubled atoms & $\mu_2$ & 0.3119 & 0.3186 & 0.2500 & 0.2275\\
 & $n=200$ & 0.3046 $\pm$ 0.0048 & 0.3226 $\pm$ 0.0051 & 0.2450 $\pm$ 0.0028 & 0.2282 $\pm$ 0.0028\\
 & $n=400$ & 0.3078 $\pm$ 0.0033 & 0.3208 $\pm$ 0.0034 & 0.2497 $\pm$ 0.0019 & 0.2249 $\pm$ 0.0020\\
 & $n=800$ & 0.3131 $\pm$ 0.0023 & 0.3158 $\pm$ 0.0024 & 0.2496 $\pm$ 0.0013 & 0.2270 $\pm$ 0.0014\\
 & $n=1600$ & 0.3110 $\pm$ 0.0017 & 0.3201 $\pm$ 0.0017 & 0.2521 $\pm$ 0.0009 & 0.2259 $\pm$ 0.0009\\
 & $n=3200$ & 0.3114 $\pm$ 0.0020 & 0.3193 $\pm$ 0.0019 & 0.2518 $\pm$ 0.0010 & 0.2272 $\pm$ 0.0011\\
 & $n=6400$ & 0.3122 $\pm$ 0.0018 & 0.3200 $\pm$ 0.0020 & 0.2497 $\pm$ 0.0010 & 0.2275 $\pm$ 0.0011\\
\bottomrule
\end{tabular}

\end{table}

\paragraph{Population limits.}
Under either law with propensity the unprojected $e_3$ of wedge inversion exceeds the true $e_3$ by $\mu_2/3$,
which carries it beyond the largest $e_3$ compatible with $e_2$ at all four distributions. The projection is joint in $(e_2,e_3)$, but it keeps $e_2$
in this case: the upper boundary of the feasible image consists of the points $\theta=(1-2r,r,r)$,
$0\le r\le\tfrac13$, along which $\dd e_3/\dd e_2=r\le\tfrac13$, so that a move in $e_2$ costs more in the
$\ell_1$ distance than it gains in $e_3$. The same holds on the grid of the simulations, which contains the four
values of $e_2$. The entropy is increasing in $e_3$ at fixed $e_2$, by the integral
representation of \cref{lem:modulus}. The projection therefore returns the largest entropy compatible with $e_2$,
and the limiting bias does not depend on which of the two laws is used.

\paragraph{Entropy errors.}
\Cref{tab:sim-cells-0,tab:sim-cells-1,tab:sim-cells-2} report the mean squared errors and the two paired
differences in all $72$ cells, and \cref{tab:sim-bias} the biases. Within a cell all estimators are computed on the same draws. A comparison is resolved when the paired
difference exceeds two of its standard errors in absolute value.

\emph{Wedge inversion against switching.} At the three planned distributions and under the two laws with
propensity, wedge inversion has the smaller error in $33$ of $36$ cells, switching in $1$, the curve at $n=200$
under the doubled law, and $2$ are unresolved. In these $36$ cells the estimated bias of switching is larger in
absolute value in $34$, and its estimated variance, the mean squared error minus the squared bias, is larger in
$34$. On the curve the bias of wedge inversion is between $0.015$ and $0.020$ nat in all twelve cells, close to
its limit $0.0184$. At the low-entropy point switching has the smaller error from $n=800$ on under the first law
and from $n=1600$ on under the doubled law, and wedge inversion at the smaller sample sizes; all twelve
comparisons are resolved. At $n=6400$ the errors of wedge inversion and switching there are $5.77$ against $0.84$
and $5.95$ against $1.73$, in units of $10^{-3}\,\mathrm{nat}^2$. In the seven cells that favor switching there, no
replicate enters the five-answer branch.

\emph{Four answers against switching.} On the curve switching has the smaller error in all $18$ cells, and inside
the band in $15$ of $18$, the other $3$ being unresolved. On the curve the bias of the four-answer estimator
stays between $-0.047$ and $-0.036$ nat over all sample sizes and laws. Near the curve both corrected estimators
have a negative bias in finite samples: over the $36$ cells on the curve and in the band the bias of switching
is between $-0.044$ and $-0.012$ nat.

\emph{No propensity.} Without propensity, wedge inversion is consistent and has the smaller error near the curve at each tested $n\ge800$, the price of a guarantee for switching that holds whatever the propensity law: at $n=6400$ the errors are $0.59$ against $1.90$ on the curve and $0.45$ against $2.30$ in the band, in the
same units.

\emph{Triangle inversion against switching.} With $\hF_\triangle$ the average of $X_{ij}X_{jk}X_{ki}$ over triples
of distinct answers, triangle inversion (\cref{rem:triangle}) sets
$\widehat P_3=(\hF_\triangle-3\hell_1\hell_2)/(1-3\hell_1)$ and clips $\he_3=(\widehat P_3-1+3\he_2)/3$ to
$[0,\tfrac1{27}]$ with $(\hp,\he_2)$ of \cref{alg:estimator} when $|1-3\hell_1|>10^{-12}$, uses
$(\hp,\he_3)=(\tfrac13,\tfrac1{27})$ otherwise, and applies the same gridded projection. \Cref{tab:sim-triangle}
evaluates it at the curve point, where $1-3P_2=-1$, on the same $18$ cells and $13800$ draws as switching, and no
draw falls in $|1-3\hell_1|\le10^{-12}$. All $18$ paired differences of mean squared errors are positive, $17$ are
resolved in favor of switching, and the cell $n=3200$ under the doubled law is unresolved.

\begin{table}[!htbp]
  \centering
  \caption{Simulation without propensity. Mean squared errors of the three entropy estimators and paired
  differences, with one Monte Carlo standard error, in units of $10^{-3}\,\mathrm{nat}^2$; the last column is the
  fraction of replicates in which switching takes the five-answer branch.}
  \label{tab:sim-cells-0}
  \footnotesize\setlength{\tabcolsep}{2.5pt}
  \begin{tabular}{llrrrrrr}
\toprule
 & & \multicolumn{3}{c}{mean squared error} & \multicolumn{2}{c}{paired difference} & five-answer\\
\cmidrule(lr){3-5}\cmidrule(lr){6-7}
distribution & $n$ & wedge & four only & switching & wedge $-$ switching & four only $-$ switching & branch\\
\midrule
on the curve & 200 & 11.62 $\pm$ 0.46 & 11.09 $\pm$ 0.45 & 10.47 $\pm$ 0.46 & +1.15 $\pm$ 0.38 & +0.62 $\pm$ 0.13 & 0.403\\
 & 400 & 7.10 $\pm$ 0.28 & 7.66 $\pm$ 0.30 & 7.11 $\pm$ 0.30 & $-$0.01 $\pm$ 0.30 & +0.55 $\pm$ 0.15 & 0.566\\
 & 800 & 3.97 $\pm$ 0.17 & 6.01 $\pm$ 0.21 & 4.91 $\pm$ 0.20 & $-$0.94 $\pm$ 0.22 & +1.10 $\pm$ 0.15 & 0.742\\
 & 1600 & 2.23 $\pm$ 0.11 & 5.41 $\pm$ 0.17 & 4.01 $\pm$ 0.16 & $-$1.78 $\pm$ 0.18 & +1.40 $\pm$ 0.17 & 0.870\\
 & 3200 & 0.95 $\pm$ 0.07 & 4.97 $\pm$ 0.24 & 3.02 $\pm$ 0.21 & $-$2.08 $\pm$ 0.22 & +1.95 $\pm$ 0.28 & 0.980\\
 & 6400 & 0.59 $\pm$ 0.06 & 4.68 $\pm$ 0.31 & 1.90 $\pm$ 0.20 & $-$1.31 $\pm$ 0.21 & +2.78 $\pm$ 0.33 & 1.000\\
\addlinespace
in the band & 200 & 11.57 $\pm$ 0.51 & 11.77 $\pm$ 0.53 & 11.54 $\pm$ 0.53 & +0.03 $\pm$ 0.36 & +0.23 $\pm$ 0.07 & 0.378\\
 & 400 & 6.39 $\pm$ 0.26 & 7.56 $\pm$ 0.29 & 7.30 $\pm$ 0.30 & $-$0.91 $\pm$ 0.29 & +0.26 $\pm$ 0.09 & 0.507\\
 & 800 & 4.12 $\pm$ 0.17 & 6.02 $\pm$ 0.21 & 5.45 $\pm$ 0.22 & $-$1.33 $\pm$ 0.23 & +0.57 $\pm$ 0.11 & 0.598\\
 & 1600 & 2.01 $\pm$ 0.10 & 5.14 $\pm$ 0.18 & 4.03 $\pm$ 0.18 & $-$2.02 $\pm$ 0.18 & +1.11 $\pm$ 0.12 & 0.697\\
 & 3200 & 1.01 $\pm$ 0.08 & 4.75 $\pm$ 0.25 & 3.34 $\pm$ 0.24 & $-$2.34 $\pm$ 0.26 & +1.40 $\pm$ 0.21 & 0.757\\
 & 6400 & 0.45 $\pm$ 0.05 & 3.87 $\pm$ 0.34 & 2.30 $\pm$ 0.28 & $-$1.84 $\pm$ 0.29 & +1.57 $\pm$ 0.30 & 0.805\\
\addlinespace
off the curve & 200 & 6.35 $\pm$ 0.39 & 6.14 $\pm$ 0.37 & 6.14 $\pm$ 0.37 & +0.21 $\pm$ 0.22 & +0.00 $\pm$ 0.00 & 0.000\\
 & 400 & 3.39 $\pm$ 0.20 & 3.21 $\pm$ 0.19 & 3.21 $\pm$ 0.19 & +0.18 $\pm$ 0.10 & +0.00 $\pm$ 0.00 & 0.000\\
 & 800 & 2.00 $\pm$ 0.10 & 1.81 $\pm$ 0.09 & 1.81 $\pm$ 0.09 & +0.19 $\pm$ 0.05 & +0.00 $\pm$ 0.00 & 0.000\\
 & 1600 & 1.03 $\pm$ 0.04 & 0.96 $\pm$ 0.04 & 0.96 $\pm$ 0.04 & +0.06 $\pm$ 0.02 & +0.00 $\pm$ 0.00 & 0.000\\
 & 3200 & 0.43 $\pm$ 0.03 & 0.41 $\pm$ 0.03 & 0.41 $\pm$ 0.03 & +0.02 $\pm$ 0.02 & +0.00 $\pm$ 0.00 & 0.000\\
 & 6400 & 0.23 $\pm$ 0.03 & 0.20 $\pm$ 0.02 & 0.20 $\pm$ 0.02 & +0.02 $\pm$ 0.01 & +0.00 $\pm$ 0.00 & 0.000\\
\addlinespace
low-entropy point & 200 & 12.46 $\pm$ 0.44 & 12.59 $\pm$ 0.45 & 12.59 $\pm$ 0.45 & $-$0.13 $\pm$ 0.22 & +0.00 $\pm$ 0.00 & 0.000\\
 & 400 & 7.40 $\pm$ 0.30 & 8.10 $\pm$ 0.32 & 8.10 $\pm$ 0.32 & $-$0.69 $\pm$ 0.18 & +0.00 $\pm$ 0.00 & 0.000\\
 & 800 & 4.15 $\pm$ 0.18 & 4.35 $\pm$ 0.19 & 4.35 $\pm$ 0.19 & $-$0.20 $\pm$ 0.10 & +0.00 $\pm$ 0.00 & 0.000\\
 & 1600 & 1.87 $\pm$ 0.09 & 2.09 $\pm$ 0.10 & 2.09 $\pm$ 0.10 & $-$0.22 $\pm$ 0.05 & +0.00 $\pm$ 0.00 & 0.000\\
 & 3200 & 0.96 $\pm$ 0.07 & 1.05 $\pm$ 0.07 & 1.05 $\pm$ 0.07 & $-$0.09 $\pm$ 0.05 & +0.00 $\pm$ 0.00 & 0.000\\
 & 6400 & 0.58 $\pm$ 0.06 & 0.64 $\pm$ 0.06 & 0.64 $\pm$ 0.06 & $-$0.06 $\pm$ 0.03 & +0.00 $\pm$ 0.00 & 0.000\\
\bottomrule
\end{tabular}

\end{table}

\begin{table}[!htbp]
  \centering
  \caption{Simulation under the first propensity law, in units of $10^{-3}\,\mathrm{nat}^2$; columns as in \cref{tab:sim-cells-0}.}
  \label{tab:sim-cells-1}
  \footnotesize\setlength{\tabcolsep}{2.5pt}
  \begin{tabular}{llrrrrrr}
\toprule
 & & \multicolumn{3}{c}{mean squared error} & \multicolumn{2}{c}{paired difference} & five-answer\\
\cmidrule(lr){3-5}\cmidrule(lr){6-7}
distribution & $n$ & wedge & four only & switching & wedge $-$ switching & four only $-$ switching & branch\\
\midrule
on the curve & 200 & 11.36 $\pm$ 0.53 & 13.24 $\pm$ 0.61 & 12.75 $\pm$ 0.61 & $-$1.40 $\pm$ 0.41 & +0.48 $\pm$ 0.13 & 0.366\\
 & 400 & 5.88 $\pm$ 0.27 & 8.65 $\pm$ 0.34 & 7.93 $\pm$ 0.35 & $-$2.05 $\pm$ 0.32 & +0.72 $\pm$ 0.14 & 0.522\\
 & 800 & 3.22 $\pm$ 0.14 & 6.77 $\pm$ 0.24 & 5.99 $\pm$ 0.24 & $-$2.77 $\pm$ 0.24 & +0.78 $\pm$ 0.16 & 0.658\\
 & 1600 & 1.73 $\pm$ 0.08 & 6.08 $\pm$ 0.21 & 4.84 $\pm$ 0.20 & $-$3.11 $\pm$ 0.20 & +1.24 $\pm$ 0.18 & 0.834\\
 & 3200 & 1.03 $\pm$ 0.07 & 5.28 $\pm$ 0.27 & 3.98 $\pm$ 0.26 & $-$2.94 $\pm$ 0.26 & +1.31 $\pm$ 0.28 & 0.920\\
 & 6400 & 0.61 $\pm$ 0.06 & 5.15 $\pm$ 0.34 & 2.51 $\pm$ 0.27 & $-$1.90 $\pm$ 0.28 & +2.64 $\pm$ 0.39 & 0.995\\
\addlinespace
in the band & 200 & 12.05 $\pm$ 0.55 & 13.72 $\pm$ 0.60 & 13.64 $\pm$ 0.60 & $-$1.58 $\pm$ 0.41 & +0.09 $\pm$ 0.08 & 0.355\\
 & 400 & 6.51 $\pm$ 0.29 & 9.45 $\pm$ 0.40 & 9.24 $\pm$ 0.41 & $-$2.74 $\pm$ 0.32 & +0.21 $\pm$ 0.08 & 0.429\\
 & 800 & 3.39 $\pm$ 0.15 & 7.15 $\pm$ 0.27 & 6.88 $\pm$ 0.28 & $-$3.49 $\pm$ 0.25 & +0.27 $\pm$ 0.10 & 0.549\\
 & 1600 & 1.74 $\pm$ 0.09 & 5.94 $\pm$ 0.22 & 5.24 $\pm$ 0.22 & $-$3.50 $\pm$ 0.21 & +0.70 $\pm$ 0.12 & 0.607\\
 & 3200 & 0.84 $\pm$ 0.06 & 5.39 $\pm$ 0.28 & 3.86 $\pm$ 0.28 & $-$3.03 $\pm$ 0.28 & +1.53 $\pm$ 0.20 & 0.713\\
 & 6400 & 0.42 $\pm$ 0.04 & 4.59 $\pm$ 0.36 & 2.78 $\pm$ 0.33 & $-$2.36 $\pm$ 0.33 & +1.80 $\pm$ 0.30 & 0.795\\
\addlinespace
off the curve & 200 & 5.24 $\pm$ 0.29 & 9.45 $\pm$ 0.63 & 9.45 $\pm$ 0.63 & $-$4.21 $\pm$ 0.44 & +0.00 $\pm$ 0.00 & 0.000\\
 & 400 & 2.78 $\pm$ 0.12 & 4.44 $\pm$ 0.24 & 4.44 $\pm$ 0.24 & $-$1.66 $\pm$ 0.15 & +0.00 $\pm$ 0.00 & 0.000\\
 & 800 & 1.65 $\pm$ 0.07 & 2.55 $\pm$ 0.14 & 2.55 $\pm$ 0.14 & $-$0.90 $\pm$ 0.09 & +0.00 $\pm$ 0.00 & 0.000\\
 & 1600 & 0.88 $\pm$ 0.04 & 1.33 $\pm$ 0.07 & 1.33 $\pm$ 0.07 & $-$0.45 $\pm$ 0.04 & +0.00 $\pm$ 0.00 & 0.000\\
 & 3200 & 0.44 $\pm$ 0.03 & 0.67 $\pm$ 0.05 & 0.67 $\pm$ 0.05 & $-$0.23 $\pm$ 0.03 & +0.00 $\pm$ 0.00 & 0.000\\
 & 6400 & 0.27 $\pm$ 0.03 & 0.39 $\pm$ 0.04 & 0.39 $\pm$ 0.04 & $-$0.12 $\pm$ 0.02 & +0.00 $\pm$ 0.00 & 0.000\\
\addlinespace
low-entropy point & 200 & 13.21 $\pm$ 0.49 & 17.00 $\pm$ 0.57 & 16.82 $\pm$ 0.55 & $-$3.61 $\pm$ 0.45 & +0.19 $\pm$ 0.11 & 0.003\\
 & 400 & 9.21 $\pm$ 0.33 & 10.26 $\pm$ 0.39 & 10.26 $\pm$ 0.39 & $-$1.05 $\pm$ 0.36 & +0.00 $\pm$ 0.00 & 0.000\\
 & 800 & 7.36 $\pm$ 0.21 & 5.84 $\pm$ 0.24 & 5.84 $\pm$ 0.24 & +1.51 $\pm$ 0.26 & +0.00 $\pm$ 0.00 & 0.000\\
 & 1600 & 6.27 $\pm$ 0.14 & 3.15 $\pm$ 0.15 & 3.15 $\pm$ 0.15 & +3.12 $\pm$ 0.19 & +0.00 $\pm$ 0.00 & 0.000\\
 & 3200 & 6.08 $\pm$ 0.16 & 1.79 $\pm$ 0.15 & 1.79 $\pm$ 0.15 & +4.29 $\pm$ 0.21 & +0.00 $\pm$ 0.00 & 0.000\\
 & 6400 & 5.77 $\pm$ 0.17 & 0.84 $\pm$ 0.09 & 0.84 $\pm$ 0.09 & +4.93 $\pm$ 0.16 & +0.00 $\pm$ 0.00 & 0.000\\
\bottomrule
\end{tabular}

\end{table}

\begin{table}[!htbp]
  \centering
  \caption{Simulation under the law with doubled atoms, in units of $10^{-3}\,\mathrm{nat}^2$; columns as in \cref{tab:sim-cells-0}.}
  \label{tab:sim-cells-2}
  \footnotesize\setlength{\tabcolsep}{2.5pt}
  \begin{tabular}{llrrrrrr}
\toprule
 & & \multicolumn{3}{c}{mean squared error} & \multicolumn{2}{c}{paired difference} & five-answer\\
\cmidrule(lr){3-5}\cmidrule(lr){6-7}
distribution & $n$ & wedge & four only & switching & wedge $-$ switching & four only $-$ switching & branch\\
\midrule
on the curve & 200 & 23.67 $\pm$ 1.08 & 23.09 $\pm$ 1.13 & 22.47 $\pm$ 1.14 & +1.21 $\pm$ 0.56 & +0.62 $\pm$ 0.10 & 0.249\\
 & 400 & 11.01 $\pm$ 0.47 & 12.39 $\pm$ 0.55 & 11.67 $\pm$ 0.56 & $-$0.65 $\pm$ 0.41 & +0.72 $\pm$ 0.12 & 0.361\\
 & 800 & 5.50 $\pm$ 0.25 & 9.08 $\pm$ 0.34 & 7.99 $\pm$ 0.35 & $-$2.49 $\pm$ 0.31 & +1.09 $\pm$ 0.15 & 0.526\\
 & 1600 & 3.18 $\pm$ 0.13 & 6.76 $\pm$ 0.24 & 5.90 $\pm$ 0.24 & $-$2.72 $\pm$ 0.25 & +0.86 $\pm$ 0.16 & 0.651\\
 & 3200 & 1.88 $\pm$ 0.12 & 6.33 $\pm$ 0.33 & 4.99 $\pm$ 0.33 & $-$3.11 $\pm$ 0.33 & +1.34 $\pm$ 0.27 & 0.770\\
 & 6400 & 0.95 $\pm$ 0.09 & 5.11 $\pm$ 0.37 & 3.74 $\pm$ 0.34 & $-$2.79 $\pm$ 0.36 & +1.37 $\pm$ 0.40 & 0.945\\
\addlinespace
in the band & 200 & 24.86 $\pm$ 1.17 & 24.78 $\pm$ 1.22 & 24.78 $\pm$ 1.22 & +0.08 $\pm$ 0.53 & +0.00 $\pm$ 0.06 & 0.247\\
 & 400 & 11.42 $\pm$ 0.53 & 13.62 $\pm$ 0.65 & 13.47 $\pm$ 0.65 & $-$2.05 $\pm$ 0.39 & +0.15 $\pm$ 0.07 & 0.327\\
 & 800 & 5.59 $\pm$ 0.25 & 8.46 $\pm$ 0.36 & 8.20 $\pm$ 0.37 & $-$2.60 $\pm$ 0.31 & +0.26 $\pm$ 0.09 & 0.468\\
 & 1600 & 2.93 $\pm$ 0.13 & 6.95 $\pm$ 0.26 & 6.55 $\pm$ 0.27 & $-$3.61 $\pm$ 0.25 & +0.40 $\pm$ 0.10 & 0.535\\
 & 3200 & 1.59 $\pm$ 0.11 & 6.31 $\pm$ 0.33 & 5.45 $\pm$ 0.34 & $-$3.86 $\pm$ 0.33 & +0.86 $\pm$ 0.18 & 0.635\\
 & 6400 & 0.76 $\pm$ 0.08 & 4.75 $\pm$ 0.41 & 4.42 $\pm$ 0.40 & $-$3.66 $\pm$ 0.40 & +0.33 $\pm$ 0.32 & 0.680\\
\addlinespace
off the curve & 200 & 8.82 $\pm$ 0.51 & 17.29 $\pm$ 1.12 & 17.29 $\pm$ 1.12 & $-$8.48 $\pm$ 0.71 & +0.00 $\pm$ 0.00 & 0.001\\
 & 400 & 4.93 $\pm$ 0.26 & 9.55 $\pm$ 0.68 & 9.55 $\pm$ 0.68 & $-$4.61 $\pm$ 0.46 & +0.00 $\pm$ 0.00 & 0.000\\
 & 800 & 2.74 $\pm$ 0.11 & 4.47 $\pm$ 0.25 & 4.47 $\pm$ 0.25 & $-$1.73 $\pm$ 0.17 & +0.00 $\pm$ 0.00 & 0.000\\
 & 1600 & 1.60 $\pm$ 0.06 & 2.54 $\pm$ 0.13 & 2.54 $\pm$ 0.13 & $-$0.94 $\pm$ 0.08 & +0.00 $\pm$ 0.00 & 0.000\\
 & 3200 & 0.87 $\pm$ 0.06 & 1.31 $\pm$ 0.10 & 1.31 $\pm$ 0.10 & $-$0.44 $\pm$ 0.06 & +0.00 $\pm$ 0.00 & 0.000\\
 & 6400 & 0.49 $\pm$ 0.05 & 0.71 $\pm$ 0.09 & 0.71 $\pm$ 0.09 & $-$0.22 $\pm$ 0.06 & +0.00 $\pm$ 0.00 & 0.000\\
\addlinespace
low-entropy point & 200 & 16.27 $\pm$ 0.61 & 23.95 $\pm$ 0.71 & 23.71 $\pm$ 0.69 & $-$7.44 $\pm$ 0.55 & +0.24 $\pm$ 0.18 & 0.014\\
 & 400 & 12.47 $\pm$ 0.46 & 17.00 $\pm$ 0.57 & 16.94 $\pm$ 0.57 & $-$4.46 $\pm$ 0.48 & +0.06 $\pm$ 0.06 & 0.002\\
 & 800 & 8.59 $\pm$ 0.29 & 10.20 $\pm$ 0.39 & 10.20 $\pm$ 0.39 & $-$1.61 $\pm$ 0.39 & +0.00 $\pm$ 0.00 & 0.000\\
 & 1600 & 7.22 $\pm$ 0.20 & 5.41 $\pm$ 0.22 & 5.41 $\pm$ 0.22 & +1.81 $\pm$ 0.25 & +0.00 $\pm$ 0.00 & 0.000\\
 & 3200 & 6.21 $\pm$ 0.21 & 3.19 $\pm$ 0.23 & 3.19 $\pm$ 0.23 & +3.02 $\pm$ 0.30 & +0.00 $\pm$ 0.00 & 0.000\\
 & 6400 & 5.95 $\pm$ 0.22 & 1.73 $\pm$ 0.19 & 1.73 $\pm$ 0.19 & +4.22 $\pm$ 0.27 & +0.00 $\pm$ 0.00 & 0.000\\
\bottomrule
\end{tabular}

\end{table}

\begin{table}[!htbp]
  \centering
  \caption{Bias of the three entropy estimators with one Monte Carlo standard error, in units of $10^{-3}$ nat. Switching returns the four-answer estimate whenever it takes the four-answer branch, so the rows of the two estimators agree, to the precision shown, off the curve under all three laws and at the low-entropy point without propensity, where at most one replicate per cell takes the five-answer branch.}
  \label{tab:sim-bias}
  \footnotesize\setlength{\tabcolsep}{4pt}
  \begin{tabular}{llrrrrrr}
\toprule
distribution & estimator & $n=200$ & $n=400$ & $n=800$ & $n=1600$ & $n=3200$ & $n=6400$\\
\midrule
\multicolumn{8}{l}{\emph{no propensity}}\\
on the curve & wedge inversion & $-$30.8 $\pm$ 3.3 & $-$21.5 $\pm$ 2.6 & $-$16.4 $\pm$ 1.9 & $-$9.2 $\pm$ 1.5 & $-$3.0 $\pm$ 1.5 & +0.3 $\pm$ 1.7\\
 & four answers only & $-$40.5 $\pm$ 3.1 & $-$37.7 $\pm$ 2.5 & $-$39.7 $\pm$ 2.1 & $-$38.5 $\pm$ 2.0 & $-$37.2 $\pm$ 3.0 & $-$37.6 $\pm$ 4.0\\
 & switching & $-$29.8 $\pm$ 3.1 & $-$26.7 $\pm$ 2.5 & $-$24.4 $\pm$ 2.1 & $-$21.2 $\pm$ 1.9 & $-$20.0 $\pm$ 2.6 & $-$12.7 $\pm$ 3.0\\
in the band & wedge inversion & $-$32.5 $\pm$ 3.2 & $-$23.2 $\pm$ 2.4 & $-$19.1 $\pm$ 1.9 & $-$11.8 $\pm$ 1.4 & $-$9.3 $\pm$ 1.5 & $-$6.2 $\pm$ 1.4\\
 & four answers only & $-$43.3 $\pm$ 3.1 & $-$43.5 $\pm$ 2.4 & $-$39.7 $\pm$ 2.1 & $-$42.4 $\pm$ 1.8 & $-$41.6 $\pm$ 2.7 & $-$36.2 $\pm$ 3.6\\
 & switching & $-$33.8 $\pm$ 3.2 & $-$30.2 $\pm$ 2.5 & $-$28.0 $\pm$ 2.2 & $-$24.3 $\pm$ 1.9 & $-$25.4 $\pm$ 2.6 & $-$21.7 $\pm$ 3.0\\
off the curve & wedge inversion & $-$14.9 $\pm$ 2.5 & $-$10.3 $\pm$ 1.8 & $-$7.1 $\pm$ 1.4 & $-$4.0 $\pm$ 1.0 & $-$2.5 $\pm$ 1.0 & $-$3.5 $\pm$ 1.0\\
 & four answers only & $-$14.4 $\pm$ 2.4 & $-$9.4 $\pm$ 1.8 & $-$5.7 $\pm$ 1.3 & $-$3.1 $\pm$ 1.0 & $-$2.0 $\pm$ 1.0 & $-$3.1 $\pm$ 1.0\\
 & switching & $-$14.4 $\pm$ 2.4 & $-$9.4 $\pm$ 1.8 & $-$5.7 $\pm$ 1.3 & $-$3.1 $\pm$ 1.0 & $-$2.0 $\pm$ 1.0 & $-$3.1 $\pm$ 1.0\\
low-entropy point & wedge inversion & +15.2 $\pm$ 3.5 & +6.2 $\pm$ 2.7 & +9.4 $\pm$ 2.0 & +2.5 $\pm$ 1.4 & +1.7 $\pm$ 1.5 & $-$0.3 $\pm$ 1.7\\
 & four answers only & +13.4 $\pm$ 3.5 & +6.1 $\pm$ 2.8 & +7.9 $\pm$ 2.1 & +1.2 $\pm$ 1.4 & +0.8 $\pm$ 1.6 & $-$0.6 $\pm$ 1.8\\
 & switching & +13.4 $\pm$ 3.5 & +6.1 $\pm$ 2.8 & +7.9 $\pm$ 2.1 & +1.2 $\pm$ 1.4 & +0.8 $\pm$ 1.6 & $-$0.6 $\pm$ 1.8\\
\addlinespace
\multicolumn{8}{l}{\emph{propensity law 1}}\\
on the curve & wedge inversion & +19.1 $\pm$ 3.3 & +17.3 $\pm$ 2.4 & +18.8 $\pm$ 1.7 & +15.5 $\pm$ 1.2 & +17.3 $\pm$ 1.4 & +16.6 $\pm$ 1.3\\
 & four answers only & $-$36.9 $\pm$ 3.4 & $-$38.8 $\pm$ 2.7 & $-$40.6 $\pm$ 2.3 & $-$41.7 $\pm$ 2.1 & $-$40.4 $\pm$ 3.0 & $-$39.4 $\pm$ 4.2\\
 & switching & $-$29.3 $\pm$ 3.5 & $-$28.4 $\pm$ 2.7 & $-$27.6 $\pm$ 2.3 & $-$27.5 $\pm$ 2.0 & $-$24.4 $\pm$ 2.9 & $-$17.3 $\pm$ 3.3\\
in the band & wedge inversion & +7.5 $\pm$ 3.5 & +5.9 $\pm$ 2.5 & +7.0 $\pm$ 1.8 & +6.9 $\pm$ 1.3 & +8.6 $\pm$ 1.4 & +8.0 $\pm$ 1.3\\
 & four answers only & $-$45.9 $\pm$ 3.4 & $-$47.2 $\pm$ 2.7 & $-$44.1 $\pm$ 2.3 & $-$44.3 $\pm$ 2.0 & $-$44.9 $\pm$ 2.9 & $-$40.3 $\pm$ 3.9\\
 & switching & $-$34.6 $\pm$ 3.5 & $-$36.4 $\pm$ 2.8 & $-$32.6 $\pm$ 2.4 & $-$29.6 $\pm$ 2.1 & $-$24.7 $\pm$ 2.9 & $-$20.6 $\pm$ 3.4\\
off the curve & wedge inversion & $-$6.6 $\pm$ 2.3 & $-$0.0 $\pm$ 1.7 & +3.3 $\pm$ 1.3 & +3.5 $\pm$ 0.9 & +2.9 $\pm$ 1.0 & +2.7 $\pm$ 1.1\\
 & four answers only & $-$22.0 $\pm$ 3.0 & $-$11.1 $\pm$ 2.1 & $-$5.6 $\pm$ 1.6 & $-$3.6 $\pm$ 1.1 & $-$3.5 $\pm$ 1.3 & $-$2.2 $\pm$ 1.4\\
 & switching & $-$22.0 $\pm$ 3.0 & $-$11.1 $\pm$ 2.1 & $-$5.6 $\pm$ 1.6 & $-$3.6 $\pm$ 1.1 & $-$3.5 $\pm$ 1.3 & $-$2.2 $\pm$ 1.4\\
low-entropy point & wedge inversion & +61.4 $\pm$ 3.1 & +71.0 $\pm$ 2.0 & +74.8 $\pm$ 1.3 & +73.7 $\pm$ 0.9 & +75.1 $\pm$ 1.1 & +74.5 $\pm$ 1.1\\
 & four answers only & +10.3 $\pm$ 4.1 & +10.9 $\pm$ 3.2 & +9.5 $\pm$ 2.4 & +5.4 $\pm$ 1.8 & +5.1 $\pm$ 2.1 & +4.2 $\pm$ 2.0\\
 & switching & +10.6 $\pm$ 4.1 & +10.9 $\pm$ 3.2 & +9.5 $\pm$ 2.4 & +5.4 $\pm$ 1.8 & +5.1 $\pm$ 2.1 & +4.2 $\pm$ 2.0\\
\addlinespace
\multicolumn{8}{l}{\emph{law 1 with doubled atoms}}\\
on the curve & wedge inversion & +19.1 $\pm$ 4.8 & +19.3 $\pm$ 3.3 & +16.3 $\pm$ 2.3 & +19.5 $\pm$ 1.7 & +19.0 $\pm$ 2.0 & +18.4 $\pm$ 1.8\\
 & four answers only & $-$44.4 $\pm$ 4.6 & $-$41.6 $\pm$ 3.3 & $-$45.6 $\pm$ 2.6 & $-$38.7 $\pm$ 2.3 & $-$46.2 $\pm$ 3.2 & $-$41.8 $\pm$ 4.1\\
 & switching & $-$32.8 $\pm$ 4.6 & $-$29.5 $\pm$ 3.3 & $-$29.2 $\pm$ 2.7 & $-$25.2 $\pm$ 2.3 & $-$28.7 $\pm$ 3.2 & $-$24.9 $\pm$ 4.0\\
in the band & wedge inversion & $-$1.4 $\pm$ 5.0 & +4.0 $\pm$ 3.4 & +8.1 $\pm$ 2.4 & +5.2 $\pm$ 1.7 & +6.4 $\pm$ 2.0 & +4.9 $\pm$ 1.9\\
 & four answers only & $-$53.8 $\pm$ 4.7 & $-$48.1 $\pm$ 3.4 & $-$44.0 $\pm$ 2.6 & $-$47.9 $\pm$ 2.2 & $-$47.5 $\pm$ 3.2 & $-$39.4 $\pm$ 4.0\\
 & switching & $-$43.9 $\pm$ 4.8 & $-$37.7 $\pm$ 3.5 & $-$32.9 $\pm$ 2.7 & $-$35.3 $\pm$ 2.3 & $-$34.0 $\pm$ 3.3 & $-$31.8 $\pm$ 4.1\\
off the curve & wedge inversion & $-$14.2 $\pm$ 2.9 & $-$6.7 $\pm$ 2.2 & +0.0 $\pm$ 1.7 & $-$0.7 $\pm$ 1.3 & +1.6 $\pm$ 1.5 & +4.3 $\pm$ 1.5\\
 & four answers only & $-$35.9 $\pm$ 4.0 & $-$23.1 $\pm$ 3.0 & $-$11.3 $\pm$ 2.1 & $-$9.8 $\pm$ 1.6 & $-$5.7 $\pm$ 1.8 & $-$1.4 $\pm$ 1.9\\
 & switching & $-$35.9 $\pm$ 4.0 & $-$23.1 $\pm$ 3.0 & $-$11.3 $\pm$ 2.1 & $-$9.8 $\pm$ 1.6 & $-$5.7 $\pm$ 1.8 & $-$1.4 $\pm$ 1.9\\
low-entropy point & wedge inversion & +69.3 $\pm$ 3.4 & +75.3 $\pm$ 2.6 & +73.8 $\pm$ 1.8 & +75.6 $\pm$ 1.2 & +73.5 $\pm$ 1.4 & +74.4 $\pm$ 1.5\\
 & four answers only & +8.6 $\pm$ 4.9 & +15.5 $\pm$ 4.1 & +8.5 $\pm$ 3.2 & +12.1 $\pm$ 2.3 & +5.3 $\pm$ 2.8 & +6.5 $\pm$ 2.9\\
 & switching & +9.1 $\pm$ 4.9 & +15.6 $\pm$ 4.1 & +8.5 $\pm$ 3.2 & +12.1 $\pm$ 2.3 & +5.3 $\pm$ 2.8 & +6.5 $\pm$ 2.9\\
\bottomrule
\end{tabular}

\end{table}

\begin{table}[!htbp]
  \centering
  \caption{Mean squared errors of triangle inversion and switching and their paired difference at the curve point, with one Monte Carlo standard error, in units of $10^{-3}\,\mathrm{nat}^2$.}
  \label{tab:sim-triangle}
  \small\setlength{\tabcolsep}{5pt}
  \begin{tabular}{llrrr}
\toprule
 & & \multicolumn{2}{c}{mean squared error} & paired difference\\
\cmidrule(lr){3-4}
law & $n$ & triangle & switching & triangle $-$ switching\\
\midrule
no propensity & 200 & 12.10 $\pm$ 0.48 & 10.47 $\pm$ 0.46 & +1.63 $\pm$ 0.37\\
 & 400 & 8.06 $\pm$ 0.31 & 7.11 $\pm$ 0.30 & +0.95 $\pm$ 0.30\\
 & 800 & 5.97 $\pm$ 0.20 & 4.91 $\pm$ 0.20 & +1.05 $\pm$ 0.23\\
 & 1600 & 5.17 $\pm$ 0.17 & 4.01 $\pm$ 0.16 & +1.16 $\pm$ 0.21\\
 & 3200 & 4.76 $\pm$ 0.23 & 3.02 $\pm$ 0.21 & +1.74 $\pm$ 0.30\\
 & 6400 & 4.80 $\pm$ 0.31 & 1.90 $\pm$ 0.20 & +2.89 $\pm$ 0.36\\
\addlinespace
propensity law 1 & 200 & 13.90 $\pm$ 0.60 & 12.75 $\pm$ 0.61 & +1.14 $\pm$ 0.42\\
 & 400 & 9.53 $\pm$ 0.38 & 7.93 $\pm$ 0.35 & +1.60 $\pm$ 0.32\\
 & 800 & 7.25 $\pm$ 0.24 & 5.99 $\pm$ 0.24 & +1.25 $\pm$ 0.27\\
 & 1600 & 6.10 $\pm$ 0.20 & 4.84 $\pm$ 0.20 & +1.26 $\pm$ 0.24\\
 & 3200 & 5.33 $\pm$ 0.26 & 3.98 $\pm$ 0.26 & +1.35 $\pm$ 0.35\\
 & 6400 & 4.85 $\pm$ 0.34 & 2.51 $\pm$ 0.27 & +2.35 $\pm$ 0.44\\
\addlinespace
law 1 with doubled atoms & 200 & 25.83 $\pm$ 1.14 & 22.47 $\pm$ 1.14 & +3.36 $\pm$ 0.51\\
 & 400 & 13.15 $\pm$ 0.54 & 11.67 $\pm$ 0.56 & +1.49 $\pm$ 0.43\\
 & 800 & 9.35 $\pm$ 0.35 & 7.99 $\pm$ 0.35 & +1.36 $\pm$ 0.32\\
 & 1600 & 6.80 $\pm$ 0.23 & 5.90 $\pm$ 0.24 & +0.91 $\pm$ 0.26\\
 & 3200 & 5.53 $\pm$ 0.29 & 4.99 $\pm$ 0.33 & +0.53 $\pm$ 0.37\\
 & 6400 & 4.86 $\pm$ 0.34 & 3.74 $\pm$ 0.34 & +1.12 $\pm$ 0.46\\
\bottomrule
\end{tabular}

\end{table}

\clearpage
\subsection{Archived judges}
\label{app:judges}

\paragraph{Archives.}
Both archives hold stored verdicts and are split into calibration and held-out prompts. In the first, each
SciQ item \citep{welbl2017crowdsourcing} has $36$ distinct strings, obtained from three candidate answers
phrased with $12$ templates, so that the three meanings are known by construction; $40$ prompts are used for
calibration and $80$ are held out. Five judges give a directed three-way label for every ordered pair of strings. Three are the public
checkpoints \nolinkurl{microsoft/deberta-large-mnli}, \nolinkurl{microsoft/deberta-v2-xlarge-mnli} and
\nolinkurl{roberta-large-mnli}, which are DeBERTa \citep{he2021deberta} and RoBERTa \citep{liu2019roberta} models
fine-tuned on MNLI \citep{williams2018broad}. The fourth is the public checkpoint
\nolinkurl{MoritzLaurer/DeBERTa-v3-large-mnli-fever-anli-ling-wanli}, a DeBERTa-v3-large model \citep{he2023debertav3} fine-tuned on MNLI,
FEVER \citep{thorne2018fever}, ANLI \citep{nie2020adversarial}, LingNLI \citep{parrish2021putting} and WANLI \citep{liu2022wanli}, and the fifth is Qwen2.5-14B-Instruct. This judge is given the question and asked, with greedy decoding, whether the first answer semantically entails the second; it replies with one of the three labels, and a reply that names none counts as neutral.
Under the \emph{strict} rule two strings are equivalent when both directions are labeled
entailment, and under the \emph{lenient} rule when neither direction is a contradiction and not both are neutral.
In the second archive, Llama-3.1-8B-Instruct generated $30$ answers to each of $400$ TriviaQA prompts
\citep{joshi2017triviaqa}; the first $150$ are used for calibration and $250$ are held out. The answers were sampled at temperature $1$ with top-$p$ equal to $1$ and at most $32$ tokens, from a prompt that asks for a short answer of a few words. Four judges give
symmetric binary verdicts: Qwen2.5-0.5B-Instruct, Qwen2.5-3B-Instruct, Llama-3.1-8B-Instruct, and bidirectional
entailment under DeBERTa-large-MNLI. The three language models are asked, with greedy decoding, whether the two answers mean the same thing when read as answers to the question, and a pair is equivalent when the reply begins with yes. DeBERTa-large-MNLI declares a pair equivalent when entailment is its most likely label in both directions, with the question prepended to each answer. Meanings are the groups of a reference partition of the $30$ answers, from
Qwen3.8-27B or from gpt-oss-120b \citep{openai2025gptoss}. Each reference model receives the question and the $30$ numbered answers and returns a partition into groups with the same meaning when read as answers to the question. Qwen3.8-27B runs with thinking enabled at reasoning effort xhigh and gpt-oss-120b at reasoning effort high, both at temperature $1$. Strings are compared literally, or after normalization, which lowercases,
removes punctuation and articles, and collapses white space.

\paragraph{The diagnostic.}
Within a prompt, a center pair $(i,i')$ consists of two answers with the same meaning and different strings. A
partner $j$ is an answer other than the centers whose string differs from both, and $D_j:=A_{ij}-A_{i'j}$. Under
the model, given all meanings and propensities, $\E[D_j\mid Z,b]=\Delta(b_i-b_{i'})$, because the two indicators
agree, and for two partners $j\ne k$ the four verdicts are independent, so
$\E[D_jD_k\mid Z,b]=\Delta^2(b_i-b_{i'})^2$. As $b_i$ and $b_{i'}$ are independent with mean zero given the
common meaning $c$,
\[
  \E\big[\tfrac12D_jD_k\mid\text{meanings}\big]=\Delta^2\Var(b\mid Z=c),
\]
whatever the meanings of $j$ and $k$. The archives select center pairs and partners by their strings, so the null
hypothesis of the diagnostic is conditional: given the archived strings and all meanings and propensities, the
four verdicts are independent with the probabilities of \cref{sec:model}. Under this null the conditional mean of
$\tfrac12D_jD_k$ is $\tfrac12\Delta^2(b_i-b_{i'})^2$ for every partner pair of a fixed center pair, so strata that
share the center pairs and their weights have equal expected averages; the selected centers need not be
representative. Partner pairs $(j,k)$ with different strings fall into three strata: both
partners have the meaning of the centers (ss), exactly one has (sd), neither has (dd). The value of a center pair
in a stratum is the average of $\tfrac12D_jD_k$ over the partner pairs of that stratum, and a center pair is eligible
when every stratum contains a partner pair. The value of a prompt is the unweighted average over its eligible
center pairs, prompts without an eligible center pair are dropped, and $T_{\mathrm{ss}}$, $T_{\mathrm{sd}}$,
$T_{\mathrm{dd}}$ are the unweighted averages over prompts. The three strata thus share the center pairs and the
weights, and the null predicts equal expectations of $T_{\mathrm{ss}}$, $T_{\mathrm{sd}}$ and $T_{\mathrm{dd}}$
even when the conditional variance depends on the meaning. Intervals are $95\%$ percentile intervals from $2000$ bootstrap resamples of
prompts, with the calibration held fixed. They treat the prompts of an archive as independent draws from a
population of prompts and are intervals for the expectation, over that population, of a contrast or of a
difference of two contrasts. The null of the diagnostic specifies the verdicts within a prompt and not the
sampling of prompts, so an interval of a difference of two contrasts above zero is evidence against the equality of strata under this additional assumption and is not a test calibrated by the null alone. On the calibration prompts, $\hat q$ is the fraction of equivalent
verdicts among pairs of distinct strings with different meanings, and $\hat\Delta$ the corresponding fraction for
equal meanings minus $\hat q$. These rates are conditional on distinct strings and need not equal the rates $q$
and $q+\Delta$ of unselected pairs.

\paragraph{Proof of \cref{prop:wording}.}
The values of $q+\Delta k$ are probabilities when $q\ge0$ and $q+\Delta/p\le1$ for $k_\times$, and when
$q\ge p\Delta$ and $q+(2-p)\Delta\le1$ for $k_+$. (i) The wordings are independent of the meanings and
$\Prob(W_i=W_j)=p$, so $\E[A_{ij}\mid Z_i,Z_j]$ is $q+(\Delta/p)\,p\,x_{ij}$ under $k_\times$ and
$q+\Delta(x_{ij}+p-p)$ under $k_+$. (ii) Given all labels, $D_j$ and $D_k$ are independent. Since $Z_i=Z_{i'}=c$,
\[
  \E[D_j\mid\text{labels}]=\begin{cases}(\Delta/p)\,\ind\{Z_j=c\}\,(y_{ij}-y_{i'j})&\text{under }k_\times,\\
  \Delta\,(y_{ij}-y_{i'j})&\text{under }k_+,\end{cases}
\]
because the terms $x_{ij}$ and $x_{i'j}$ cancel in the second case. Under $k_\times$ the product of the two
conditional means vanishes if $Z_j\ne c$ or $Z_k\ne c$. In the remaining cases the average of
$(y_{ij}-y_{i'j})(y_{ik}-y_{i'k})$ over the independent wordings $W_j$ and $W_k$ is
$(\vartheta_{W_i}-\vartheta_{W_{i'}})^2$, and the mean of this over the independent wordings $W_i$, $W_{i'}$ is
$2\Var(\vartheta_{W_1})=2\big(P_3(\vartheta)-p^2\big)=2v$, which gives the two values. (iii) Both kernels are
symmetric in $(x,y)$, so the law of the verdicts depends on the labels only through the events $\{Z_i=Z_j\}$ and
$\{W_i=W_j\}$, symmetrically. Exchanging the two coordinates of every pair exchanges these events and turns
i.i.d.\ pairs with law $\theta\otimes\vartheta$ into i.i.d.\ pairs with law $\vartheta\otimes\theta$. Under the
common law of the verdicts,
$(\hH-H(\theta))^2+(\hH-H(\vartheta))^2\ge\tfrac12\big(H(\theta)-H(\vartheta)\big)^2$ pointwise. \qed

For $k_+$, the decomposition
$y_{ij}-p=(\vartheta_{W_i}-p)+(\vartheta_{W_j}-p)+\big(y_{ij}-\vartheta_{W_i}-\vartheta_{W_j}+p\big)$ exhibits the
additive part $b_i=\vartheta_{W_i}-p$, which has mean zero and is independent of the meaning, and an interaction
whose mean given either wording is zero. The variance of $y_{ij}$ is $p(1-p)$, which for $p=1-2s$ is
$2s(1-2s)$. The variance $v$ is positive unless $\vartheta$ is uniform on its support. Part (ii) concerns four
fixed answers. The statistic of the archives selects partners whose strings differ from those of the centers and
from each other, which can change the distribution of the wordings in each stratum. If strings are distinct by
design, this selection is vacuous and the eligibility of a center pair depends on the meanings only. Then,
conditional on the meanings and averaging over the i.i.d.\ wordings, the three eligible stratum averages have
equal expectations under $k_+$.

Each row is read by a rule fixed before the run, where \emph{positive} means that the interval lies above zero.
A row is \emph{unresolved} when $T_{\mathrm{ss}}$ is not positive; otherwise it is \emph{ordered} when
$T_{\mathrm{ss}}-T_{\mathrm{sd}}$ or $T_{\mathrm{ss}}-T_{\mathrm{dd}}$ is positive; otherwise it is \emph{all
positive} when all three contrasts are positive and the intervals of the three differences contain zero.

\paragraph{Primary rows.}
The nine primary rows are the five judges on SciQ under the strict rule and the four judges on TriviaQA with
literal strings and the Qwen3.8-27B reference. All nine are ordered, and in all nine
both $T_{\mathrm{ss}}-T_{\mathrm{sd}}$ and $T_{\mathrm{ss}}-T_{\mathrm{dd}}$ are positive. The SciQ rows share
$80$ templated prompts. The TriviaQA rows share $55$ eligible prompts, of which $9$ have at most three observed reference groups. On these nine the post hoc point estimates of \cref{tab:judges-subset} differ in sign
between judges, and only for Qwen2.5-3B-Instruct is $T_{\mathrm{ss}}$ above both other point estimates. On the scale of a variance, $T_{\mathrm{ss}}/\hat\Delta^2$ is between $0.005$ and $0.052$ on SciQ
and between $0.031$ and $0.117$ on TriviaQA, where $\hat\Delta$ comes from calibration pairs with distinct
strings. The last column of \cref{tab:judges-primary} is the plug-in bound
$B_{\max}:=\min\{\hat q,1-\hat q-\hat\Delta\}/(2\hat\Delta)$, the largest $B$ for which condition \RR{} holds at
the calibrated values and hence the whole class $\cPB$ is feasible. It carries no confidence statement and is not
an estimate of the support of the propensity of a judge.

\begin{table}[ht]
  \centering
  \caption{Post hoc point estimates on the $9$ of the $55$ eligible TriviaQA prompts, literal strings, that have
  at most three observed groups under the Qwen3.8-27B reference. No intervals are given and the rows are not
  classified.}
  \label{tab:judges-subset}
  \small\setlength{\tabcolsep}{5pt}
  \begin{tabular}{lrrrc}
\toprule
judge & $10^3T_{\mathrm{ss}}$ & $10^3T_{\mathrm{sd}}$ & $10^3T_{\mathrm{dd}}$ & prompts with a nonzero contrast (ss / sd / dd)\\
\midrule
Qwen2.5-0.5B-Instruct & +15.36 & +9.49 & +17.47 & 3 / 3 / 4\\
Qwen2.5-3B-Instruct & +5.74 & +0.00 & +0.00 & 4 / 0 / 0\\
Llama-3.1-8B-Instruct & +0.00 & +0.00 & +5.48 & 0 / 0 / 4\\
DeBERTa-large-MNLI & $-$27.77 & +0.00 & +0.00 & 5 / 0 / 0\\
\bottomrule
\end{tabular}

\end{table}

\paragraph{Sensitivity.}
\Cref{tab:judges-sensitivity} gives the rows under the lenient rule on SciQ, under string normalization, and
under the gpt-oss-120b reference, and \cref{tab:judges-sensitivity-diff} the paired differences that, with the contrasts, decide their
readings. With the Qwen3.8-27B reference and normalized strings, $28$ prompts remain
eligible and none of the four rows is ordered: two are unresolved and two are all positive. With the gpt-oss-120b
reference all four rows are ordered for literal strings, and for normalized strings, $32$ prompts remain and two
rows are ordered.

Under the Qwen3.8-27B reference, the $28$ prompts eligible under normalization form a subset of the $55$
eligible with literal strings, and the other $27$ have no eligible center pair after normalization.
\Cref{tab:judges-common} decomposes this change across literal strings on all $55$ prompts, literal strings on
the $28$ common prompts and normalized strings on the same $28$, with paired differences from the same $2000$
prompt resamples. Restricting literal strings to the $28$ prompts changes the prompt set and the sample size
together: Qwen2.5-0.5B-Instruct moves from ordered to unresolved, while the other three judges stay ordered. On
the fixed $28$ prompts, with the reference groups and stored verdicts unchanged, normalization leaves
Qwen2.5-0.5B-Instruct unresolved, with paired intervals above zero for $T_{\mathrm{dd}}$ and below zero for
$T_{\mathrm{ss}}-T_{\mathrm{dd}}$. On the same $28$ prompts, DeBERTa-large-MNLI moves to unresolved, and
$10^3T_{\mathrm{ss}}$, $10^3(T_{\mathrm{ss}}-T_{\mathrm{sd}})$ and $10^3(T_{\mathrm{ss}}-T_{\mathrm{dd}})$ fall
by $23.04$, $23.10$ and $23.04$, with intervals below zero. For Qwen2.5-3B-Instruct and Llama-3.1-8B-Instruct,
normalization on the $28$ prompts moves the reading from ordered to all positive while all six paired intervals of each judge
contain zero, three of those for Llama-3.1-8B-Instruct at an endpoint equal to zero before rounding. For these two
judges the decomposition locates the step at which the reading changes, without establishing either a nonzero change in
any quantity or equality of the three strata.

\begin{table}[tp]
  \centering
  \caption{Sensitivity rows: contrasts $10^3T$ with $95\%$ prompt-bootstrap intervals and the reading of each
  row.}
  \label{tab:judges-sensitivity}
  \footnotesize\setlength{\tabcolsep}{5pt}
  \begin{tabular}{lrrrl}
\toprule
judge & $10^3T_{\mathrm{ss}}$ & $10^3T_{\mathrm{sd}}$ & $10^3T_{\mathrm{dd}}$ & reading\\
\midrule
\multicolumn{5}{l}{\emph{SciQ, lenient rule (80 prompts)}}\\
DeBERTa-large-MNLI & +0.75 & +0.07 & +0.86 & ordered\\
 & [+0.47, +1.10] & [+0.02, +0.13] & [+0.34, +1.49] & \\
DeBERTa-v2-xlarge-MNLI & +5.78 & +0.19 & +0.81 & ordered\\
 & [+5.13, +6.40] & [+0.06, +0.35] & [+0.31, +1.38] & \\
DeBERTa-v3-large NLI & +22.46 & +0.08 & +0.31 & ordered\\
 & [+21.38, +23.67] & [$-$0.08, +0.31] & [+0.03, +0.66] & \\
RoBERTa-large-MNLI & +0.76 & +0.01 & +1.47 & unresolved\\
 & [+0.00, +1.86] & [+0.00, +0.01] & [+0.62, +2.50] & \\
Qwen2.5-14B-Instruct & +2.96 & $-$0.01 & +0.01 & ordered\\
 & [+1.69, +4.36] & [$-$0.04, +0.00] & [+0.00, +0.03] & \\
\addlinespace
\multicolumn{5}{l}{\emph{TriviaQA, Qwen3.8-27B reference, normalized strings (28 prompts)}}\\
Qwen2.5-0.5B-Instruct & +19.79 & +15.33 & +13.68 & unresolved\\
 & [$-$9.56, +55.81] & [+2.05, +32.72] & [+3.69, +26.45] & \\
Qwen2.5-3B-Instruct & +13.61 & +5.16 & +7.20 & all positive\\
 & [+0.15, +27.29] & [+0.14, +11.89] & [+0.41, +16.26] & \\
Llama-3.1-8B-Instruct & +18.05 & +6.23 & +7.71 & all positive\\
 & [+3.42, +35.41] & [+0.46, +15.94] & [+1.07, +15.60] & \\
DeBERTa-large-MNLI & $-$2.12 & +0.93 & +0.52 & unresolved\\
 & [$-$41.98, +31.56] & [+0.00, +2.44] & [+0.00, +1.55] & \\
\addlinespace
\multicolumn{5}{l}{\emph{TriviaQA, gpt-oss-120b reference, literal strings (53 prompts)}}\\
Qwen2.5-0.5B-Instruct & +22.16 & +9.11 & +7.68 & ordered\\
 & [+7.44, +42.95] & [+2.62, +18.67] & [+2.73, +13.69] & \\
Qwen2.5-3B-Instruct & +16.33 & +3.02 & +2.01 & ordered\\
 & [+8.08, +25.97] & [+0.47, +7.34] & [+0.21, +4.34] & \\
Llama-3.1-8B-Instruct & +11.55 & +2.60 & +4.00 & ordered\\
 & [+4.81, +19.07] & [+0.89, +4.71] & [+1.18, +7.12] & \\
DeBERTa-large-MNLI & +24.78 & +0.47 & +0.18 & ordered\\
 & [+1.07, +45.16] & [$-$0.57, +1.80] & [+0.00, +0.54] & \\
\addlinespace
\multicolumn{5}{l}{\emph{TriviaQA, gpt-oss-120b reference, normalized strings (32 prompts)}}\\
Qwen2.5-0.5B-Instruct & +16.53 & +12.01 & +11.98 & unresolved\\
 & [$-$7.31, +48.37] & [$-$0.02, +28.68] & [+2.96, +23.28] & \\
Qwen2.5-3B-Instruct & +15.55 & +5.34 & +3.15 & ordered\\
 & [+4.36, +27.88] & [+0.02, +13.86] & [+0.33, +6.76] & \\
Llama-3.1-8B-Instruct & +15.29 & +4.66 & +5.23 & ordered\\
 & [+5.31, +27.69] & [+1.38, +8.43] & [+0.21, +9.88] & \\
DeBERTa-large-MNLI & $-$0.35 & +0.40 & +0.30 & unresolved\\
 & [$-$34.70, +27.63] & [$-$0.48, +1.70] & [+0.00, +0.88] & \\
\bottomrule
\end{tabular}

\end{table}

\begin{table}[tp]
  \centering
  \caption{Sensitivity rows: the three paired differences of contrasts with their $95\%$ prompt-bootstrap
  intervals, which, together with the intervals of the contrasts in \cref{tab:judges-sensitivity}, decide its readings.}
  \label{tab:judges-sensitivity-diff}
  \footnotesize\setlength{\tabcolsep}{5pt}
  \begin{tabular}{lrrr}
\toprule
judge & $10^3(T_{\mathrm{ss}}-T_{\mathrm{sd}})$ & $10^3(T_{\mathrm{ss}}-T_{\mathrm{dd}})$ & $10^3(T_{\mathrm{sd}}-T_{\mathrm{dd}})$\\
\midrule
\multicolumn{4}{l}{\emph{SciQ, lenient rule (80 prompts)}}\\
DeBERTa-large-MNLI & +0.68 & $-$0.10 & $-$0.79\\
 & [+0.40, +1.02] & [$-$0.77, +0.53] & [$-$1.40, $-$0.29]\\
DeBERTa-v2-xlarge-MNLI & +5.59 & +4.97 & $-$0.62\\
 & [+4.93, +6.20] & [+4.10, +5.79] & [$-$1.08, $-$0.23]\\
DeBERTa-v3-large NLI & +22.38 & +22.15 & $-$0.22\\
 & [+21.27, +23.57] & [+20.96, +23.39] & [$-$0.48, $-$0.03]\\
RoBERTa-large-MNLI & +0.75 & $-$0.71 & $-$1.46\\
 & [+0.00, +1.85] & [$-$2.05, +0.76] & [$-$2.49, $-$0.61]\\
Qwen2.5-14B-Instruct & +2.97 & +2.95 & $-$0.02\\
 & [+1.69, +4.39] & [+1.69, +4.35] & [$-$0.06, +0.00]\\
\addlinespace
\multicolumn{4}{l}{\emph{TriviaQA, Qwen3.8-27B reference, normalized strings (28 prompts)}}\\
Qwen2.5-0.5B-Instruct & +4.46 & +6.12 & +1.65\\
 & [$-$17.73, +26.34] & [$-$20.60, +35.93] & [$-$10.05, +12.41]\\
Qwen2.5-3B-Instruct & +8.44 & +6.41 & $-$2.04\\
 & [$-$7.45, +23.88] & [$-$10.93, +22.88] & [$-$5.03, +0.12]\\
Llama-3.1-8B-Instruct & +11.82 & +10.34 & $-$1.47\\
 & [$-$0.34, +28.38] & [$-$3.04, +27.52] & [$-$5.70, +3.39]\\
DeBERTa-large-MNLI & $-$3.05 & $-$2.64 & +0.41\\
 & [$-$42.74, +30.60] & [$-$42.52, +30.91] & [$-$0.03, +1.02]\\
\addlinespace
\multicolumn{4}{l}{\emph{TriviaQA, gpt-oss-120b reference, literal strings (53 prompts)}}\\
Qwen2.5-0.5B-Instruct & +13.06 & +14.49 & +1.43\\
 & [+1.55, +26.00] & [+0.11, +31.38] & [$-$3.67, +7.37]\\
Qwen2.5-3B-Instruct & +13.31 & +14.32 & +1.01\\
 & [+5.69, +22.11] & [+6.32, +23.36] & [$-$0.88, +3.56]\\
Llama-3.1-8B-Instruct & +8.94 & +7.55 & $-$1.40\\
 & [+2.88, +15.89] & [$-$0.33, +16.06] & [$-$4.67, +1.89]\\
DeBERTa-large-MNLI & +24.32 & +24.60 & +0.28\\
 & [+0.40, +44.95] & [+0.83, +45.00] & [$-$0.62, +1.47]\\
\addlinespace
\multicolumn{4}{l}{\emph{TriviaQA, gpt-oss-120b reference, normalized strings (32 prompts)}}\\
Qwen2.5-0.5B-Instruct & +4.53 & +4.55 & +0.02\\
 & [$-$14.13, +25.43] & [$-$16.48, +29.86] & [$-$10.63, +10.32]\\
Qwen2.5-3B-Instruct & +10.21 & +12.40 & +2.19\\
 & [+0.10, +20.63] & [+1.44, +23.72] & [$-$2.04, +7.87]\\
Llama-3.1-8B-Instruct & +10.63 & +10.06 & $-$0.57\\
 & [+1.72, +22.10] & [$-$0.09, +22.23] & [$-$4.50, +4.11]\\
DeBERTa-large-MNLI & $-$0.75 & $-$0.65 & +0.10\\
 & [$-$34.89, +27.13] & [$-$34.76, +27.42] & [$-$0.49, +0.87]\\
\bottomrule
\end{tabular}

\end{table}

\begin{table}[tp]
  \centering
  \caption{TriviaQA under the Qwen3.8-27B reference on all $55$ prompts eligible with literal strings and on the $28$ prompts also eligible under string normalization. Entries are contrasts and differences of contrasts, multiplied by $10^3$, with $95\%$ prompt-bootstrap intervals. The last column is the paired change on the $28$ common prompts, normalized minus literal.}
  \label{tab:judges-common}
  \footnotesize\setlength{\tabcolsep}{4.5pt}
  \begin{tabular}{lrrrr}
\toprule
 & literal & literal & normalized & normalized $-$ literal\\
quantity & (55 prompts) & (common 28) & (common 28) & (common 28)\\
\midrule
\multicolumn{5}{l}{\emph{Qwen2.5-0.5B-Instruct}}\\
$10^3T_{\mathrm{ss}}$ & +25.98 [+10.18, +47.08] & +23.59 [$-$0.21, +58.42] & +19.79 [$-$9.56, +55.81] & $-$3.79 [$-$12.23, +1.81]\\
$10^3T_{\mathrm{sd}}$ & +10.98 [+3.70, +21.16] & +16.00 [+3.81, +33.04] & +15.33 [+2.05, +32.72] & $-$0.67 [$-$5.74, +3.46]\\
$10^3T_{\mathrm{dd}}$ & +10.92 [+5.04, +17.96] & +11.08 [+2.89, +21.16] & +13.68 [+3.69, +26.45] & +2.60 [+0.28, +6.01]\\
$10^3(T_{\mathrm{ss}}-T_{\mathrm{sd}})$ & +15.00 [+3.24, +28.65] & +7.59 [$-$7.84, +26.85] & +4.46 [$-$17.73, +26.34] & $-$3.12 [$-$12.63, +4.53]\\
$10^3(T_{\mathrm{ss}}-T_{\mathrm{dd}})$ & +15.06 [+1.30, +32.48] & +12.51 [$-$8.03, +40.78] & +6.12 [$-$20.60, +35.93] & $-$6.39 [$-$14.88, $-$0.82]\\
$10^3(T_{\mathrm{sd}}-T_{\mathrm{dd}})$ & +0.06 [$-$5.02, +5.83] & +4.92 [$-$2.79, +14.77] & +1.65 [$-$10.05, +12.41] & $-$3.27 [$-$10.53, +0.71]\\
reading & ordered & unresolved & unresolved & \\
\addlinespace
\multicolumn{5}{l}{\emph{Qwen2.5-3B-Instruct}}\\
$10^3T_{\mathrm{ss}}$ & +15.65 [+6.62, +26.21] & +16.08 [+7.40, +26.46] & +13.61 [+0.15, +27.29] & $-$2.47 [$-$13.83, +6.57]\\
$10^3T_{\mathrm{sd}}$ & +2.17 [+0.42, +4.98] & +3.85 [+0.48, +9.28] & +5.16 [+0.14, +11.89] & +1.31 [$-$0.75, +4.73]\\
$10^3T_{\mathrm{dd}}$ & +3.13 [+0.24, +7.70] & +6.06 [+0.41, +15.07] & +7.20 [+0.41, +16.26] & +1.14 [$-$0.88, +4.23]\\
$10^3(T_{\mathrm{ss}}-T_{\mathrm{sd}})$ & +13.48 [+4.45, +24.67] & +12.23 [+1.42, +23.79] & +8.44 [$-$7.45, +23.88] & $-$3.79 [$-$16.50, +6.44]\\
$10^3(T_{\mathrm{ss}}-T_{\mathrm{dd}})$ & +12.52 [+2.85, +24.30] & +10.01 [$-$3.64, +23.20] & +6.41 [$-$10.93, +22.88] & $-$3.61 [$-$15.97, +6.61]\\
$10^3(T_{\mathrm{sd}}-T_{\mathrm{dd}})$ & $-$0.96 [$-$2.89, +0.39] & $-$2.21 [$-$5.80, +0.39] & $-$2.04 [$-$5.03, +0.12] & +0.18 [$-$0.68, +1.12]\\
reading & ordered & ordered & all positive & \\
\addlinespace
\multicolumn{5}{l}{\emph{Llama-3.1-8B-Instruct}}\\
$10^3T_{\mathrm{ss}}$ & +17.45 [+8.39, +28.27] & +19.26 [+4.61, +37.03] & +18.05 [+3.42, +35.41] & $-$1.21 [$-$3.24, +0.00]\\
$10^3T_{\mathrm{sd}}$ & +2.24 [$-$1.79, +7.50] & +5.88 [+0.43, +15.30] & +6.23 [+0.46, +15.94] & +0.36 [+0.00, +1.07]\\
$10^3T_{\mathrm{dd}}$ & +5.53 [+1.56, +10.38] & +7.61 [+1.09, +15.61] & +7.71 [+1.07, +15.60] & +0.10 [$-$0.68, +0.97]\\
$10^3(T_{\mathrm{ss}}-T_{\mathrm{sd}})$ & +15.21 [+6.62, +25.66] & +13.38 [+1.58, +29.72] & +11.82 [$-$0.34, +28.38] & $-$1.57 [$-$4.31, +0.00]\\
$10^3(T_{\mathrm{ss}}-T_{\mathrm{dd}})$ & +11.92 [+3.24, +22.40] & +11.65 [$-$1.31, +28.62] & +10.34 [$-$3.04, +27.52] & $-$1.31 [$-$4.15, +0.49]\\
$10^3(T_{\mathrm{sd}}-T_{\mathrm{dd}})$ & $-$3.29 [$-$7.96, +0.43] & $-$1.73 [$-$5.77, +2.96] & $-$1.47 [$-$5.70, +3.39] & +0.26 [$-$0.32, +0.83]\\
reading & ordered & ordered & all positive & \\
\addlinespace
\multicolumn{5}{l}{\emph{DeBERTa-large-MNLI}}\\
$10^3T_{\mathrm{ss}}$ & +32.13 [+7.09, +58.77] & +20.93 [+4.35, +37.12] & $-$2.12 [$-$41.98, +31.56] & $-$23.04 [$-$54.46, $-$0.75]\\
$10^3T_{\mathrm{sd}}$ & +0.45 [+0.00, +1.27] & +0.88 [+0.00, +2.39] & +0.93 [+0.00, +2.44] & +0.05 [+0.00, +0.16]\\
$10^3T_{\mathrm{dd}}$ & +0.27 [+0.00, +0.79] & +0.52 [+0.00, +1.55] & +0.52 [+0.00, +1.55] & +0.00 [+0.00, +0.00]\\
$10^3(T_{\mathrm{ss}}-T_{\mathrm{sd}})$ & +31.67 [+6.56, +58.37] & +20.05 [+3.58, +36.15] & $-$3.05 [$-$42.74, +30.60] & $-$23.10 [$-$54.51, $-$0.75]\\
$10^3(T_{\mathrm{ss}}-T_{\mathrm{dd}})$ & +31.86 [+6.78, +58.51] & +20.40 [+3.85, +36.45] & $-$2.64 [$-$42.52, +30.91] & $-$23.04 [$-$54.46, $-$0.75]\\
$10^3(T_{\mathrm{sd}}-T_{\mathrm{dd}})$ & +0.19 [$-$0.01, +0.50] & +0.35 [$-$0.03, +0.94] & +0.41 [$-$0.03, +1.02] & +0.05 [+0.00, +0.16]\\
reading & ordered & ordered & unresolved & \\
\bottomrule
\end{tabular}

\end{table}

\paragraph{Entropy comparison.}
This analysis is separate from the diagnostic. The target is the empirical reference entropy of the $30$ sampled
answers, that is, the entropy of the group proportions of the reference partition. Of the $250$ held-out TriviaQA
prompts, $138$ have at most three observed groups under the Qwen3.8-27B reference; $86$ of these have one group,
hence zero reference entropy, and $9$ also belong to the $55$ prompts of the diagnostic. Under the gpt-oss-120b
reference the corresponding numbers are $125$ and $62$. Five methods are compared: wedge inversion, the
four-answer estimator, switching, deduplicated clustering and a constant. The first three are applied to the
verdicts on the $30$ answers, with $(\hat q,\hat\Delta)$ calibrated on all pairs of answers of the calibration
prompts, identical strings included. Deduplicated clustering merges identical strings, lets each string in order
of first appearance join the first cluster whose representative the judge declares equivalent to it, and returns
the entropy of the cluster proportions. The constant is the mean reference entropy of the calibration prompts with
at most three groups. The calibration and
the constant are fitted under the Qwen3.8-27B reference and are reused when the gpt-oss-120b reference defines the
targets and the cohort. Under the all-pair
calibration, $\hat\Delta$ is between $0.69$ and $0.91$, so that $30\hat\Delta^2$ is between $14.5$ and $24.8$.

On the $138$ prompts the three moment estimators of one judge differ by at most $0.006$ nat in root mean squared
error (\cref{tab:entropy}). For the two Qwen2.5 judges both baselines have a smaller mean squared error than
switching, with intervals below zero: the root mean squared errors are $0.218$ nat for the constant, $0.294$ and
$0.226$ nat for clustering, and $0.372$ and $0.433$ nat for switching. For the other two judges the intervals
include zero.

\begin{table}[p]
  \centering
  \caption{Entropy comparison on held-out TriviaQA prompts, by reference partition and number of observed groups.
  The target is the reference entropy of the $30$ sampled answers. The paired differences are baseline minus
  switching, with $95\%$ prompt-bootstrap intervals; a negative difference favors the baseline.}
  \label{tab:entropy}
  \footnotesize\setlength{\tabcolsep}{4pt}
  \begin{tabular}{lrrrrrrr}
\toprule
 & \multicolumn{5}{c}{root mean squared error (nat)} & \multicolumn{2}{c}{difference of mean squared errors (nat$^2$)}\\
\cmidrule(lr){2-6}\cmidrule(lr){7-8}
judge & wedge & four only & switching & clustering & constant & clustering $-$ switching & constant $-$ switching\\
\midrule
\multicolumn{8}{l}{\emph{Qwen3.8-27B reference, at most three groups (138 prompts)}}\\
Qwen2.5-0.5B-Instruct & 0.372 & 0.371 & 0.372 & 0.294 & 0.218 & $-$0.0515 & $-$0.0906\\
 &  &  &  &  &  & [$-$0.1004, $-$0.0096] & [$-$0.1480, $-$0.0442]\\
Qwen2.5-3B-Instruct & 0.434 & 0.433 & 0.433 & 0.226 & 0.218 & $-$0.1361 & $-$0.1398\\
 &  &  &  &  &  & [$-$0.1970, $-$0.0762] & [$-$0.2063, $-$0.0738]\\
Llama-3.1-8B-Instruct & 0.206 & 0.201 & 0.203 & 0.213 & 0.218 & +0.0040 & +0.0064\\
 &  &  &  &  &  & [$-$0.0195, +0.0214] & [$-$0.0170, +0.0260]\\
DeBERTa-large-MNLI & 0.170 & 0.166 & 0.166 & 0.173 & 0.218 & +0.0024 & +0.0199\\
 &  &  &  &  &  & [$-$0.0018, +0.0071] & [$-$0.0076, +0.0463]\\
\addlinespace
\multicolumn{8}{l}{\emph{Qwen3.8-27B reference, two or three groups (52 prompts)}}\\
Qwen2.5-0.5B-Instruct & 0.422 & 0.421 & 0.422 & 0.391 & 0.329 & $-$0.0254 & $-$0.0703\\
 &  &  &  &  &  & [$-$0.0911, +0.0409] & [$-$0.1442, $-$0.0046]\\
Qwen2.5-3B-Instruct & 0.416 & 0.414 & 0.414 & 0.329 & 0.329 & $-$0.0635 & $-$0.0637\\
 &  &  &  &  &  & [$-$0.1230, $-$0.0084] & [$-$0.1424, +0.0136]\\
Llama-3.1-8B-Instruct & 0.300 & 0.289 & 0.293 & 0.346 & 0.329 & +0.0341 & +0.0222\\
 &  &  &  &  &  & [+0.0085, +0.0648] & [$-$0.0125, +0.0613]\\
DeBERTa-large-MNLI & 0.195 & 0.192 & 0.192 & 0.203 & 0.329 & +0.0045 & +0.0712\\
 &  &  &  &  &  & [$-$0.0057, +0.0173] & [+0.0166, +0.1340]\\
\addlinespace
\multicolumn{8}{l}{\emph{gpt-oss-120b reference, at most three groups (125 prompts)}}\\
Qwen2.5-0.5B-Instruct & 0.355 & 0.354 & 0.356 & 0.288 & 0.223 & $-$0.0437 & $-$0.0766\\
 &  &  &  &  &  & [$-$0.0949, +0.0117] & [$-$0.1292, $-$0.0264]\\
Qwen2.5-3B-Instruct & 0.443 & 0.441 & 0.441 & 0.265 & 0.223 & $-$0.1245 & $-$0.1451\\
 &  &  &  &  &  & [$-$0.1975, $-$0.0493] & [$-$0.2132, $-$0.0820]\\
Llama-3.1-8B-Instruct & 0.228 & 0.225 & 0.227 & 0.262 & 0.223 & +0.0174 & $-$0.0016\\
 &  &  &  &  &  & [$-$0.0067, +0.0497] & [$-$0.0194, +0.0164]\\
DeBERTa-large-MNLI & 0.225 & 0.223 & 0.223 & 0.262 & 0.223 & +0.0187 & +0.0000\\
 &  &  &  &  &  & [$-$0.0021, +0.0565] & [$-$0.0233, +0.0242]\\
\addlinespace
\multicolumn{8}{l}{\emph{gpt-oss-120b reference, two or three groups (63 prompts)}}\\
Qwen2.5-0.5B-Instruct & 0.365 & 0.363 & 0.366 & 0.365 & 0.297 & $-$0.0002 & $-$0.0456\\
 &  &  &  &  &  & [$-$0.0651, +0.0750] & [$-$0.1060, +0.0107]\\
Qwen2.5-3B-Instruct & 0.421 & 0.418 & 0.418 & 0.363 & 0.297 & $-$0.0431 & $-$0.0866\\
 &  &  &  &  &  & [$-$0.1308, +0.0509] & [$-$0.1555, $-$0.0289]\\
Llama-3.1-8B-Instruct & 0.322 & 0.316 & 0.319 & 0.370 & 0.297 & +0.0345 & $-$0.0140\\
 &  &  &  &  &  & [$-$0.0127, +0.0991] & [$-$0.0483, +0.0199]\\
DeBERTa-large-MNLI & 0.264 & 0.263 & 0.263 & 0.326 & 0.297 & +0.0367 & +0.0188\\
 &  &  &  &  &  & [$-$0.0049, +0.1117] & [$-$0.0146, +0.0562]\\
\bottomrule
\end{tabular}

\end{table}

\paragraph{Weak-signal configurations.}
On the same $30$ sampled answers per prompt and fixed pair order, the $150$ TriviaQA calibration prompts are split
into $30$ pilot prompts ($13050$ pairs) and $120$ independent calibration prompts ($52200$ pairs), with the $250$
held-out prompts ($108750$ pairs) read only after locking the configurations. Pilot admission under the Qwen3.8-27B
reference requires a pooled signed gap $\sqrt{0.10/30}\le\hat\Delta\le\sqrt{0.50/30}$
($0.10\le30\hat\Delta^2\le0.50$), $0.05\le\hat q\le0.90$, $\hat q+\hat\Delta\le0.95$, and at most $0.20$ unparseable replies.
Sampling Yes/No replies at temperature $1$ across six small instruction-tuned models admits only
Llama-3.2-1B-Instruct ($30\hat\Delta^2=0.394$, $0.0002$ unparseable; \citealp{grattafiori2024llama3}):
StableLM-2-1.6B-Chat \citep{bellagente2024stablelm2} fails on format ($0.324$ unparseable,
$30\hat\Delta^2=4.92$), and Qwen2.5-0.5B-Instruct, OLMo-2-0425-1B-Instruct \citep{olmo2024olmo2},
SmolLM2-1.7B-Instruct \citep{allal2025smollm2} and Granite-3.1-2B-Instruct \citep{granite2024granite30} exceed
$0.50$ ($4.73$, $1.20$, $3.86$ and $8.14$). The fallback
rule therefore evaluates controlled readouts on its anchors not admitted by sampling, Qwen2.5-0.5B-Instruct and
OLMo-2-0425-1B-Instruct: one forward pass combines single-token probabilities of Yes and of No variants at
temperature $1$ into a binary log-odds $d$ and draws verdicts with probability $(1+e^{-d/T})^{-1}$ over
$T\in\{1,1.5,2,3,4,6,8,12,16,24,32,48\}$. Both select $T=4$, closest to $0.35$ ($0.433$ and $0.342$ on the pilot).
On the same grid, $T=6$ and $8$ for Qwen2.5-0.5B-Instruct ($0.196$ and $0.111$) and $T=6$ for
OLMo-2-0425-1B-Instruct ($0.162$) also qualify, $T\le3$ exceeds $0.50$ ($4.92$ and $1.56$ at $T=1$), and higher
$T$ falls below $0.10$.

All pairs on the $120$ calibration prompts give $(\hat q,\hat\Delta)$ and a $95\%$ prompt-bootstrap interval for
signed $\hat\Delta$, and the $68$ of these prompts with at most three Qwen3.8-27B groups give the constant ($0.102$ nat),
both reused under gpt-oss-120b. In \cref{tab:entropy-window}, all three configurations have $30\hat\Delta^2$ in
$[0.10,0.50]$, while for Llama-3.2-1B-Instruct the interval of $\hat\Delta$ crosses $\sqrt{0.50/30}\approx0.1291$,
leaving only the calibration point estimate in the registered window. On the $138$ held-out prompts, switching
uses the five-answer branch on $2.2\%$ to $3.6\%$ of prompts, all six paired intervals against wedge and
four-answer inversion contain zero, and clustering and the constant have smaller mean squared errors in all six
comparisons. Across the four cohorts of \cref{tab:entropy} ($138$, $52$, $125$ and $63$ prompts), all $24$ moment
intervals contain zero and $21$ of $24$ baseline intervals lie below zero, while the other three, all on the $52$
prompts, contain zero. On the $55$ literal-string prompts, all three configurations are unresolved, with
$10^3T_{\mathrm{ss}}$ intervals $[-11.97,+7.20]$, $[-14.31,+7.12]$ and $[-8.98,+12.11]$.

\begin{table}[tp]
  \centering
  \caption{Entropy comparison on TriviaQA for the three configurations in the weak-signal window, under the
  Qwen3.8-27B reference on the $138$ held-out prompts with at most three observed groups. Verdicts are sampled at
  $T=1$ for Llama-3.2-1B-Instruct and drawn from a controlled readout of the Yes/No log-odds at $T=4$ for
  Qwen2.5-0.5B-Instruct and OLMo-2-0425-1B-Instruct. Intervals are $95\%$ prompt-bootstrap intervals; for
  Llama-3.2-1B-Instruct only the calibration point estimate lies in $0.10\le30\hat\Delta^2\le0.50$, and a negative
  paired difference favors the comparator.}
  \label{tab:entropy-window}
  \footnotesize\setlength{\tabcolsep}{4pt}
  \begin{tabular}{lrrr}
\toprule
 & Llama-3.2-1B-Instruct & Qwen2.5-0.5B-Instruct & OLMo-2-0425-1B-Instruct\\
quantity & sampled, $T=1$ & controlled log-odds, $T=4$ & controlled log-odds, $T=4$\\
\midrule
\multicolumn{4}{l}{\emph{independent calibration (120 prompts)}}\\
$\hat q$ & 0.2358 & 0.4546 & 0.3439\\
$\hat\Delta$ [$95\%$ interval] & +0.1201 [+0.1012, +0.1383] & +0.1083 [+0.0918, +0.1251] & +0.0889 [+0.0745, +0.1032]\\
$30\hat\Delta^2$ & 0.432 & 0.352 & 0.237\\
\addlinespace
\multicolumn{4}{l}{\emph{root mean squared error on 138 held-out prompts (nat)}}\\
wedge & 0.532 & 0.452 & 0.386\\
four only & 0.535 & 0.454 & 0.388\\
switching & 0.533 & 0.454 & 0.390\\
clustering & 0.333 & 0.266 & 0.286\\
constant & 0.218 & 0.218 & 0.218\\
\addlinespace
\multicolumn{4}{l}{\emph{difference of mean squared errors against switching on 138 held-out prompts (nat$^2$)}}\\
wedge $-$ switching & $-$0.0019 [$-$0.0069, +0.0033] & $-$0.0018 [$-$0.0107, +0.0069] & $-$0.0025 [$-$0.0086, +0.0036]\\
four only $-$ switching & +0.0019 [+0.0000, +0.0047] & +0.0005 [$-$0.0022, +0.0033] & $-$0.0010 [$-$0.0027, +0.0000]\\
clustering $-$ switching & $-$0.1736 [$-$0.2500, $-$0.0988] & $-$0.1351 [$-$0.1967, $-$0.0783] & $-$0.0699 [$-$0.1211, $-$0.0183]\\
constant $-$ switching & $-$0.2369 [$-$0.3065, $-$0.1687] & $-$0.1583 [$-$0.2184, $-$0.1006] & $-$0.1041 [$-$0.1596, $-$0.0514]\\
\bottomrule
\end{tabular}

\end{table}

\end{document}